\documentclass[a4paper,12pt]{article}

 \usepackage{fourier} 
\usepackage{amsmath,amsfonts,amssymb,mathtools}
\usepackage{mathbbol,mathrsfs,dsfont,bm}
\usepackage{latexsym,wasysym}
\usepackage{cancel,slashed,units}

\usepackage{hepnicenames,feynmp-auto}

\usepackage{graphicx,rotating}
\usepackage[table,xcdraw,dvipsnames]{xcolor}

\usepackage{booktabs,multirow,multicol}
\usepackage{enumerate,expdlist}

\usepackage{soul,comment,xstring}
\usepackage[normalem]{ulem}

\usepackage[nosort]{cite}
\usepackage{hyperref}

\hypersetup{
  colorlinks=true,
  bookmarksopen=true,
  bookmarksnumbered=true,
  pdfstartview=FitH,
  linkcolor=blue!60!black,
  urlcolor=red!60!black,
  citecolor=green!50!black
}

\renewcommand{\baselinestretch}{1.11}

\allowdisplaybreaks

\newcommand{\mio}[1]{}
\newcommand{\gfootnote}[1]{}

\newcommand{\beq}{\begin{equation}}
\newcommand{\eeq}{\end{equation}}
\newcommand{\be}{\begin{equation}}
\newcommand{\ee}{\end{equation}}

\newcommand{\beqa}{\begin{equation}\begin{aligned}}
\newcommand{\eeqa}{\end{aligned}\end{equation}}

\newcommand{\bea}{\begin{eqnarray}}
\newcommand{\eea}{\end{eqnarray}}

\newcommand{\bpm}{\begin{pmatrix}}
\newcommand{\epm}{\end{pmatrix}}

\renewcommand{\[}{\left[}

\newcommand{\med}[1]{\langle #1\rangle}
\newcommand{\sfrac}[2]{#1/#2}

\renewcommand{\Im}{\operatorname{Im}}
\renewcommand{\Re}{\operatorname{Re}}

\newcommand{\diag}{\,\operatorname{diag}}

\newcommand{\ket}[1]{|#1\rangle}

\newcommand{\bk}[2]{\langle#1|#2\rangle}

\newcommand{\bAk}[3]{\langle#1|#2|#3\rangle}

\newcommand{\SU}{\,\mathrm{SU}}

\newcommand{\SO}{\,\mathrm{SO}}
\newcommand{\U}{\,\mathrm{U}}

\newcommand{\fig}[1]{~\ref{fig:#1}}
\newcommand{\eq}[1]{~\eqref{eq:#1}}

\newcommand{\sect}[1]{~\ref{sec:#1}}

\newcommand{\hhref}[1]{%
  \href{https://arxiv.org/abs/#1}{arXiv:#1}%
}
\newcommand{\hhrefq}[1]{%
  \IfSubStr{#1}{:}
    {\href{https://inspirehep.net/search?q=#1}{InSpire:#1}}
    {\hhref{#1}}%
}
\newcommand{\hhrefqq}[1]{%
  \IfBeginWith{#1}{10.}
    {\href{https://doi.org/#1}{doi:#1}}
    {\hhrefq{#1}}%
}

\newcommand{\doi}[1]{\href{https://doi.org/#1}{[link]}}

\makeatletter

\def\art{\@ifnextchar[{\eart}{\oart}}
\def\oart#1#2#3#4#5{%
  \textrm{#1}, \textit{#2 \textbf{#3}} \textrm{(#5) #4}%
}
\def\eart[#1]#2#3#4#5#6{%
  \oart{#2}{#3}{#4}{#5}{#6} (\textit{#1})%
}

\def\article{\@ifnextchar[{\earticle}{\oarticle}}
\def\oarticle#1#2#3#4#5#6{%
  \textrm{#1}, \textit{`#6'}, \textrm{#2 #3 (#5) #4}%
}
\def\earticle[#1]#2#3#4#5#6#7{%
  \oarticle{#2}{#3}{#4}{#5}{#6}{#7} [\hhrefq{#1}]%
}

\def\hepart[#1]#2{\textrm{#2}, {\slshape #1}}
\def\heparticle[#1]#2#3{%
  #2, \textit{`#3'} [\hhrefq{#1}]%
}

\renewenvironment{thebibliography}[1]
  {%
    \begin{multicols}{2}[\section*{\refname}]%
    \@mkboth{\MakeUppercase\refname}{\MakeUppercase\refname}%
    \list{\@biblabel{\@arabic\c@enumiv}}%
      {%
        \settowidth\labelwidth{\@biblabel{#1}}%
        \leftmargin\labelwidth
        \advance\leftmargin\labelsep
        \@openbib@code
        \usecounter{enumiv}%
        \let\p@enumiv\@empty
        \renewcommand\theenumiv{\@arabic\c@enumiv}%
      }%
    \sloppy
    \clubpenalty4000
    \@clubpenalty\clubpenalty
    \widowpenalty4000
    \sfcode`\.\@m
  }
  {%
    \def\@noitemerr{%
      \@latex@warning{Empty `thebibliography' environment}%
    }%
    \endlist
    \end{multicols}%
  }

\makeatother

\numberwithin{equation}{section} 
\newcounter{alphaequation}[equation]
\renewcommand{\thealphaequation}{%
  \theequation\hbox to 0.6em{\hfil\alph{alphaequation}\hfil}%
}

\makeatletter

\newcommand{\eqnsystem}[1]{%
  \renewcommand{\@eqnnum}{\textrm{(\thealphaequation)}}%
  \renewcommand{\@@eqncr}{%
    \let\@tempa\relax
    \ifcase\@eqcnt
      \def\@tempa{& & &}%
    \or
      \def\@tempa{& &}%
    \or
      \def\@tempa{&}%
    \fi
    \@tempa
    \if@eqnsw
      \@eqnnum\refstepcounter{alphaequation}%
    \fi
    \global\@eqnswtrue
    \global\@eqcnt=0
    \cr
  }%
  \refstepcounter{equation}%
  \let\@currentlabel\theequation
  \def\@tempb{#1}%
  \ifx\@tempb\empty\else\label{#1}\fi
  \refstepcounter{alphaequation}%
  \let\@currentlabel\thealphaequation
  \global\@eqnswtrue
  \global\@eqcnt=0
  \tabskip\@centering
  \let\\=\@eqncr
  $$\halign to \displaywidth\bgroup
    \@eqnsel\hskip\@centering
    $\displaystyle\tabskip\z@{##}$%
    &\global\@eqcnt\@ne
    \hskip2\arraycolsep\hfil${##}$\hfil
    &\global\@eqcnt\tw@
    \hskip2\arraycolsep
    $\displaystyle\tabskip\z@{##}$\hfil
    \tabskip\@centering
    &\llap{##}\tabskip\z@\cr
}

\def\endeqnsystem{%
  \@@eqncr\egroup$$\global\@ignoretrue
}

\makeatother

\begin{document}

\begin{center}
  \bigskip\bigskip
  {\bfseries\LARGE\color{red!50!black} Quantum gravity despite ghosts?}\\
  \bigskip\bigskip
  {\bfseries\large Alessandro Strumia}\\[2ex]
  {\itshape Dipartimento di Fisica, Universit\`a di Pisa, Italia}\\
  \bigskip
  {\bfseries\large Abstract}
  \begin{quote}\large 
  Four-derivative gravity is a renormalizable theory of quantum gravity, but contains a massive spin-2 ghost.
We show that ghosts (classical or quantum) become problematic when degenerate with normal particles, and that this degeneracy is unavoidable in relativistic quantum field theories. 
We find that the problem at degeneracy is not solved by known attempts to make sense of ghosts: negative energy, indefinite norm, positivized PT norm, norm operator, Lee--Wick, fakeons. For fakeons, the open question was what happens if a collider produces one on-shell. 
We find that a fakeon then behaves as a Lee--Wick resonance, dynamically acquiring an arrow of time opposite to that of normal particles,
while ghost pairs remain virtual, as demanded by unitarity. 
We expected to show that all attempts fail, but this fakeon/Lee--Wick hybrid survived: each half provides what the other was missing.
We compute its cosmological collider signals, finding sensible corrections to the bispectrum and trispectrum of Einstein gravity.
   \end{quote}
\end{center}
\thispagestyle{empty}

\begingroup
\renewcommand{\baselinestretch}{1.18}\selectfont
\tableofcontents
\endgroup
\newpage

\section{Introduction}\label{sec:intro}
Four-derivative gravity could provide a renormalizable quantum field theory of gravity~\cite{Stelle},
but it contains a massive spin-2 ghost: a degree of freedom with negative kinetic term.
Many authors tried different ways of making sense of the ghost~\cite{hep-th/0107088,hep-ph/0311312,hep-th/0407231,1202.1239,2007.05541,2108.06294,2110.11175,2604.21823,2308.09006,2402.15956,2501.04097,2606.18349,2605.29047,2611.10128,1709.04925,2012.11608,2404.08034,0706.0207,1512.01237,2410.08278,1804.09944,2202.08298,LeeWick,Coleman,CLOP,0805.2156,1812.03603,1908.02416,1908.04170,2408.04089,2608.06605,2609.04342,2607.00096,1512.07600,1704.07728,1809.05037,2109.06889,2201.00832,2304.07642,2503.01841}.
Various authors claim they solved the problem.
We critically reconsider and advance these attempts, finding that most of them
succeed when the ghost is not problematic, but fail to address the one real specific problem of ghosts: degeneracy with normal particles.

In section~\ref{sec:degeneracy} we show that the same dynamical matrix underlies
 ghosts in classical and quantum physics, quantized either with negative energy or with indefinite norm.
This dynamics has two qualitatively different behaviours: one benign, one problematic.
A ghost is benign when its coupling to normal modes is smaller than their energy splitting:
with a few degrees of freedom it then behaves much like an ordinary meta-stable particle, with an exponentially suppressed decay rate.
Examples exist in nature: a charged particle in a magnetic field with a repulsive potential, and an asteroid near the Lagrange point $L_4$ (see appendix~A of~\cite{2007.05541}).

A ghost becomes problematic when its coupling to normal modes exceeds their energy splitting.
In systems with a continuum of modes, a negative-energy mode grows if resonant with positive-energy modes.
Examples include an inverted spin ensemble coupled to a cavity, stable only while its collective coupling is small compared to the cavity losses and to the spread of spin frequencies~\cite{1209.4167};
negative-energy waves in plasmas and fluids;
anomalous Bogoliubov modes in Bose--Einstein condensates; ergoregion modes around rotating black holes.

We show that the problematic case is always realized in relativistic QFT, where normal particles form a continuum of states: the degeneracy is unavoidable for a ghost that can decay into them, as in four-derivative gravity.
Ordinary decays and scatterings are a manifestation of one state mixing with a continuum, which we describe with the Friedrichs--Lee model (section~\ref{sec:FL}).
In the light of this understanding we reach the following conclusions on the various options for making sense of the ghost, summarized in table~\ref{tab:summary}.
Each section can be read independently.
\begin{enumerate}[a)]
\item Section~\ref{sec:negEattempt} studies quantization with {\bf negative energy} and positive norm~\cite{hep-th/0107088,hep-ph/0311312,2007.05541}.
Away from degeneracies the ghost is meta-stable, as in the physical systems above.
In relativistic QFT the vacuum is degenerate with states of ghosts and normal particles with zero total four-momentum, and decays with infinite rate.

\item Section~\ref{sec:FL} studies the quantization with positive energy and indefinite norm, used as a starting point
to define a related theory with {\bf positivized quantum norm}~\cite{0706.0207,1512.01237,2410.08278},
as in $PT$-symmetric quantum mechanics~\cite{physics/9712001,quant-ph/0208076,hep-th/0411064}.
This construction only succeeds for `benign' ghosts, with real spectrum and unbroken $PT$ symmetry: in QFT the spectrum is complex, and no positive metric exists.

\item Section~\ref{sec:indef} studies the same quantization, keeping the {\bf indefinite norm}~\cite{2308.09006,2402.15956,2501.04097,2605.29047,2611.10128}.
We elaborate on how the `Dirac sea' construction can be extended to a bosonic harmonic oscillator:
the `ontological states' of 't~Hooft~\cite{quant-ph/0604008,2407.18153} in action-angle variables reveal the negative-norm other half.
This topic is confined to appendix~\ref{sec:invert}, because 
the indefinite-norm theory (despite acquiring a stable vacuum) does not avoid the dynamical instability of a problematic ghost:
the runaway of energies becomes a runaway of the coefficients of states, compatible with conservation of the indefinite norm.

\item Section~\ref{sec:normop} studies a principled {\bf probability rule}
based on observable-dependent norm operators~\cite{1709.04925,2012.11608,2404.08034},
used to obtain positive probabilities for each measurement from the indefinite-norm theory.
However, if the growing mode is excited, the probability of observing the ghost approaches $1/2$.

\begin{table}[t]
\centering\small
\renewcommand{\arraystretch}{1.4}
\newcommand{\givesup}[1]{{\itshape #1}}
\newcommand{\attempt}[3]{#1\newline{\footnotesize section~\ref{#3}, \cite{#2}}}
\begin{tabular}{>{\raggedright\arraybackslash}p{0.26\textwidth}>{\raggedright\arraybackslash}p{0.19\textwidth}>{\raggedright\arraybackslash}p{0.45\textwidth}}
\toprule
\textbf{Attempt} & \textbf{Gives up} & \textbf{Outcome at the degeneracy}\\
\midrule
\rowcolor{red!12}
\attempt{\textbf{Negative energy}}{2007.05541}{sec:negEattempt} & \givesup{stability} &  infinite decay rates\\
\rowcolor{red!7}
\attempt{\textbf{Positivized metric}}{0706.0207,1512.01237,2410.08278}{sec:FL} & \givesup{observable $q,p$} & does not exist: the spectrum is complex\\
\rowcolor{red!12}
\attempt{\textbf{Indefinite norm}}{2308.09006,2402.15956}{sec:indef} & \givesup{probability} & ghost coefficients runaway\\
\rowcolor{red!7}
With norm operators\newline
{\footnotesize section~\ref{sec:normop}, \cite{1709.04925,2404.08034}} & \givesup{no-signalling} & $p_g\to1/2$ for the ghost/normal measurement if the growing mode is excited\\
\rowcolor{orange!15}
\attempt{\textbf{Lee--Wick}}{LeeWick,1908.02416}{sec:LW} & \givesup{causality} & works for one ghost; not enough for two or more\\
\rowcolor{yellow!12}
\attempt{\textbf{Fakeon}}{1704.07728,2201.00832,2304.07642}{sec:fakeon} & \givesup{causality, Hamiltonian} & passes the two-ghost test.
Interactions turn it into a Lee--Wick hybrid\\
\bottomrule
\end{tabular}
\caption{\em\label{tab:summary}Attempts to make sense of ghosts.}
\end{table}

\listpart{This brings us to a different class of attempts, which try to excise the problematic ghost states from the theory while retaining their features 
that would allow a renormalizable quantum theory of gravity.}

\item Section~\ref{sec:LW} studies the {\bf Lee--Wick} attempt~\cite{Pauli58,Tanaka63,LeeWick,Coleman,CLOP,Nakanishi,0805.2156,1812.03603,1908.02416,1908.04170}.
Lee and Wick noticed that ghosts acquire a negative decay width, and interpreted them as quanta with an inverted arrow of time.
This is used to impose a boundary condition in the future that forbids the problematic growing modes.
Lee--Wick succeeds at the level of one-ghost states at the price of microscopic acausality, which arises when
a ghost interacts with normal particles~\cite{Coleman,BoulwareGross}.
However, two ghosts can combine into states with real energy and negative norm~\cite{AscoliMinardi,Tanaka63,GleesonSudarshan}.
We show that four-derivative gravity produces such states (section~\ref{sec:Agravity}).
Then the Lee--Wick rule, which keeps them among the outgoing states, violates unitarity among normal particles,
which instead requires standing waves in both pair channels~\cite{GMRS}.
Extensions of Lee--Wick to two ghosts also depend on the frame~\cite{Nakanishi} or are ambiguous~\cite{CLOP}.

\item Section~\ref{sec:2ghosts} also studies {\bf superselection} rules.
A conserved ghost parity would make probabilities positive~\cite{2608.06605,2607.00096},
but only if ghosts do not decay into normal particles, which is when there is no problem (section~\ref{sec:partial}).
For ghosts that decay, a symmetry that exchanges the growing ghost with the decaying one
was proposed to forbid the production of the problematic pair~\cite{2609.04342}.
Our result above means that four-derivative gravity does not respect it.

\item Section~\ref{sec:fakeon} studies {\bf fakeons}~\cite{1704.07728,1809.05037,2109.06889,2201.00832,2304.07642,2503.01841},
which solve the two-ghost problem of Lee--Wick by turning
ghosts into purely virtual particles, with a time-symmetric propagator that carries no arrow of time.
The price is giving up a Hamiltonian evolution and microscopic causality, with acausal tails for pairs that fall only as a power of time.
However, a clash arises in the one-ghost sector: the time-symmetric $i \epsilon$ prescription is over-written by the negative decay width $-\Gamma$.
The theory thus gave no answer, beyond a conjectured `peak uncertainty', to the key question: what is observed if a fakeon is produced resonantly, at degeneracy with normal particles?
\end{enumerate}
At this point we find a surprise:
by accepting $\Gamma\gg \epsilon$ and solving the resulting theory, we show that a single real fakeon behaves as a Lee--Wick resonance.
Its resonant production gives a time-advanced Breit-Wigner peak.
This hybrid remains successful also in the two-ghost sector.
A first test of acausality, a one loop diagram that implements the `grandfather paradox', shows no problem.

Having understood the behaviour  at a hypothetical collider, we proceed in
section~\ref{sec:cosmo} to predict the cosmological-collider signals.
While a pure Lee--Wick ghost gives a suspicious Boltzmann-unsuppressed signal~\cite{2510.05204},
the fakeon hybrid gives a different, sensible signal: at leading order only local oscillations, Boltzmann-suppressed if the ghost is heavier than the Hubble scale, up to a term that depends on how inflation ends.

Coming back to 4-derivative gravity, we then compute the {\bf signal in cosmological correlators}
(bispectrum and trispectrum) of its spin-2 ghost, assuming a mass $M \sim H$.
This implies $\Gamma\ll H$, so that the ghost lifetime is longer than inflation.
Since it remains coupled, its arrow of time is reversed also during inflation: a form of acausality, that makes the signals sensitive to how inflation ends (section~\ref{sec:cosmoEnd}).
We include this effect, that for $M\sim H$ changes the oscillations by an order one factor.
Its mixing with the inflaton, that would bring back the degeneracy problem, is small too, being suppressed by slow roll.
We find spin-2 oscillations at the level of gravitational Einstein effects, relatively enhanced in the quadrupole of the squeezed bispectrum.
This appears as a distinctive signal of a possibly sensible quantum gravity theory, observable in principle.

Section~\ref{sec:concl} summarizes our results.

\section{The problem with the ghost: degeneracy}\label{sec:degeneracy}
In this section we show that a theory with a ghost is either well-behaved, or has one specific problem,
which manifests in different ways depending on how the ghost is described:
\begin{enumerate}[1)]
\item In classical physics, a ghost coupled to a normal degree of freedom is harmless as long as their frequencies are separated,
and becomes unstable when modes with opposite sign of their energy become degenerate (section~\ref{sec:classical}).
\listpart{The same instability at degeneracy reappears in the two possible quantizations of the ghost:}
\item with negative energy and positive norm, the vacuum creates pairs of normal and ghost quanta, whose number grows exponentially (section~\ref{sec:negE});
\item with positive energy and indefinite norm, the vacuum is stable but energies become complex, triggering runaway amplitudes (section~\ref{sec:2states}).
\end{enumerate}
The new point is that the three cases share a common dynamical matrix ${\cal H}$, eq.\eq{calH}:
the classical modes, the operators of the negative-energy quantization and the state amplitudes of the indefinite-norm quantization obey the same linear equations.
So the same problem persists, whichever quantization is chosen.
This simple model is relevant because, as the next sections show, the unstable case is generic in relativistic QFT,
and no choice of quantization or of norm cures it.
What remains is to keep the unstable modes out of the physical states, as attempted by Lee--Wick and by the fakeon.

\subsection{The ghost problem in classical physics}\label{sec:classical}
A ghost is a degree of freedom with negative classical kinetic energy.
The problem already appears in the simplest classical system: a normal oscillator $q_n$ with frequency $\omega_n$
coupled to a ghost oscillator $q_g$ with frequency $\omega_g$,
\beq\label{eq:H2q}
H_{\rm cl}=\frac{p_n^2+\omega_n^2q_n^2}{2}-\frac{p_g^2+\omega_g^2q_g^2}{2}+H_{\rm int}.
\eeq
In terms of the complex variables $a_i=(\omega_i q_i+ip_i)/\sqrt{2\omega_i}$ with Poisson brackets $\{a_i,a_j^*\}=-i\delta_{ij}$
the free Hamiltonian is $\omega_n|a_n|^2-\omega_g|a_g|^2$,
and the free motion is $a_n\propto e^{-i\omega_n t}$, $a_g\propto e^{+i\omega_g t}$: the ghost rotates in the opposite direction.

To obtain a usefully solvable model we assume that $H_{\rm int}$ is quadratic in $q, p$.
With positive energy this interaction can be diagonalised away.
The key point is that opposite-sign energy leads instead to three alternative normal forms.
A general quadratic $H_{\rm int}$ is described by a $4\times 4$ matrix acting on $(a_n,a_g,a_n^*,a_g^*)$
and contains $a_na_g$, $a_na_g^*$ and their  conjugates;
for example a potential term $\propto q_nq_g$ contains them with equal coefficients.
For $\omega_n\approx\omega_g$ the term $a_na_g$ varies slowly and dominates the dynamics,
while $a_na_g^*$ oscillates with frequency $\omega_n+\omega_g$ and only gives small corrections.
Keeping only the key resonant term the problem simplifies into $2\times2$ blocks:
\beq\label{eq:Hcl}
H_{\rm cl}=\omega_n|a_n|^2-\omega_g|a_g|^2+\lambda\, a_na_g+\lambda^*a_n^*a_g^* 
=\Psi^\dagger  \bpm\omega_n&\lambda^*\\ \lambda&-\omega_g\epm \Psi,\qquad \Psi=\bpm a_n\\ a_g^*\epm .
\eeq
The classical equations of motion $i\,d\Psi/dt=i\{\Psi,H_{\rm cl}\}$ are linear and
computed from the Poisson brackets $\{\Psi_i,\Psi_j^*\}=-i\eta_{ij}$ with $\eta={\rm diag}(1,-1)$:\footnote{For two normal oscillators the resonant coupling would instead be $a_na_g^*$, one would use $\Psi=(a_n,a_g)$, and $\eta=1$.}
\beq\label{eq:calH}
i\frac{d\Psi}{dt}={\cal H}\Psi,\qquad {\cal H}=\eta  \bpm\omega_n&\lambda^*\\ \lambda&-\omega_g\epm =\bpm \omega_n&\lambda^*\\-\lambda&\omega_g\epm .
\eeq
The dynamical matrix ${\cal H}$ is not hermitian, but it is self-adjoint with respect to the indefinite product defined by $\eta$,
${\cal H}^\dagger=\eta {\cal H}\eta$.
Its eigenvalues are $\omega_\pm\equiv \bar\omega\pm \Omega$, with $\bar\omega=(\omega_n+\omega_g)/2$, $\Delta=\omega_n-\omega_g$ and
$\Omega= \sqrt{\Delta^2/4-|\lambda|^2}$.
The classical solution is $\Psi(t)=U(t)\Psi(0)$ with
\beq\label{eq:Ut}
U(t)=e^{-i{\cal H}t}=e^{-i\bar\omega t}\Big[\cos\Omega t-i\,\frac{{\cal H}-\bar\omega}{\Omega}\sin\Omega t\Big],
\eeq
which preserves the indefinite product, $U^\dagger\eta U=\eta$.
Both $H_{\rm cl}$ and $\Psi^\dagger\eta\Psi=|a_n|^2-|a_g|^2$ are conserved, but, being indefinite, they do not bound the motion.
Three qualitatively different cases arise:
\begin{enumerate}[a)]
\item {\bf Stable ghost}. For small coupling $2|\lambda|< |\Delta|$ the frequencies are real and the motion is bounded:
it is the superposition of two normal modes, one with positive and one with negative energy.
More mathematically, this is the usual diagonalization of a quadratic Hamiltonian:
a transformation that preserves $\eta$ brings it to the normal form ${\cal H}_{\text{normal}}= \diag(\bar\omega+\Omega\,{\rm sgn}\Delta,\bar\omega-\Omega\,{\rm sgn}\Delta)$, decoupling the two modes
(the positive-energy mode stays in the first entry).
Away from degeneracies the ghost is harmless, despite its negative energy.

\item {\bf Indifferent ghost}. At the limiting value $|\Delta|=2|\lambda|\neq0$ the two frequencies coincide and the motion $U$ grows linearly in $t$.
More mathematically, this means that ${\cal H}$ cannot be diagonalised: 
its normal form is a Jordan block.
Choosing the phases such that $\lambda$ is real and $\Delta=2\lambda$, the combination $b_+=(a_n+a_g^*)/\sqrt2$ evolves as a pure phase,
$i\dot b_+=\bar\omega b_+$, while $b_-=(a_n-a_g^*)/\sqrt2$ obeys $i\dot b_-=\bar\omega b_-+2\lambda b_+$ and grows linearly in time.
So, in the basis $(b_-,2\lambda b_+)$,
\beq {\cal H}_{\text{normal}}=\bpm\bar\omega&1\\0&\bar\omega\epm.\eeq
The only mode with pure-phase evolution has $b_+=0$, while a non-vanishing $b_+$ drives the linear growth of $b_-$.
The conserved form $|a_n|^2-|a_g|^2=2\Re(b_+^*b_-)$ vanishes on this mode.
This case is realised by the 4-derivative oscillator with degenerate frequencies, the `dipole ghost' of Heisenberg~\cite{Heisenberg},
whose solutions grow as $t\cos\omega t$.

\item {\bf Unstable ghost}. For $|\Delta|<2|\lambda|$ the two frequencies become complex,
$\bar\omega\pm i\kappa$ with $\kappa=\sqrt{|\lambda|^2-\Delta^2/4}$ (Krein collision),
and the conserved form vanishes on both modes, $|a_n|^2=|a_g|^2$.
Classical motion becomes $\sin\Omega t/\Omega=\sinh\kappa t/\kappa$: $a_n$ and $a_g$ grow exponentially, while the total energy stays constant.
More mathematically,  ${\cal H}$ cannot be brought to decoupled modes with real frequencies.
A transformation that preserves $\eta$ can instead remove the frequency difference,
bringing ${\cal H}$ to exact degeneracy, $\Delta=0$, with a real coupling $\lambda=\kappa$.
Then the combinations $b_\pm=(a_n\mp i a_g^*)/\sqrt2$ evolve as $b_\pm\propto e^{-i\bar\omega t\pm\kappa t}$, so that in this basis
\beq {\cal H}_{\text{normal}}=\diag(\bar\omega+i\kappa,\bar\omega-i\kappa).\eeq
The conserved form $|a_n|^2-|a_g|^2=2\Re(b_+^*b_-)$ vanishes separately on each of the two modes $b_\pm$.
\end{enumerate}
While a) is the usual diagonalisation, b) and c) are abnormal normal forms, allowed by the indefinite sign.
The three cases are the three classes of the traceless part ${\cal H}-\bar\omega$ under the transformations that preserve $\eta$.
These form the group $\SU(1,1)\simeq \SO(2,1)$, which acts on the three real parameters $(\Delta/2,\Re\lambda,\Im\lambda)$
as Lorentz transformations act on a vector in $2+1$ dimensions, preserving its norm $\Omega^2=\Delta^2/4-|\lambda|^2$.
In case a) the vector is timelike, $\Omega^2>0$, and can be brought to rest, $\lambda=0$: the two modes decouple (elliptic class).
In case b) the vector is null, $\Omega^2=0$, and ${\cal H}$ is a Jordan block (parabolic class).
In case c) the vector is spacelike, $\Omega^2<0$, and can be brought to $\Delta=0$: exact degeneracy (hyperbolic class).\footnote{For two normal oscillators the group would instead be the compact $U(2)$, acting as rotations on the same three parameters
with positive norm $\Delta^2/4+|\lambda|^2$: only case a) exists.}
A classification theorem ensures that nothing qualitatively new happens with more degrees of freedom:
any linear Hamiltonian system can be brought to a normal form that is a direct sum of decoupled modes, Jordan blocks and
degenerate pairs as in cases a), b), c)~\cite{Williamson,Arnold,GLR}.\footnote{Gauge theories in covariant gauges realise such structures harmlessly.
Timelike and longitudinal photons have opposite norm and equal energy, their combinations have zero norm,
and for gauge parameter $\xi\neq1$ they form a Jordan block as in case b)~\cite{NakanishiOjima}.
This is harmless because the BRST charge $Q_B$ commutes with $H$:
the physical subspace $Q_B|{\rm phys}\rangle=0$ is invariant, and its zero-norm states $Q_B|\chi\rangle$ are orthogonal to all physical states~\cite{KugoOjima}.
No symmetry protects in this way the ghost of four-derivative gravity, which is coupled to normal particles.}
Moreover, as parameters vary, two modes with non-zero frequency can acquire complex frequencies only when their real frequencies become equal,
and only if they have opposite sign of their energy~\cite{Krein,GelfandLidskii}.
The same happens in the full $4\times4$ problem: for example with $H_{\rm int}=\epsilon\, q_nq_g$ the frequencies are
$\omega^2=(\omega_n^2+\omega_g^2)/2\pm\sqrt{(\omega_n^2-\omega_g^2)^2/4-\epsilon^2}$,
complex for $|\omega_n^2-\omega_g^2|<2|\epsilon|$.

The two quantizations discussed below inherit the same dynamical matrix ${\cal H}$, the same evolution of eq.\eq{Ut} and the same three cases,
which acquire different physical interpretations.

\subsection{The ghost problem with positive norm and negative energy}\label{sec:negE}
We now quantize the theory of eq.\eq{Hcl}.
In the quantization with positive norm a ghost is a mode with negative energy,
and $a_n$, $a_g$ are promoted to annihilation operators:
\beq
H=\omega_n\, a_n^\dagger a_n-\omega_g\, a_g^\dagger a_g+\lambda\, a_n a_g+\lambda^*\, a_n^\dagger a_g^\dagger=
\Psi^\dagger  \bpm\omega_n&\lambda^*\\ \lambda&-\omega_g\epm \Psi +\hbox{const},\qquad  \Psi \equiv \bpm a_n \cr a_g^\dagger\epm
\qquad .
\eeq
The Hamiltonian is hermitian and all norms are positive, $[a_n,a_n^\dagger]=[a_g,a_g^\dagger]=1$,
with number operators $N_n=a_n^\dagger a_n$ and $N_g=a_g^\dagger a_g$.
Since the quanta of $a_g$ carry negative energy, the coupling that conserves energy creates or destroys pairs, rather than
moving a quantum from one mode to the other.
The number $Q=a_n^\dagger a_n-a_g^\dagger a_g$ is conserved, and the vacuum is coupled to the tower of states $|k_n=k,k_g=k\rangle$
with energies $k(\omega_n-\omega_g)$, which become degenerate for $\omega_n=\omega_g$.

\smallskip

To deal with an infinite number of states, it is convenient to work with operators rather than states.
The Poisson brackets become the commutators $[\Psi_i,\Psi_j^\dagger]=\eta_{ij}$,
and the Heisenberg equations of motion $i\,dX/dt=[X,H]$, linear since $H$ is quadratic,
coincide with the classical equations\eq{calH}: $i\,d\Psi/dt=[\Psi,H]={\cal H}\Psi$,
with the same dynamical matrix ${\cal H}$ and thereby the same eigenvalues $\bar\omega\pm \Omega$.
The operators evolve as $\Psi(t)=U(t)\Psi(0)$ with $U$ of eq.\eq{Ut}, and the three cases of section~\ref{sec:classical} arise.
Starting from the vacuum, $a_n(t)$ acquires a component $U_{12}\,a_g^\dagger$ along the creation operator of the ghost, so that
\beq
\med{N_n}=\med{N_g}=|U_{12}|^2=|\lambda|^2\frac{\sin^2\Omega t}{\Omega^2}.
\eeq
The three cases behave as follows:
\begin{enumerate}[a)]
\item A Bogoliubov transformation diagonalises $H$ into two independent oscillators with positive and negative energy,
so that the Bogoliubov vacuum is stationary.\footnote{Beyond quadratic order,
extra interactions can induce a tunnelling rate that is exponentially suppressed away from resonances~\cite{2007.05541}.}

\item The number of quanta grows as $|\lambda|^2t^2$.

\item Pairs of positive-energy and negative-energy quanta are created from the vacuum as $\sinh^2\kappa t$, while the mean total energy stays zero.
\end{enumerate}
Since $H$ is hermitian on a positive-norm space, its spectrum stays real: the complex frequencies of ${\cal H}$ manifest as a continuous spectrum.
Indeed on the vacuum tower $H=\Delta K_0+\lambda K_-+\lambda^*K_++\hbox{const}$ is a combination of the SU$(1,1)$ generators
$K_+=a_n^\dagger a_g^\dagger$, $K_-=a_na_g$, $K_0=(N_n+N_g+1)/2$:
it is a rotation (elliptic, discrete spectrum) in case a), a boost (hyperbolic, continuous spectrum with no normalisable eigenstates, like an inverted oscillator) in case c), and parabolic in case b).
Unlike in case a), no stationary state exists on the vacuum tower.
The physical systems listed in section~\ref{sec:intro} realise this quantization, and case c) is their familiar dynamical instability,
as in explosive plasma instabilities or the ergoregion instability.
There the growth is limited by the finite energy available in the medium,
which also breaks Lorentz invariance, avoiding infinite rates.

\subsection{The ghost problem with indefinite norm and positive energy}\label{sec:2states}
In the quantization with indefinite norm the ghost quanta have positive energy.
The classical system of eq.\eq{Hcl} is now quantized by promoting $a_n$ and $a_g^*$ (rather than $a_g$) to the annihilation operators $a_n$ and $a_g$, with $[a_g,a_g^\dagger]=-1$:
\beq\label{eq:Hindef}
H=\omega_n N_n+\omega_g N_g+\lambda\, a_n a_g^\dagger+\lambda^* a_n^\dagger a_g+\hbox{const},\qquad
N_n=a_n^\dagger a_n,\quad N_g=-a_g^\dagger a_g .
\eeq
Since both quanta carry positive energy, the coupling now moves a quantum from one mode to the other, conserving $N_n+N_g$.
In terms of $\Psi=(a_n,a_g)$ one has again $[\Psi_i,\Psi_j^\dagger]=\eta_{ij}$, and the Heisenberg equations
are again $i\,d\Psi/dt={\cal H}\Psi$, with the same dynamical matrix ${\cal H}$ as in eq.\eq{calH}.
Indeed, written in terms of $\Psi$, the operator algebra and $H$ are the same as in section~\ref{sec:negE}:
the two quantizations only differ in which of the two operators $\Psi_2$ or $\Psi_2^\dagger$ annihilates the vacuum
(this inversion is discussed in appendix~\ref{sec:invert}).
This difference changes how the instability manifests.
The vacuum is now an exact eigenstate of $H$, and the Fock space splits into finite-dimensional sectors with fixed $N_n+N_g$.
The instability instead appears within each sector, where $H$, self-adjoint only with respect to an indefinite norm,
acquires complex eigenvalues.

\smallskip

The Heisenberg equations evolve the operators and thereby describe all sectors at once.
Equivalently, one can follow the states of one sector with the Schr\"odinger equation, repeating the same analysis in the simplest case:
the sector with one quantum, which contains two states,
a ghost $|g\rangle=a_g^\dagger|0\rangle$ and a normal state $|n\rangle=a_n^\dagger|0\rangle$, with $\langle g|g\rangle=-1$ and $\langle n|n\rangle=+1$.
Since these states are created by operators linear in $a_n^\dagger$ and $a_g^\dagger$,
the amplitudes of $|\psi\rangle=c_g|g\rangle+c_n|n\rangle$ obey the same linear equations as the operators:
the same $2\times2$ matrix now acts on quantum states with indefinite norm.
More precisely, eq.\eq{calH} holds for the vector $\langle0|\Psi|\psi\rangle=(c_n,-c_g)$, where the minus sign arises from $\langle g|g\rangle=-1$.
The most general Hamiltonian self-adjoint with respect to this indefinite product is
\begin{equation}\label{eq:H2}
H=\begin{pmatrix}H_{11}&H_{12}\\-H_{12}^*&H_{22}\end{pmatrix},\qquad\hbox{with eigenvalues}\qquad
E_\pm=\frac{H_{11}+H_{22}}{2}\pm\sqrt{\frac{(H_{11}-H_{22})^2}{4}-|H_{12}|^2},
\end{equation}
where $H_{11}$ and $H_{22}$ are real.
For eq.\eq{Hindef} one has $H_{11}=\omega_g$, $H_{22}=\omega_n$, $H_{12}=\lambda$, so that $E_\pm$ coincide with the eigenvalues of ${\cal H}$,
while sectors with more quanta have energies given by sums of $E_\pm$.
As is well known, a Hamiltonian self-adjoint with respect to an indefinite norm can have two qualitatively different kinds of spectra:
with real eigenvalues; with pairs of complex-conjugate eigenvalues and zero-norm eigenvectors~\cite{Pontryagin,LeeWick,Nakanishi72,1709.04925}.
The relative minus sign in $H_{21}=-H_{12}^*$ is the only difference with respect to two normal states, which have $H_{21}=+H_{12}^*$ and give level repulsion.
The amplitudes evolve with the same $U$ of eq.\eq{Ut}, and the three cases of section~\ref{sec:classical} acquire the following interpretation:
\begin{enumerate}[a)]
\item {\bf Stable ghost}.
For $|H_{11}-H_{22}|>2|H_{12}|$ the spectrum is real.
The eigenvectors have norms $\pm1$, and the components $c_\pm$ of a state along the eigenvectors with norm $\pm1$ evolve as phases.
So not only the indefinite norm $|c_+|^2-|c_-|^2$, but also $|c_+|^2+|c_-|^2$ remains constant, which allows one to define an associated positive-norm theory (section~\ref{sec:partial}).

\item {\bf Indifferent ghost}.
At $|H_{11}-H_{22}|=2|H_{12}|\neq0$ the two eigenvalues coincide and $H$ is a Jordan block.

\item {\bf Unstable ghost}.
For $|H_{11}-H_{22}|<2|H_{12}|$ the eigenvalues are complex conjugate, $E_\pm=\bar E\pm i\kappa$ with
$\bar E=(H_{11}+H_{22})/2$ and $\kappa=\sqrt{|H_{12}|^2-(H_{11}-H_{22})^2/4}$, and their eigenvectors have zero norm.
In particular, if $g$ and $n$ are degenerate, any small interaction $H_{12}$ gives complex eigenvalues.
For exact degeneracy, $H_{11}=H_{22}$ and real $H_{12}=\kappa$, the eigenvectors are
\beq |\psi_\pm\rangle=  \frac{  |n\rangle\mp i|g\rangle}{\sqrt2}\qquad\hbox{with energies} \qquad \bar E\pm i\kappa.\eeq
They have zero norm and $\langle\psi_+|\psi_-\rangle=1$.
A generic state
$|\psi\rangle=c_+|\psi_+\rangle+c_-|\psi_-\rangle$ has indefinite norm 
$-|c_g|^2+|c_n|^2=2\Re(c_+^*c_-)$, which remains constant because $c_\pm\propto e^{-i\bar Et\pm\kappa t}$.
However, $|c_g|^2+|c_n|^2$ does not remain constant: no associated positive-norm theory can be defined.
\end{enumerate}
In the Lee model, the three cases correspond to the ghost studied by K\"all\'en and Pauli~\cite{KallenPauli},
the dipole ghost of Heisenberg~\cite{Heisenberg57}, and the complex roots discussed by Pauli and by Ascoli and Minardi~\cite{Pauli58,AscoliMinardi}.

\medskip

In conclusion, a ghost is healthy in case a) and sick in cases b) and c), where it is degenerate with a normal state.
The eigenvalues of ${\cal H}$ are the same in classical physics and in both quantizations:
changing quantization changes how the instability appears, without removing it.
So the next crucial question is: what case is realized in the real theory of interest, 4-derivative gravity and
relativistic quantum field theory in general?
As we will see, in QFT the ghost generically falls into case c), which no redefinition of the norm can cure.
With negative energy the vacuum is degenerate with ghosts plus normal particles (section~\ref{sec:negEattempt});
with positive energy a ghost that can decay is degenerate with the continuum of its decay products (section~\ref{sec:FL}).
The following sections discuss how the various attempts deal with this degeneracy.


\section{Negative energy attempt}\label{sec:negEattempt}
Ref.~\cite{2007.05541} explored the quantization with positive norm and negative energy beyond quadratic order,
finding non-trivial results that agree with section~\ref{sec:negE}.

In classical mechanics with a few degrees of freedom, a weakly coupled ghost with non-degene\-rate frequencies does not run away.
Perturbation theory gives quasi-constants of motion that keep the energies of the individual degrees of freedom within a bounded range
for exponentially long times, as for the planets of the solar system.
Some of the physical systems listed in section~\ref{sec:intro}, such as an asteroid near the Lagrange point $L_4$, behave in this way.
Runaway can happen at strong coupling, or at resonances, where combinations of frequencies become degenerate.

In quantum mechanics the classical lock-down becomes meta-stability:
the runaway proceeds through tunnelling, exponentially suppressed at weak coupling, as for the decay of a false vacuum.
So, away from degeneracies, negative kinetic energy is not qualitatively worse than negative potential energy~\cite{2007.05541}.
Special examples of such `benign' ghosts are discussed in~\cite{hep-th/0407231,2110.11175,2301.11317,2108.06294,2305.09631,2408.16832,2604.21823,2604.21348,2610.10040}.

Field theory contains infinitely many modes, and thereby resonances.
A generic polynomial interaction couples ghost waves to normal waves resonantly whenever
the four-vectors of the ghost waves add up to those of the normal waves.
For example, normal waves can transfer negative energy into a ghost wave and into normal waves of higher energy.
In classical field theory this gives a non-linear instability, noticed in~\cite{2007.05541}:
the zero-field configuration still solves the classical equations, and the growth is seeded by non-vanishing initial amplitudes.
Numerical studies find that it can be mild, or strongly delayed, at small amplitudes and couplings~\cite{2504.11437,2509.18049}.
No thermal equilibrium exists: heat keeps flowing from ghost waves to normal waves, as this increases the entropy,
at a rate quadratic in the couplings rather than exponentially suppressed~\cite{2007.05541}.
In four-derivative gravity the ghost has only gravitational interactions, suppressed by the Planck mass,
and this classical runaway is slow on cosmological time-scales~\cite{2007.05541}.

The issue left open in~\cite{2007.05541} is quantum field theory, where the problem is fatal, and simple.
Quantising with negative energy and positive norm, the quanta carry the same four-momenta as the classical waves,
and quantum fluctuations seed the resonant instability, with no need for initial amplitudes.
The vacuum is degenerate with states of ghosts and normal particles with zero total four-momentum,
which form a non-compact set, as they can be boosted at will.
The perturbative vacuum decay rate thereby contains a divergent integral over boosts~\cite{astro-ph/0301273,hep-ph/0311312,hep-th/0505265,2007.05541}.
Garriga and Vilenkin~\cite{1202.1239} found that in 4 dimensions the rate becomes finite only if ghosts interact with normal particles
through non-local form factors, soft at high energy.
This is not the case of local theories, such as four-derivative gravity.
Ref.~\cite{2007.05541} compared the divergence to a similar one found in early computations of false-vacuum decay,
which disappears expanding around the Lorentz-invariant bounce of Coleman~\cite{ColemanFV},
and left open whether something similar holds for ghosts.
However, the same degeneracy also makes every normal particle unstable.
For example a normal particle $N$ at rest can decay into a ghost and two normal particles, $N\to gNN$,
with arbitrarily large ghost momentum, as the negative energy of the ghost compensates the positive energy of the normal particles.
The initial state is not Lorentz-invariant, so that the divergent integral over the ghost momentum is not an overcounting of boosts,
and the tree-level amplitude does not decrease at large momenta.

In conclusion,
the quantization with negative energy is not viable in local relativistic QFT.

\section{Positive energy and positivized norm attempt}\label{sec:FL}
The quantization with positive energy and indefinite norm of section~\ref{sec:2states} has been used as the starting point to define a related theory with positive norm.
We first show that this needs real energies (section~\ref{sec:partial}), and next that in QFT a ghost that can decay has complex energies (section~\ref{sec:FLbridge}).

\subsection{A positive norm needs real energies}\label{sec:partial}
The proposals of~\cite{0706.0207,1512.01237,2408.04089,2410.08278} for making sense of a theory with ghosts
keep $H$ and replace the indefinite norm with a positive one.
The idea is simplest in the basis of eigenvectors $|E_k\rangle$ of $H$, which have norm $\pm1$ when the energies $E_k$ are real:
flipping the sign of the negative norms, a state $\sum_k c_k|E_k\rangle$ gets the positive norm $\sum_k|c_k|^2$,
conserved because each $c_k$ only acquires a phase $e^{-iE_kt}$.
In other words, the new norm is $\langle\psi|C|\psi\rangle$, where the operator $C$ equals $+1$ on the eigenvectors of $H$ with positive norm
and $-1$ on those with negative norm, inserting the extra minus sign.
Since $C$ commutes with $H$, the new norm is conserved and the theory becomes equivalent to ordinary quantum mechanics.
This is the `$C$ operator' of $PT$-symmetric quantum mechanics~\cite{quant-ph/0208076,0706.0207}, also called the ghost operator associated to $H$ in~\cite{1709.04925} and  ghost parity in~\cite{2608.06605}.

This construction works in case a) of section~\ref{sec:2states}, but this is the case where the ghost was not a problem:
the classical motion is bounded (section~\ref{sec:classical}),
and also the quantization with negative energy is stable at quadratic order (section~\ref{sec:negE}).
Even in this case there is a price, discussed in appendix~\ref{sec:invert}: the canonical variables of the ghost are not self-adjoint with respect to the new positive norm
(for a free ghost $C$ is the parity, which anticommutes with $q$ and $p$), so they are not observables.

The construction fails in cases b) and c), where the ghost is a problem.
In case b) $H$ cannot be diagonalised, and its only eigenvector has zero norm.
In case c) $H$ has complex eigenvalues $E$, whose eigenvectors have zero norm, so that there is no sign to flip;
their components evolve as $e^{-iEt}$, growing as $e^{t\Im E}$, so that no positive norm can be conserved.
Since the eigenvalues of $H$ do not depend on which norm is used, no reformulation helps, local or not
(a conserved positive norm would make $e^{-iHt}$ unitary, and thereby $H$ self-adjoint with real eigenvalues):
what remains possible is to change the probability rule (section~\ref{sec:normop}), to restrict the space of states (section~\ref{sec:LW}),
or to give up a Hamiltonian evolution (section~\ref{sec:fakeon}).

\subsection{Complex energies in QFT: the Friedrichs--Lee bridge}\label{sec:FLbridge}
The key question for the positive norm is thus whether complex energies appear in QFT.
With positive energy, resonances arise within the standard kinematics.
Consider a ghost $g$ of mass $M$ at rest, that can decay into normal particles $N$ with opposite momenta and total energy $M$.

In ordinary QFT the Friedrichs--Lee (FL) model~\cite{Friedrichs,Lee54,Fano} describes decays and scattering
by mixing a discrete state with a continuum.
When generalised to QFT with ghosts~\cite{KallenPauli,Pauli58,Froissart59,Tanaka63,LeeWick,LeeWick2}, the FL model provides a bridge between the two classes of ghost attempts:
those formulated in terms of states, and those formulated in terms of propagators and their analytic properties.
We use the FL model to carry the analysis of section~\ref{sec:2states} over to QFT.


We consider one state $|g\rangle$ with energy $M$ and norm $\langle g|g\rangle=\sigma$ ($\sigma=-1$ for a ghost);
a continuum of states $|E\rangle$ with $\langle E|E'\rangle=\delta(E-E')$
(e.g.\ two or more normal particles with zero total momentum and energy $E$);
an interaction with matrix element $f(E)$ between $|g\rangle$ and $|E\rangle$.
The model allows to treat  the interaction as a mass mixing.
We can take $f$ real and positive by absorbing its phase into $|E\rangle$;
with our normalization $\Gamma(E)=2\pi f(E)^2$ is the golden-rule decay width.
It is the continuum limit, for level spacing $\delta E\to0$ with $\Gamma=2\pi f_i^2/\delta E$ fixed, of this Hamiltonian:
\beq
H=\begin{pmatrix}
M & f_1 & f_2 & \cdots & f_N\\
\sigma f_1 & E_1 & 0 & \cdots & 0\\
\sigma f_2 & 0 & E_2 & \cdots & 0\\
\vdots & \vdots & \vdots & \ddots & \vdots\\
\sigma f_N & 0 & 0 & \cdots & E_N
\end{pmatrix}.
\eeq
The first factor in the determinant of $z-H$
\beq
\det(z-H)= \left[z-M-\sigma\Sigma\right]  \prod_{i=1}^N(z-E_i),\qquad
\Sigma\equiv \sum_{i=1}^N\frac{f_i^2}{z-E_i}\eeq
implies that, for a ghost, $H$ acquires a complex pair of eigenvalues when the level spacing becomes smaller than the width, $\delta E\lesssim\Gamma$.
We next show how the same factor arises by computing directly in the continuum.
A generic state is written as $|\psi\rangle=c_g|g\rangle+\int dE\,c_E|E\rangle$.
Time evolution $i\,d|\psi\rangle/dt=H|\psi\rangle$
conserves the norm $\sigma|c_g|^2+\int dE\,|c_E|^2$:
\begin{equation}\label{eq:eqs}
i\dot c_g=Mc_g+\int dE\,f(E)\,c_E,\qquad i\dot c_E=E\,c_E+\sigma f(E)\,c_g ,
\end{equation}
We look for the eigenstates which evolve as $e^{-izt}$, where $z$ is a possibly complex eigenvalue
(denoted by $z$ to distinguish it from the real continuum energy $E$).
Inserting this time dependence into eq.\eq{eqs}, the second equation gives $c_E=\sigma f(E)\,c_g/(z-E)$, and the first then requires
\begin{equation}\label{eq:G}
z-M-\sigma\Sigma(z)=0,\qquad \Sigma(z)=\int dE\,\frac{f(E)^2}{z-E},\qquad
\Im\Sigma(E+i0)=- \frac{\Gamma(E)}{2}.
\end{equation}
The left-hand side of eq.\eq{G} has imaginary part $\Im z\,[1+\sigma\int dE\,f^2/|z-E|^2]$.

For a normal particle with $\sigma=+1$ it cannot vanish off the real axis: a normal particle has no complex eigenvalue, as $H$ is hermitian.
Decay arises as a superposition of states with real energy.\footnote{\label{fn:normaldecay}We here summarize the standard computation.
In the absence of bound states,
the scattering states are complete for $\sigma=+1$, so that $|g\rangle=\int dE\,c_g^*(E)\,|\psi_E\rangle$ is a superposition of real-energy eigenstates
with Breit--Wigner weights $|c_g(E)|^2$.
Its survival amplitude is their Fourier transform~\cite{FockKrylov},
$\langle g|e^{-iHt}|g\rangle=\int dE\,|c_g(E)|^2\,e^{-iEt}\approx e^{-i(M+\Re\Sigma)t-\Gamma|t|/2}$:
the decay is the dephasing of this superposition, and gives $|c_g|^2\approx e^{-\Gamma t}$ for $t>0$.
The exact $c_g(E)$ has no pole: the decay rate appears as a zero $z\approx M+\Re\Sigma-i\Gamma/2$ of $z-M-\Sigma(z)$
only after continuing $\Sigma(z)$ through the cut along the continuum (the `second sheet').}

For a ghost with $\sigma=-1$, weak coupling to an open channel with $f(M)\ne0$ gives a complex-conjugate pair on the physical sheet~\cite{Tanaka63,LeeWick},
\begin{equation}\label{eq:zpm}
z_\pm\approx M-\Re\Sigma(M)\pm\frac{i}{2}\Gamma(M),
\end{equation}
where $\Re\Sigma(M)$ is the principal-value integral.
This is the only complex pair of eigenvalues.\footnote{It follows from
Pontryagin's theorem~\cite{Pontryagin}
(a Hamiltonian self-adjoint with respect to a metric with $n$ negative directions has at most $n$ complex-conjugate pairs of eigenvalues)
taking into account that the ghost $|g\rangle$ is the only state with negative norm.}
Normalising their bare-ghost component as $c_g=1$, the corresponding eigenvectors are
\begin{equation}\label{eq:psipm}
  |\psi_\pm\rangle=|g\rangle-\int dE\,\frac{f(E)}{z_\pm-E}\,|E\rangle .
\end{equation}
They have zero norm and realise case c) of eq.\eq{H2} with $\kappa=\Im z_+\approx\Gamma/2$, in a two-dimensional subspace preserved by the time evolution.
Their difference $|\psi_+\rangle-|\psi_-\rangle$ is a purely continuum state with positive norm~\cite{2605.29047,2611.10128},
while their sum has negative norm.

Besides the isolated eigenvalues of eq.\eq{G}, for any real $z=E$ inside the continuum one can add to $c_{E'}$ a term $\delta(E'-E)$,
obtaining one scattering eigenstate for each $E$:
\begin{equation}\label{eq:scatt}
|\psi_E\rangle=|E\rangle+c_g(E)\left[|g\rangle+\sigma\int dE'\,\frac{f(E')}{E-E'+i0}\,|E'\rangle\right],\qquad
c_g(E)=\frac{f(E)}{E-M-\sigma\Sigma(E+i0)}=\frac{f(E)}{\Delta+i\sigma\Gamma/2},
\end{equation}
where $\Delta\equiv E-M-\sigma\Re\Sigma(E)$.
For both signs of $\sigma$ these states have positive norm, $\langle\psi_E|\psi_{E'}\rangle=\delta(E-E')$,
and their $g$ component $|c_g(E)|^2=(\Gamma/2\pi)/(\Delta^2+\Gamma^2/4)$ is a Breit--Wigner.
When $g$ is a normal particle this computation derives the standard expression for a resonant cross section 
as an infinite mixing of states~\cite{Fano}.

The state $|g\rangle$ is not a combination of $|\psi_+\rangle$ and $|\psi_-\rangle$ alone, as their continuum profiles have different dependence on $E$.
So $|g\rangle$ also has a component in the rest of the space, made of the scattering states\eq{scatt}, which have real energy and positive norm:
this component evolves as in an ordinary theory, while the component along $|\psi_+\rangle$ grows and dominates at late times.
The evolution operator thereby splits into the two zero-norm modes of the pair and the real-energy subspace~\cite{Tanaka63,LeeWick},
\beq\label{eq:split}
e^{-iHt}=\Pi_+\,e^{-iz_+t}+\Pi_-\,e^{-iz_-t}+\Pi_{\rm real}\,e^{-iHt},\qquad \Pi_\pm=\frac{|\psi_\pm\rangle\langle\psi_\mp|}{\langle\psi_\mp|\psi_\pm\rangle},
\eeq
where $\Pi_\pm$ project on $|\psi_\pm\rangle$, and
$\Pi_{\rm real}=1-\Pi_+-\Pi_-=\int dE\,|\psi_E\rangle\langle\psi_E|$ projects on the real-energy subspace, which has positive norm.

So in QFT a ghost that can decay is degenerate with the continuum of its decay products, and realises case c).
The complex pair\eq{zpm} has zero-norm eigenvectors, so that the positivized norm of section~\ref{sec:partial} does not exist:
in the language of $PT$-symmetric quantum mechanics~\cite{physics/9712001,quant-ph/0208076}, $PT$ symmetry is broken and no $C$ operator exists.
A $C$ operator was constructed for the Lee model~\cite{hep-th/0411064}, but only for a ghost that cannot decay and has real energy.
Even such a ghost becomes degenerate with normal states when one more particle is present, and no physical interpretation was found~\cite{KallenPauli}.

\begin{figure}[t]
\centering
$$\includegraphics[width=\textwidth]{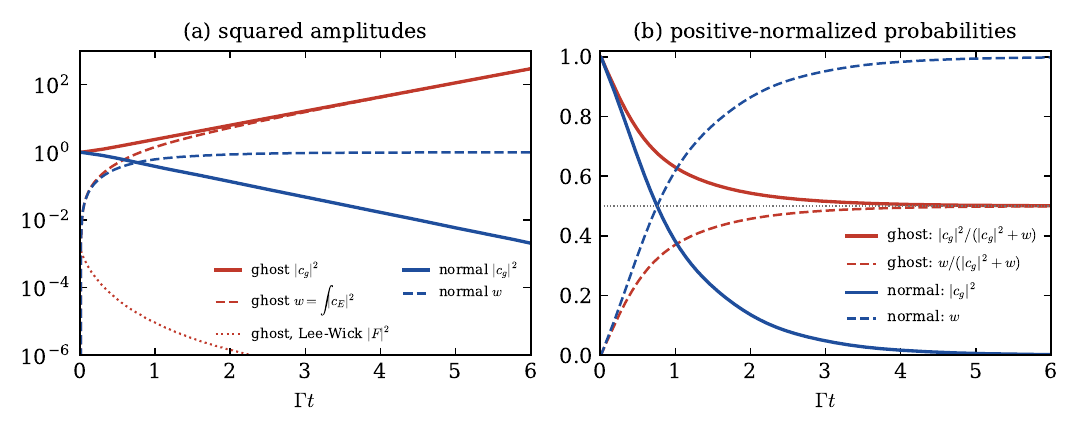}$$
\caption{\em\label{fig:time}Evolution of the state $|g\rangle$ in the Friedrichs--Lee model, for a decay into two particles of mass $m=M/4$:
$f(E)^2=(\Gamma/2\pi)\,\beta(E)/\beta(M)$, where $\beta(E)=\sqrt{1-4m^2/E^2}$ is the two-body phase space and $\Gamma=M/10$.
The logarithmically divergent mass shift is renormalised, such that $M$ is the physical mass ($\Re z_+=M$ for the ghost, and the Breit--Wigner peak for the normal state).
(a) Ghost: $|c_g|^2$ and the weight $w$ of its decay products grow as $e^{\Gamma t}$ with $|c_g|^2=1+w$, while the Lee--Wick amplitude $F$, obtained integrating the propagator along the real axis~\cite{LeeWick} (section~\ref{sec:LW}),
contains no exponential for $t>0$ and is negligible;
normal state: $|c_g|^2\approx e^{-\Gamma t}$.
Curves: exact evolution of the discretised continuum, stable under refinement.
(b) Positive-normalised probabilities (section~\ref{sec:normop}): the ghost freezes at $p_g=1/2$.}
\end{figure}

\section{Positive energy and indefinite norm attempt}\label{sec:indef}
The discussion above shows that the attempt to use the indefinite-norm theory to build a related positive-norm theory
does not work in QFT.
As a next attempt, we try to keep the indefinite norm.
We first compute how a ghost evolves, which does not depend on the interpretation, and then try to interpret it.

\subsection{Ghost decay}
Consider the state $|\psi(t)\rangle=c_g(t)|g\rangle+\int dE\,c_E(t)|E\rangle$ that starts as the ghost, $|\psi(0)\rangle=|g\rangle$,
and denote by $w=\int dE\,|c_E|^2$ the weight of its decay products.
For a normal particle the conserved norm gives $|c_g|^2+w=1$: the more the particle decays, the less of it remains~\cite{FockKrylov}.
For a ghost it instead gives
\begin{equation}\label{eq:sumrule}
|c_g(t)|^2=1+w(t) \ge 1:
\end{equation}
the more the ghost decays, the more ghost there is.
Fig.\fig{time}a shows the exact evolution for a ghost of mass $M$ that decays into two normal particles of mass $m=M/4$,
so that $f(E)^2$ is proportional to their two-body phase space, $\sqrt{1-4m^2/E^2}$, which vanishes at the threshold $E=2m$:
both $|c_g|^2$ and $w$ grow as $e^{\Gamma t}$ (the `anti-instability' of~\cite{2402.15956}),
while a normal state with the same coupling decays as $e^{-\Gamma t}$.
The growth is understood by writing $|g\rangle$ in terms of the eigenstates of $H$, the pair $\psi_\pm$ and the scattering states\eq{scatt},
\begin{equation}\label{eq:gdec}
|g\rangle=Z\,|\psi_+\rangle+Z^*|\psi_-\rangle-\int dE\,c_g^*(E)\,|\psi_E\rangle .
\end{equation}
Here $Z=-\sfrac{1}{\langle\psi_-|\psi_+\rangle}=\sfrac{1}{(1+\Sigma'(z_+))}$ 
is the residue of the ghost propagator $\langle g|(z-H)^{-1}|g\rangle=-1/(z-M+\Sigma(z))$ at the pole $z_+$, up to its sign.
The two terms have norms $-2\Re Z$ and $C=\int dE\,|c_g(E)|^2$.\footnote{$\langle g|g\rangle=-1$ gives
the sum rule $1+C=2\Re Z$ obeyed by the spectral weights of the dressed ghost propagator~\cite{2501.04097}.}
For a narrow width, such that $f^2$ and $\Sigma$ vary little across the peak, $Z\approx C\approx1$, and the two terms have norms $\approx-2$ and $\approx+1$.

Evolving each eigenstate in eq.\eq{gdec} with its phase $e^{-iHt}$, the bare-ghost component becomes
\beq\label{eq:cgt}\begin{aligned}
c_g(t)&=Z\,e^{-iz_+t}+Z^*e^{-iz_-t}-\int dE\,|c_g(E)|^2\,e^{-iEt}\\
&\approx e^{-i\Re z_+t}\big(e^{\Gamma t/2}+e^{-\Gamma t/2}-e^{-\Gamma|t|/2}\big)=e^{-i\Re z_+t+\Gamma|t|/2}.
\end{aligned}\eeq
The term from normal states $\psi_E$
is the survival amplitude of a normal Breit--Wigner resonance (see footnote~\ref{fn:normaldecay}), which decays by dephasing.
For $t>0$ it cancels the decaying mode $\psi_-$, leaving the growing mode $\psi_+$;
for $t<0$ the roles of $\psi_\pm$ are exchanged, so that the ghost grows in both time directions.
So a ghost behaves as a normal resonance with norm $+1$, which decays, plus a pair with norm $-2$, which grows.
This narrow-width result agrees with the exact evolution in fig.\fig{time}a, where $f^2$ varies with energy.
The decomposition into a real-frequency contribution and growing and decaying pole terms is already explicit in~\cite{Tanaka63,LeeWick};
the growth preserves the indefinite norm and by itself is not a statement about positive measurement probabilities~\cite{BoulwareGross}.

The same holds for any initial state with a component along $\psi_+$, including a generic state of normal particles with energy around $M$:
it evolves towards the direction of $\psi_+$, with a growing coefficient.

This FL computation  does not suffer from an issue that affects related QFT computations.
There the dressed propagator is obtained by summing the geometric series of self-energy insertions, which diverges near the peak.
For a normal particle the sum is defined there by analytic continuation, but for a ghost this is not justified,
because of the complex pair on the physical sheet~\cite{2501.04097}.
In the FL model the propagator $\langle g|(z-H)^{-1}|g\rangle=\sigma/(z-M-\sigma\Sigma(z))$ instead follows exactly from eq.\eq{eqs},
and the evolution at any finite time is computed directly.

\subsection{Resonant ghost production in scattering}\label{sec:scattering}
Consider the resonant process $NN\to g\to NN$: two normal particles $N$
collide with centre-of-mass energy $E$ around $M$.
Their state evolves with $e^{-iHt}$, which eq.\eq{split} splits into a real-energy part and the pair.
We discuss the two parts in turn.

The real-energy part is described by the scattering states\eq{scatt}, which give the $S$-matrix
\begin{equation}\label{eq:S}
S(E)=1-2\pi i\,T(E)=\frac{\Delta-i\sigma\Gamma/2}{\Delta+i\sigma\Gamma/2}.
\end{equation}
It is read from the outgoing waves $\propto1/(E-E'+i0)$ in eq.\eq{scatt}, whose on-shell part $-i\pi\,\delta(E-E')$ adds $-2\pi i\,T$ to the incoming pair, with
\beq T(E)=\sigma f(E)\,c_g(E)=f(E)\,G_g(E+i0)\,f(E),\qquad G_g(z)=\langle g|(z-H)^{-1}|g\rangle=\frac{\sigma}{z-M-\sigma\Sigma(z)}.\eeq
This is the usual resonant amplitude: the pair couples to $g$ with matrix element $f$, and $g$ propagates with $G_g$,
whose residue $\sigma$ is negative for a ghost.
For both signs of $\sigma$, $S$ is unitary and gives the Breit--Wigner profile $|1-S|^2=\Gamma^2/(\Delta^2+\Gamma^2/4)$.
The phase distinguishes them.
Writing $S=e^{2i\delta}$ and treating the width and mass shift as constant across a narrow peak, eq.s\eq{scatt} and \eq{S} give
\begin{equation}\label{eq:delay}
  \frac{1}{\pi}\frac{d\delta(E)}{dE}\approx\sigma\,|c_g(E)|^2 .
\end{equation}
The phase slope thus measures the signed weight of $|g\rangle$ in the scattering ket.
The Wigner delay $2\,d\delta/dE$  reaches $4/\Gamma$ at the peak for a normal level and $-4/\Gamma$ for a ghost~\cite{Wigner55}.
This is the shift in arrival time of an outgoing packet in this partial wave, relative to free propagation: a negative delay means acausal advance.\footnote{
The Wigner time delay is measurable in favourable processes from the interference with a known amplitude.
For example, in $e^+e^-\to\mu^+\mu^-$ photon exchange interferes with $Z$ exchange: 
LEP measured this interference through the energy dependence of differential cross sections~\cite{L3interference}.}

For a normal resonance ($\sigma=+1$) there is no pair, and $S(E)$ describes the whole evolution:
the scattering states are complete (footnote~\ref{fn:normaldecay}), so that any packet of normal particles is a superposition of them.
For a ghost, a packet of normal particles $\int dE\,\phi(E)\,|E\rangle$ also has a component along the growing mode $\psi_+$,
determined by its overlap with $\psi_-$, where $\langle\psi_-|E\rangle=-f(E)/(z_+-E)$.
This component is negligible while the packets are far apart, and is excited when they collide.
Initially the ghost amplitude is zero and the normal pair has unit weight, $c_g=0$ and $w=1$.
After the collision $\psi_+$, which contains both the ghost and normal particles, dominates:
its ghost and normal-pair amplitudes grow together as $e^{(\Im z_+)t}$, even after the incident packets have passed through each other.
At late times both weights grow at rate $2\Im z_+\approx\Gamma$, while their difference $w(t)-|c_g(t)|^2=1$ is conserved.

So the Hamiltonian evolution of normal particles prepared at a finite time is the unitary $S(E)$ plus a growing mode,
as for the ghost decay in eq.\eq{cgt}.
Keeping only $S(E)$ requires removing the growing mode: this is the Lee--Wick condition (section~\ref{sec:LW}).

\subsection{Probabilities with a norm operator}\label{sec:normop}
In the previous subsections we computed the time evolution of states in decays and scatterings.
It cannot be turned into decay and scattering probabilities, because the conserved norm is indefinite.

We here apply the proposal of~\cite{1709.04925,2012.11608,2404.08034}.
It derives the Born rule from its deterministic part applied to repeated measurements:
the probabilities of the outcomes of a measurement are the relative frequencies $p_i=|c_i|^2/\sum_j|c_j|^2$,
where $c_i$ are the components of the state along the eigenstates of the measured observable.
This amounts to a positive norm built from these eigenstates (a `norm operator'),
which exists for observables whose eigenstates have non-zero norm, even if the Hamiltonian has complex eigenvalues.
By construction the probabilities of the outcomes of each measurement sum to one, but each observable comes with its own positive norm.
For a measurement that distinguishes a ghost from a normal pair, the ghost probability is
\begin{equation}\label{eq:pS}
p_g=\frac{|c_g|^2}{|c_g|^2+w},
\end{equation}
where $w$ is the weight of normal particles.
If the initial state is a ghost, eq.\eq{sumrule} gives $|c_g|^2=1+w$, so that $p_g=(1+w)/(1+2w)$ starts from 1 and decreases towards $1/2$ as $w$ grows.
The two-state system of section~\ref{sec:2states} shows how the three cases behave.
There, starting from a ghost, $w=|c_n|^2=|U_{12}(t)|^2$ is the same function
that gives the number of pairs $\med{N_n}$ produced from the vacuum in section~\ref{sec:negE}.

With a real spectrum (case a) the energy eigenstates have norm $\pm1$: the norm operator of $H$ commutes with $H$,
so that energy probabilities are conserved~\cite{1709.04925}.
The weights remain bounded and $p_g$ oscillates, remaining bounded away from $1/2$.

In case b) $w=|\lambda|^2t^2$, and $p_g$ approaches $1/2$ as $1/t^2$.

With a complex spectrum (case c, realised in QFT) the state approaches $\psi_+$,
so the probabilities of any observable with a norm operator approach their values in $\psi_+$:
this is an attractor reached once the growing mode dominates.
For the incident pair, $w=1+|c_g|^2$, so $p_g$ starts at zero and approaches $1/2$ from below if the growing mode is excited.
For an initial ghost $p_g\ge 1/2$~\cite{1709.04925}, and the same limit is approached from above, as shown in fig.\fig{time}b.
Thus the two outcomes become equally probable even as both weights continue to grow.

So the norm operator does not remove the instability, but turns it into a different problem.
The probabilities still sum to one, since the exponentially growing weights cancel in their ratios. However,
the energy eigenstates $\psi_\pm$ have zero norm, so that no norm operator can be associated with the energy,
which loses its probabilistic interpretation~\cite{1709.04925}.
Furthermore, the growth is observable.
Ref.~\cite{1709.04925} argued that the factors $e^{\pm\kappa t}$ (here $\kappa\approx\Gamma/2$) leave physics unaffected, because
a pair of complex eigenvalues $\bar E\pm i\kappa$ corresponds to $H=\bar E+\kappa L$, where $L$ generates
the $\U(1,1)$ boosts that preserve the indefinite norm.
This holds for observables that commute with such boosts, like $H$ itself, which cannot distinguish the ghost from the normal state.
An observable that distinguishes them, such as the number of normal particles, measures the boost:
its probabilities run to an attractor that forgets the initial state.
Physically, normal particles that collide at the resonance end up, at late times and however weak the coupling,
as a ghost with probability $1/2$, while a normal particle decays with probability one.
The degeneracy also exacerbates the problem of superluminal signalling that affects the modified Born rule~\cite{Gisin,Polchinski,1312.3395,1709.04925}.



\section{The Lee--Wick attempt}\label{sec:LW}
The previous attempts tried to re-interpret the ghost.
The next two try to keep it out of the physical states, while preserving its desirable feature (a renormalizable theory of gravity):
Lee--Wick (this section) and the fakeon (section~\ref{sec:fakeon}).

Lee and Wick~\cite{LeeWick} assumed that the ghost is an unstable resonance that never appears among the asymptotic states,
and computed how it affects scatterings among normal particles, bypassing the issue of defining probabilities for ghost states.
Working with states, as in section~\ref{sec:FLbridge}, they noticed that the degeneracy of the ghost with the continuum turns its energy into a complex pair,
postulated that only the real-energy eigenstates are physical,
and showed that the resulting $S$-matrix is unitary provided all real-energy eigenstates of the full Hamiltonian have positive norm~\cite{LeeWick,LeeWick2}.
The corresponding rules for propagators and integration contours followed~\cite{LeeWick,CLOP};
in particular, Cutkosky, Landshoff, Olive and Polkinghorne (CLOP) prescribed how to integrate when the complex poles of two ghost lines trap the integration contour~\cite{CLOP}.

This works for one ghost, at the price of microscopic acausality (section~\ref{sec:LWone}), but not for two ghosts (section~\ref{sec:2ghosts}).

\subsection{One ghost}\label{sec:LWone}
The intuitive picture is simple.
A normal resonance is excited by the incoming wave and rings down afterwards.
A ghost coupled to its decay products cannot ring down: its amplitude grows towards the future (section~\ref{sec:scattering}).
The only bounded way of including it is to fix it in the future and let it ring down towards the past, so that the ghost carries the reversed arrow of time~\cite{1908.02416,1908.04170}.
The reversed arrow is a Lorentz-invariant notion: a ghost with momentum $\vec p$ has energy $\sqrt{\vec p^{\,2}+M^2\pm iM\Gamma}\approx E_p\pm i\gamma(p)$,
with $\gamma(p)\approx M\Gamma/2E_p$, and the imaginary part of its four-momentum is timelike, so that the sign of $\Im E$ is the same in all frames.

Because of the degeneracy, the ghost is not an isolated state:
its evolution is carried by the pair $\psi_\pm$ of eq.\eq{psipm}, which contains both the bare ghost and normal particles.
Realising the reversed arrow of time thereby means removing the growing mode $\psi_+$ excited in collisions (section~\ref{sec:scattering}).
Let $\Psi_{\rm sc}(t)$ be the superposition of real-energy scattering states with a given incoming packet of normal particles.
Adding the growing mode $\psi_+$ gives
\begin{equation}\label{eq:freedom}
\Psi_C(t)=\Psi_{\rm sc}(t)+C\,e^{-iz_+t}\psi_+
\end{equation}
which has the same incoming packet for every $C$, since the added term vanishes in the remote past.
The conserved norm is independent of $C$, since $\psi_+$ has zero norm and is orthogonal to the scattering states.
The other mode $\psi_-$ decays towards the future but grows in the past, so the incoming packet already excludes it.
Lee and Wick set $C=0$, as in the Lippmann--Schwinger solution with $+i0$, by postulating that only real-energy eigenstates are realised,
which they recognised as a departure from the usual quantum mechanics~\cite{LeeWick}.
Since the excluded mode grows towards the future, this amounts to requiring the solution to remain bounded in the far future:
a final condition~\cite{Pauli58,BoulwareGross}.
Pauli already fixed an initial ghost admixture by a condition imposed at a later time~\cite{Pauli58}.
Lee and Wick also found that a normal state evolved from the remote past acquires a component along $\psi_+$ that grows exponentially,
and subtracted it by hand~\cite{LeeWick}.
Kubo and Kugo~\cite{2308.09006} showed that energy conservation alone does not forbid collisions of normal particles from producing ghost states with complex energies.

The postulate restricts the physical kets to the real-energy subspace, orthogonal to the pair:
it keeps $\Pi_{\rm real}\,e^{-iHt}$ in eq.\eq{split} and removes the pair.
This restriction is forced if one wants a Hamiltonian evolution with positive norm.
Kets of normal particles alone do not form a subspace invariant under the evolution:
eq.\eq{eqs} gives $i\dot c_g=\int dE\,f\,c_E\neq0$, so a ghost component is created whenever normal particles interact,
and projecting it away at the final time does not conserve the norm, which for normal particles grows as $\int dE\,|c_E|^2=\hbox{const}+|c_g|^2$.
A closed subspace that is positive in the original inner product and invariant in both time directions cannot contain a component along $\psi_+$ or $\psi_-$:
rescaling the evolution and taking the corresponding large-time limit would put the zero-norm eigenvector itself in that subspace.
Every such subspace thereby lies within the real-energy subspace.
This is due to the degeneracy: without it (case a) the ghost is an eigenstate of $H$,
and its orthogonal complement is an invariant subspace with positive norm and without acausality (section~\ref{sec:partial}).

\smallskip

What would be observed?
The retained scattering states $\psi_E$ still mix with the bare ghost and give $S=(\Delta+i\Gamma/2)/(\Delta-i\Gamma/2)$ by eq.\eq{S}.
The narrow elastic peak in $|S-1|^2$ thus keeps its Breit--Wigner shape, with the reversed phase motion of eq.\eq{delay}:
a negative Wigner delay, i.e.\ a time advance~\cite{Coleman,0805.2156}.
Since the ghost mixes with normal particles, their scattering becomes acausal:
the final particles can emerge before the initial particles collide, by a time of order $1/\Gamma$.\footnote{This is analogous to a classical problem.
The equation of motion of a charge that feels the force due to its own radiation has runaway solutions.
Dirac eliminated them by imposing that the acceleration vanishes in the far future.
The price is that the charge starts accelerating before the external force acts~\cite{Dirac38,Coleman}.}
Lee and Wick~\cite{LeeWick} found that the shift of the packet centre is at most comparable to its spatial width,
and argued that $|\psi(r,t)|^2$ loses its usual probability interpretation at separations $r\lesssim 1/\Gamma$.
At colliders the mean displacement of the decay vertex is in the acausal direction $-\vec p/M\Gamma$~\cite{0908.2446}.

In terms of propagators, a pole $i/(E-z)$ evaluated along the real axis of $E$ corresponds, in time,
to $\theta(t)\,e^{-izt}$ if $\Im z<0$ (retarded) and to $-\theta(-t)\,e^{-izt}$ if $\Im z>0$ (advanced):
in both cases the mode decays away from the time of the interaction, so that $\psi_+$ is propagated backward in time~\cite{0805.2156,2510.05204}:
a resonance that decays before being produced (`Merlin modes'~\cite{1908.02416}).
For a bare ghost source, removing this mode from eq.\eq{cgt} at $t>0$ leaves the decaying mode $\psi_-$ and the normal resonance,
which cancel for $t>0$ up to corrections of order $1-Z$.
So the Lee--Wick amplitude $F$, obtained integrating the propagator along the real axis~\cite{LeeWick}, contains no exponential for $t>0$ and is negligible,
as shown by the dotted curve in fig.\fig{time}a.

\smallskip

Finally, $\psi_+$ is not a pure ghost, so removing it also involves normal particles.
The future condition does not forbid any packet $\int dE\,\varphi(E)|E\rangle$ of normal particles, but fixes the ghost component that dresses it~\cite{0810.1928}:
\beq c_g=-\int dE\,\frac{f(E)}{z_+-E}\,\varphi(E).\eeq
Since $\psi_\pm$ have zero norm, $|c_g|^2\le\int dE\,|\varphi|^2$, so that the total norm cannot become negative.
The dressing is negligible while the particles are far apart, so that it does not affect scattering.
The price is that the ghost amplitude is not a free initial condition, just as Dirac's condition fixes the initial acceleration of a charge.
Also for a normal unstable particle a bare state prepared at finite time differs from an incoming scattering state~\cite{2611.26844}.

\subsection{Two ghosts: unitarity violation}\label{sec:2ghosts}
The Lee--Wick condition removes the growing mode of one ghost.
This is no longer enough with two ghosts: when one grows and the other decays, their total energy is real, so that the condition does not remove them.
One of these states has negative norm, and keeping them spoils the conservation of probability among normal particles~\cite{GleesonSudarshan,2308.09006}.
Our new result is that four-derivative gravity produces the negative-norm state (section~\ref{sec:Agravity}), so that no symmetry forbids it.

\subsubsection{Real-energy states}\label{sec:2ghoststates}
Consider two ghosts of equal mass and width moving with opposite momenta $\vec p$ and $-\vec p$ in their centre-of-mass frame.
In the two states $\psi_+\otimes\psi'_-$ and $\psi_-\otimes\psi'_+$ the exponential growth of one mode exactly compensates the decay of the other.
Both states have real energy $z_+(\vec p)+z_-(-\vec p)=2\Re z_+(\vec p)$ and zero norm.
With the normalisation of eq.\eq{psipm}, $\langle\psi_-|\psi_+\rangle=-1/Z$, so their sum and difference obey
\begin{equation}\label{eq:SA}
\begin{aligned}
S&=\psi_+\otimes\psi'_-+\psi_-\otimes\psi'_+,\qquad &\langle S|S\rangle&=+2/|Z|^2,\\
A&=\psi_+\otimes\psi'_--\psi_-\otimes\psi'_+,\qquad &\langle A|A\rangle&=-2/|Z|^2 .
\end{aligned}
\end{equation}
Both combinations remain bounded in the past and in the future. 
The Lee–Wick boundary condition therefore excludes neither of them, despite the negative norm of $A$.

Pauli asked if such states exist~\cite{Pauli58}, Ascoli and Minardi found them for two static ghosts~\cite{AscoliMinardi}, and they were later studied in~\cite{Tanaka63,GleesonSudarshan,2308.09006}.
The state $A$ violates a sufficient condition of Lee and Wick's unitarity proof~\cite{LeeWick,LeeWick2}, which requires all real-energy states to have positive norm.

\subsubsection{Four-derivative gravity produces the negative-norm state}\label{sec:Agravity}
Holdom proposed to save unitarity through a symmetry that exchanges the growing ghost with the decaying one, so that normal particles never produce $A$~\cite{2609.04342}.
We find that four-derivative gravity does not respect it.

A contact interaction creates two bare ghosts, and thereby $S$ only, since the component with two bare ghosts cancels in $A$.
The exchange of a particle, instead, depends on how the energy is shared between the two ghosts, and thereby on which one grows.
The simplest example in gravity is the collision of two scalarons that produces two spin-2 ghosts with helicities $+2$ and $-1$, as only the exchange of a scalaron contributes.
In appendix~\ref{sec:spinTwoGhost} we find that the amplitudes for producing $A$ and $S$ are in the ratio
\beq\label{eq:AoverS}
\frac{{\cal A}_A}{{\cal A}_S}=-i\frac{\Gamma}{2M}\,\frac{s-4M^2}{s+\Gamma^2}\neq0
\eeq
in all their partial waves, starting from $J=4$.
The production of $A$ is suppressed by the ghost width, but does not vanish. Loop corrections cannot cancel it.

\begin{figure}[!tp]
\centering
$$\includegraphics[width=0.9\textwidth]{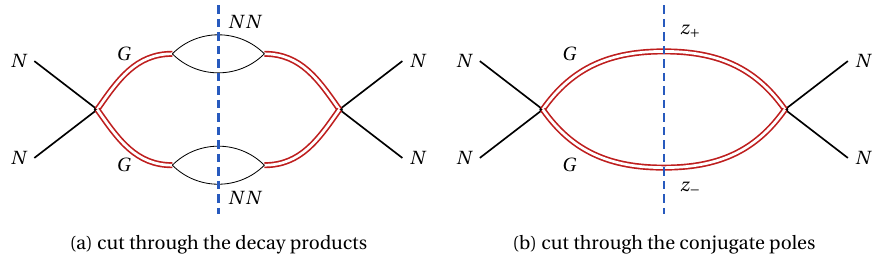}$$
\caption{\em\label{fig:bubble}Loop with two ghosts, contributing to the forward scattering of two normal particles $N$.
We denote as $G$ the ghost in relativistic theories, and as $g$ the ghost state of the Friedrichs--Lee model.
Double lines are ghost propagators dressed by the decay $G\to NN$, and dashed lines are cuts on the real axis of the total energy.
(a) The cut through the decay products gives the production of normal particles, $NN\to GG\to(NN)(NN)$.
(b) The cut through the conjugate poles, $(z_+,z_-)$ plus $(z_-,z_+)$, gives the real-energy pairs $S$ and $A$ with the signed weight of eq.\eq{pairCut}.
The fakeon prescription removes the cut (b) (section~\ref{sec:fakeonPairs}).}
\end{figure}

\subsubsection{Probability balance and boundary prescriptions}\label{sec:2ghostunitarity}
When the channels $S$ and $A$ open, do the probabilities of normal final states still add up to one?
It is known that they do not, if $S$ and $A$ are treated as outgoing states~\cite{GleesonSudarshan,2308.09006}.
The reason is general.
The Lee--Wick condition keeps the states with real energy, and time evolution conserves their indefinite norm.
Such states are the normal particles, the pairs $S$ with positive norm, and the pairs $A$ with negative norm.
So an initial state of normal particles gives
\begin{equation}\label{eq:sourceInclusive}
P_{\rm normal}+P_S-P_A=1,
\end{equation}
where $P_{\rm normal}$ is the total probability of normal final states, and $P_S,P_A\ge0$ are the weights of the two pairs.

What determines $P_S$ and $P_A$?
Write $u=\psi_+\otimes\psi'_-$ and $v=\psi_-\otimes\psi'_+$, so that $S=u+v$ and $A=u-v$.
Since $u$ and $v$ have zero norm and $\langle u|v\rangle=1/|Z|^2$, the projector onto the real-energy pair states is
\begin{equation}\label{eq:pairProjector}
\Pi_{\rm pair}=|Z|^2\big(|u\rangle\langle v|+|v\rangle\langle u|\big)=\frac{|Z|^2}{2}\big(|S\rangle\langle S|-|A\rangle\langle A|\big).
\end{equation}
Let $|V\rangle$ be the state produced by an interaction, and ${\cal A}_{+-}\equiv\langle v|V\rangle$ and ${\cal A}_{-+}\equiv\langle u|V\rangle$ the amplitudes for producing two ghosts such that the first, or the second, grows.
The pairs then contribute to the norm as
\begin{equation}\label{eq:pairCut}
\langle V|\Pi_{\rm pair}|V\rangle=2|Z|^2\,\Re\big({\cal A}_{+-}{\cal A}^*_{-+}\big)=2|Z|^2\big(|{\cal A}_S|^2-|{\cal A}_A|^2\big),\qquad {\cal A}_{S,A}=\frac{{\cal A}_{+-}\pm {\cal A}_{-+}}{2}.
\end{equation}
This is the interference between the two assignments: the symmetric part produces $S$ and the antisymmetric part produces $A$.
The same structure appears in Holdom's pair-based perturbation theory~\cite{2609.04342}.
Fig.\fig{bubble} shows an example: a loop with two ghosts can be cut through their decay products, which are normal particles, or through the pair itself.
In appendix~\ref{sec:bubble} we verify the above results in this toy model.

Probability among normal particles is conserved only if the pairs are not produced, or if their contributions cancel.
In general this does not happen:
\begin{itemize}
\item A contact interaction does not distinguish the two assignments, ${\cal A}_{+-}={\cal A}_{-+}$.
Only $S$ is produced, and normal particles have a probability deficit $P_S$. Kubo and Kugo found this positive pair contribution~\cite{2308.09006}.
It is not small: in the toy model, for a narrow ghost and well above threshold, the pair is twice as probable as the normal decay products of the two ghosts.
\item In odd partial waves of identical scalar ghosts only $A$ is produced, and normal probabilities exceed one by $P_A$.
This happens in the $p$ wave of the exchange vertex of appendix~\ref{sec:scalarGhost} with unequal incident masses.
Gleeson and Sudarshan found an excess already in elastic scattering, $|S_{NN}|>1$~\cite{GleesonSudarshan}.
\item In the four-derivative gravity process of section~\ref{sec:Agravity} both $S$ and $A$ are produced.
Eq.\eq{AoverS} gives $P_A/P_S=|{\cal A}_A/{\cal A}_S|^2<\Gamma^2/4M^2$, so the net effect is a deficit.
\end{itemize}
Wave packets do not help: since energy is conserved, their $P_{\rm normal}$ is the average of the above result over their energy spectrum.
The excess is a form of superradiance, as for the ergoregion modes of the introduction:
normal particles are amplified, while the conserved indefinite norm is balanced by the negative-norm channel.
Normal unstable particles have no such problem: their poles lie on the unphysical sheet, so that their decay products give the full probability~\cite{2505.10890}.

\smallskip

What can be done?
The Lee--Wick condition does not fix the boundary conditions of the real-energy pairs, which remain bounded whether they propagate forward, backward or as standing waves.
Outgoing pairs are described by $1/(\Delta+i0)={\rm PV}(1/\Delta)-i\pi\delta(\Delta)$, where $\Delta$ is $\sqrt{s}$ minus the energy of the pair, and the $\delta$ term gives their production.
Replacing it by $\eta_j\,\delta(\Delta)$, with $\eta_j=1,-1,0$ for outgoing, advanced and standing-wave propagation of $j=S,A$, gives
\begin{equation}\label{eq:boundaryInclusive}
P_{\rm normal}-1=\eta_AP_A-\eta_SP_S .
\end{equation}
The possible choices are:
\begin{itemize}
\item Standing waves, $\eta_S=\eta_A=0$.
This is the only possibility if only normal particles are counted, and sources excite $S$ and $A$ independently.
It removes the pairs from the final states, but keeps their virtual effects.
It is the prescription for shadow states~\cite{GleesonSudarshan,GMRS}, and also the fakeon prescription at this threshold (section~\ref{sec:fakeonPairs}).
The CLOP contour likewise gives no outgoing pairs~\cite{0805.2156}.

\item Counting $S$ as a physical outgoing state, $\eta_S=1$, provided that $A$ is never produced from normal states.
Holdom imposes this as a superselection rule~\cite{2609.04342}, that four-derivative gravity does not respect (section~\ref{sec:Agravity}).

\item Reversing the arrow of $A$, $\eta_A=-1$.
This would turn the excess into a deficit, but it fixes an incoming $A$ component by the later collision.
Since $A$ has real energy, this component persists into the asymptotic past.
\end{itemize}

\subsubsection{Lorentz invariance and acausal tails}\label{sec:2ghostlorentz}
The existence of bounded states with negative norm and real total four-momentum does not depend on the frame,
but their description in terms of ghosts with real momenta does, and this underlies the frame dependence found by Nakanishi~\cite{Nakanishi,Nakanishi72} and confirmed in~\cite{GMRS}.
In a frame where the pair moves, two ghosts with real momenta have in general $|\vec p|\neq|\vec p\,'|$, so that $\psi_+\otimes\psi'_-$ grows or decays;
boosting a conjugate pair from the centre-of-mass frame keeps its total four-momentum real but gives complex momenta to the individual ghosts.
Selecting bounded states with real momenta thereby gives different restrictions in different frames.
Restoring Lorentz invariance requires complex momenta and deformed integration contours~\cite{CLOP,LeeWickLorentz,0805.2156}.

The same happens with more ghosts.
A ghost with real momentum $\vec p$ has $\Im E=\pm M\Gamma/2E_p$, so that three ghosts $(+,+,-)$ have real total energy when $1/E_1+1/E_2=1/E_3$, which is possible from centre-of-mass energy above $5M$.
This threshold is an artefact of selecting real momenta~\cite{Nakanishi,2503.01841}.
In a Lorentz-invariant treatment the threshold of a loop lies where $\sqrt{s}$ equals the sum of the complex masses $M\pm i\Gamma/2$ of its ghost lines:
it is real only for equal numbers of each kind~\cite{1801.00915}.
So three ghosts give no real threshold, while four ghosts do.
They can have real total energy with no pair of real energy, beyond the pairwise restriction of~\cite{2609.04342}.

\smallskip

Pairs also give a longer acausality, even when unitarity is respected.
Grinstein, O'Connell and Wise~\cite{0805.2156} computed the one-loop scattering of normal wave packets in a Lee--Wick O$(N)$ model,
where the contact interaction produces $S$ only and the CLOP contour gives no outgoing pairs. At large $N$ they found a unitary $S$-matrix among normal particles.
The acausal contribution of a single ghost decays exponentially with time, while the pair threshold gives a tail in the amplitude that only falls as $1/|t|^3$,
since the growth of one ghost compensates the decay of the other.

\medskip

In summary, the Lee--Wick condition is not enough with two ghosts.
If the pairs are kept as outgoing states, probability among normal particles is not conserved.
If they are selected through ghosts with real momenta, Lorentz invariance is lost.
The CLOP contour avoids both problems in the simplest graph, but it is ambiguous when the two ghosts have different masses~\cite{1703.04584},
and it is implemented graph by graph, with no known non-perturbative formulation~\cite{BoulwareGross}.
What unitarity among normal particles requires is standing waves for the pairs~\cite{GMRS}.
The fakeon provides them, at the price of analyticity~\cite{1704.07728,2503.01841}.

\section{The fakeon attempt}\label{sec:fakeon}
The fakeon starts from what ghost pairs need: \cite{1703.04584} reformulated Lee--Wick theories, 
finding a Lorentz-invariant prescription for the thresholds of ghost pairs that gives the desired standing waves.
Anselmi then imposed the same rule on any ghost~\cite{1704.07728,1801.00915},
including one with real mass as in four-derivative gravity.
The resulting `fake particle' mediates virtual effects, but never appears in the physical spectrum:
at tree level its propagator is the principal value, the time-symmetric average of the Feynman and anti-Feynman prescriptions;
in loops, the cuts that would put the ghost on shell are omitted.
These rules satisfy the optical theorem order by order in perturbation theory, with only normal particles in the sum over final states~\cite{1704.07728,2109.06889},
and violate microcausality at short scales~\cite{1809.05037}.
The tree-level ghost propagator
\beq\label{eq:fakeonkernel}
\int_{-\infty}^{\infty}\frac{dE}{2\pi}\,e^{-iEt}\,
i\,  {\rm PV}\frac{1}{E-M} =
\frac{{\rm sign}(t)}{2} e^{-iMt}=\theta(t)\,e^{-iMt}-\frac12\,e^{-iMt}
\eeq
is half retarded and half advanced, as in the Wheeler--Feynman theory of radiation~\cite{1809.05037}:
it subtracts half of a free oscillation at all times, so that the ghost responds to sources but is never a free state.
The fakeon thereby carries no arrow of time.

So the rule that solves the problem of pairs is imposed on one ghost too, where Lee--Wick had no problem.
But this reopens the problem addressed by Lee--Wick: one ghost degenerate with normal particles.
We address this issue in section~\ref{sec:fakeonOne}, surprisingly finding a sensible answer.
We next discuss pairs (section~\ref{sec:fakeonPairs}) and the classical limit (section~\ref{sec:fakeonClassical}).

\begin{figure}[!tp]
\centering
$$\includegraphics[width=0.55\textwidth]{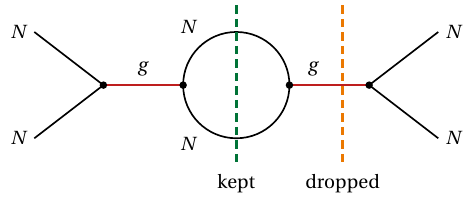}$$
\caption{\em\label{fig:fakeonCuts}One-loop contribution to $NN\to g\to NN$, with bare ghost propagators (single lines).
The fakeon keeps the cut through the normal particles of the self-energy bubble, which supplies $\Im a^{(1)}=|a^{(0)}|^2$,
and drops the cuts through the ghost lines, which put the bare ghost on shell and are supported at its bare mass.
Resumming the chain of bubbles gives eq.\eq{fakeonDyson}.}
\end{figure}

\subsection{One ghost: resonant production}\label{sec:fakeonOne}
Consider $NN\to g\to NN$ at centre-of-mass energy $E$ close to the ghost mass $M$: as in section~\ref{sec:scattering}
this is the limit where a virtual particle turns real.
At one loop (fig.\fig{fakeonCuts}) the cut through the normal particles of the bubble gives the usual negative ghost width.
The fakeon prescription only drops the cuts through the ghost lines, which are proportional to $\delta(\Delta)$, where $\Delta\equiv E-M$ with the mass shift absorbed into $M$,
and anyhow vanish away from the bare mass.
Writing the $S$-matrix of the resonant partial wave as $S=1+2ia$, away from the peak the tree amplitude $a^{(0)}\approx(\Gamma/2)/\Delta$ is real,
and the cut through the bubble supplies $\Im a^{(1)}=|a^{(0)}|^2$, as required by unitarity~\cite{2109.06889}.

\smallskip

Resumming the infinite chain of
such diagrams naively gives the dressed propagator $-1/(\Delta+\Sigma)$, in which the width overrides the fakeon prescription:
the result is the same for the fakeon, Feynman and Lee--Wick prescriptions, so that the fakeon seems washed away by the resummation.
This clash between the prescription and the result led Anselmi to distrust the resummation in the degenerate window $|\Delta|\lesssim\Gamma/2$,
where the series of self-energy insertions, in powers of $\Sigma/\Delta$, diverges~\cite{2201.00832} (see also~\cite{2501.04097,2606.18349}).
Since fakeon amplitudes are not analytic, the series cannot be continued beyond its convergence domain:
the expansion of the resummed result in powers of $\Gamma$ differs from the fakeon series by contact terms at the peak, which do not sum to a distribution.

Then, what is the result?
Anselmi conjectured a new `peak uncertainty': energies closer than about $\Gamma$ to the peak might not be resolvable~\cite{2201.00832,2304.07643}.
However, experiments can access this regime, since the energy spread of colliding beams can be much smaller than a width, as in the $Z$ scan at LEP.
A theory of the ghost must predict what would be observed when the ghost is resonantly produced: this degenerate regime is where the problem of the ghost resides.

\subsubsection{Ghost resonance produced at fixed energy}\label{sec:fakeonFixedE}
We now show in two different ways that the fakeon does give a prediction in this regime.
The result is simply the naive one, with the finite width overriding the fakeon prescription.\footnote{Anselmi considered the naive resummation in section~3 of~\cite{1809.05037} and illustrated the resulting Breit--Wigner peak in the cross section for the decay products (fig.~4).
He already noted that the bubble series converges only away from the peak.
He later argued that the resummation is unjustified near the peak because removing the fakeon regulator and expanding in the width do not commute~\cite{2201.00832}.}

First, the series of self-energy insertions is the perturbative solution of the Dyson equation $G_g=G_0+G_0\Sigma G_g$
for the dressed ghost propagator $G_g$, in terms of the bare ghost propagator $G_0$, which the fakeon prescribes,
and of the self-energy, given by the $NN$ bubble of fig.\fig{fakeonCuts}.
For these we use the coupling $f(E)$ of the ghost to $NN$ and the self-energy $\Sigma$ of eq.\eq{G}, so that the scattering matrix $S$ follows from $G_g$ as in eq.\eq{S}.
With the fakeon bare propagator $G_0=-{\rm PV}(1/\Delta)$, the Dyson equation and its solution are
\beq\label{eq:fakeonDyson}
G_g=-{\rm PV}\frac1\Delta\,\big[1+\Sigma(E+i0)\,G_g\big] \qquad \Rightarrow\qquad G_g=- \frac{1}{\Delta-i\Gamma/2}.
\eeq
Indeed, since $\Delta\,{\rm PV}(1/\Delta)=1$, multiplication by $\Delta$ gives $(\Delta+\Sigma)\,G_g=-1$.
The dressed denominator $\Delta+\Sigma(E+i0)=\Delta-i\Gamma/2$ has no real zero, so the solution is regular and unique.
The other prescriptions, $1/(\Delta\pm i0)={\rm PV}(1/\Delta)\mp i\pi\delta(\Delta)$, differ by $\delta(\Delta)$ terms that multiply the source $1+\Sigma\,G_g=\Delta/(\Delta-i\Gamma/2)$,
which vanishes at $\Delta=0$: they give the same $G_g$.

\medskip

Second, the older and more general formalism of Heitler~\cite{Heitler} makes physics more clear.
The Dyson equation resums corrections to the propagation of one particle, while Heitler resums the on-shell rescatterings of the normal particles.
This applies to any scattering, with or without a resonance.
Keeping only standing waves (the principal value) for the normal pair gives the reaction matrix $K$, which is real.
The outgoing waves (the on-shell part) are next included exactly: the scattered wave acts back on its source, so the amplitude satisfies
\beq\label{eq:Heitler}
a = K(1+ia)\qquad\Rightarrow\qquad a=\frac{K}{1-iK},\qquad S=1+2ia=\frac{1+iK}{1-iK}.
\eeq
In a single channel this makes $S=e^{2i\delta}$ unitary with $K=\tan\delta$, whatever the interaction is:
a contact interaction gives a smooth $K$, a resonance gives a pole in $K$.
In our model $K$ is the tree-level ghost exchange, $K=\Gamma/2\Delta$ (the standing waves only shift the mass, and are included in $M$),
so that eq.\eq{Heitler} gives again $a=(\Gamma/2)/(\Delta-i\Gamma/2)$.
Indeed, in this special case eq.\eq{Heitler} is the Dyson equation\eq{fakeonDyson} multiplied by $-\Gamma/2$:
each self-energy bubble is one on-shell rescattering of the normal pair.
The series of bubbles diverges for $|K|>1$ for any resonance, normal or ghost, but eq.\eq{Heitler} is algebraic at each energy.
In this language the ghost never propagates on-shell: it is just a pole of $K$, like a normal resonance.
The pole is harmless, as it means $\delta=\pi/2$, where $S=-1$ is regular.
Away from the pole $K$ is real for any $i\epsilon$ prescription of the ghost, which is why the prescription does not matter.
The arrow of time comes from the outgoing waves of the normal particles,
and the sign of the residue of $K$ decides whether the peak is delayed (normal resonance) or advanced (ghost).
The fakeon prescription matters for pairs of ghosts, that would otherwise go on-shell: it keeps them inside $K$ (section~\ref{sec:fakeonPairs}).

\medskip

In terms of propagators, this means that:\begin{itemize}
\item For a normal particle the Feynman $+i\epsilon$ prescription is confirmed by quantum corrections:
its decays give a self-energy whose imaginary part has the same sign, turning $1/(\Delta+i\epsilon)$ into the dressed propagator $1/(\Delta+i\Gamma/2)$,
resulting in the usual Breit--Wigner resonance, $a=-(\Gamma/2)/(\Delta+i\Gamma/2)$.\footnote{Normal particles too can acquire their arrow of time in this way.
Starting from the time-symmetric prescription ${\rm PV}(1/\Delta)$ for a normal resonance, decays into a continuum prepared in the past
give the retarded propagator $1/(\Delta+i\Gamma/2)$, just as the same width gives the advanced Lee--Wick propagator to a ghost.
The decay products supply the arrow, and the degeneracy amplifies it:
if the continuum is replaced by levels spaced by $\delta$, each with an infinitesimal $+i\epsilon$,
a resonance midway between two levels acquires the width $\Gamma\tanh(\pi\epsilon/\delta)$,
which becomes $\Gamma$ when the continuum limit $\delta\to0$ is taken before $\epsilon\to0$, and remains zero in the opposite order.
Mixing does not change the count: for several normal and ghost resonances coupled to normal channels through an energy-independent width matrix,
the number of poles below (above) the real axis equals the number of normal particles (ghosts), unless some mode remains on the real axis~\cite{Inertia}.}

\item The opposite happens for a ghost.
Its negative decay rate gives the dressed propagator $-1/(\Delta-i\Gamma/2)$, whose pole $z_+$ of eq.\eq{zpm} lies above the real axis,
and thereby the amplitude $a=(\Gamma/2)/(\Delta-i\Gamma/2)$ of eq.\eq{S} at all energies, including the peak.
The quantum width, rather than the $i\epsilon$ prescription, fixes the position of the pole:
at real energy the fakeon, Feynman and Lee--Wick rules give the same amplitude.
\end{itemize}
So no peak uncertainty arises: a scan with an energy spread smaller than $\Gamma$ would observe
the universal unitary Lee--Wick amplitude.\footnote{Extending the classical fakeon Green function $\frac12(G_{\rm R}+G_{\rm A})$~\cite{1809.05037,2005.10293} to finite width,
or equivalently averaging the two boundary values of the dressed propagator as done in~\cite{2501.04097}, would instead average the two dressed poles $z_\pm$,
giving a real $a=(\Gamma/2)\,\Delta/(\Delta^2+\Gamma^2/4)$, which violates unitarity: $|S|^2=2$ at $\Delta=\pm\Gamma/2$.
The average also removes the cut through the normal decay products, which unitarity requires (fig.\fig{fakeonCuts}):
the principal value applies to the ghost singularity, not to the normal cut.
}
This assumes a stationary collision: section~\ref{sec:fakeonFiniteT} will show that the fakeon reaches this regime if its interactions last longer than $1/\Gamma$, as in a collider, where they are never switched off.

The fakeon is defined order by order in perturbation theory, so that extending the Dyson equation, or equivalently the tree-level $K$, to the peak is an extra input:
unitarity and the perturbative series fix $K$ only up to terms that are not analytic in $\Gamma$.
For example, $K = (\Gamma/2\Delta)(1-e^{-\Delta^2/\Gamma^2})$ has the same perturbative series away from the peak and respects unitarity, but it vanishes at the peak.
The Lee--Wick amplitude is the unitary completion of the fakeon series with $K$ analytic in $\Gamma$, and it is exact in our model.
A peak uncertainty would need a $K$ with extra structure at energies $|\Delta|\sim\Gamma$, that nothing in the model produces.

\smallskip

The same applies to tree-level processes that radiate a ghost, which then turns into normal particles.
They have a power-like infrared enhancement at small ghost virtuality~\cite{1808.07883},
and their rate is dominated by the region where the ghost is near its pole, where its propagator must be dressed with its width.
There the fakeon gives the Lee--Wick resonance, so it does not remove the enhancement:
the radiated ghosts become their normal decay products, with the positive rate already found in~\cite{1808.07883},
and the resulting growth of cross sections with energy remains.
The same issue appears in the toy model of~\cite{2312.09045}.

\subsubsection{Does the ghost have enough time? How the arrow emerges}\label{sec:fakeonFiniteT}
The previous result assumes that the ghost has all the time it needs, as in a collider, where the interactions are always present.
We now ask what happens if the interactions last only for a time $T$.
This is relevant for inflation, where the expansion competes with the ghost width (section~\ref{sec:cosmo}).
We here show that a fakeon behaves in different ways, depending on how $T$ compares with $1/\Gamma$:
\begin{itemize}
\item For $\Gamma T\ll1$ the ghost has no time to decay.
It remains the bare fakeon, with a time-symmetric propagator and no arrow of time.
\item For $\Gamma T\gg1$ it becomes the Lee--Wick resonance, and acquires the reversed arrow of time.
\end{itemize}
We show this in a flat-space toy where the ghost interacts with normal particles only during a time $T$.
This setup was considered by Anselmi~\cite{2304.07642,2304.07643}, and we here solve it exactly for a narrow resonance.
Its sharp switching is artificial,\footnote{It does not describe a collision of short duration.
In a real collision the coupling stays on: the resonance excited by the pulse keeps emitting after the pulse has passed, for a normal particle,
or starts before it arrives, for Lee--Wick and the fakeon, for a time of order $1/\Gamma$.
Switching the interaction cuts off what happens outside the interval, and thereby differs from a short collision by effects of order $1/\Gamma T$.} but the competition between $\Gamma$ and $T$ is general, and the result will be used in cosmology.
Readers mostly interested in the main line may prefer to proceed to pairs of ghosts (section~\ref{sec:fakeonPairs}).

\smallskip

The arrow of time depends on how the equations are solved in time.
With initial-value (Hamiltonian) evolution a collision excites the growing ghost mode of section~\ref{sec:scattering}:
the outgoing state then grows exponentially and has no limit for $T\to\infty$, so that no $S$-matrix exists.
Lee and Wick avoid it by postulating that only real-energy states are physical (section~\ref{sec:LWone}).
We now show that the fakeon reaches these states starting from a time-symmetric rule.
We use its finite-interval formulation~\cite{2304.07642}, where the resummation is under control:
the interactions are switched on at $t_{\rm in}=0$ and off at $t_f=T$.
The fakeon keeps the equations of motion, eq.s\eq{eqs}, but solves them with conditions at both ends of the interval rather than as an initial-value problem.
We factor out the free phase of the ghost, writing its amplitude as $e^{-iMt}c_g(t)$.
Restricted to this interval (eq.~(9.9) of~\cite{2304.07642}), the kernel ${\rm sign}(t-t')/2$ of eq.\eq{fakeonkernel} gives $c_g(t)$ as half the source acting before $t$ minus half the source acting after $t$.
The usual retarded kernel would give $c_g(0)=0$.
An advanced kernel would give the Lee--Wick $c_g(T)=0$  future condition.
The fakeon gives  $c_g(T)+c_g(0)=0$, both fixed by the source as follows.
For a narrow resonance, the second of eq.s\eq{eqs} gives $c_E$ as the incoming packet $\phi(E)\,e^{-iEt}$ of section~\ref{sec:scattering}, plus the waves emitted by the ghost.
Inserting it into the first gives
\beq\label{eq:cgdot}
\dot c_g=\frac{\Gamma}{2}\,c_g-i\sqrt{\Gamma}\,\tilde c_N,\qquad \tilde c_N(t)=\int\frac{dE}{\sqrt{2\pi}}\,\phi(E)\,e^{-i(E-M)t}.
\eeq
Both terms come from the coupling $f(M)=\sqrt{\Gamma/2\pi}$.
The second term is the source: $\tilde c_N(t)$, the Fourier transform of the packet, is the amplitude for the incoming normal particles to reach the ghost at time $t$.
The first term is the ghost's own dynamics:
for a normal particle this gives the damping; for a ghost the sign is reversed.
On the time interval the fakeon kernel acts as the integral operator
\beq
(Kh)(t)=\frac12\int_0^T dt'\,{\rm sign}(t-t')\,h(t').
\eeq
Since $K$ inverts $d/dt$ and gives opposite values at the two ends, eq.\eq{cgdot} with $c_g(T)+c_g(0)=0$ implies
$c_g=K[(\Gamma/2)\,c_g-i\sqrt{\Gamma}\,\tilde c_N]$ solved by $c_g=-i\sqrt{\Gamma}\,(1-\Gamma K/2)^{-1}K\,\tilde c_N$.
The outgoing amplitude is the incoming one plus what the ghost emits, $\tilde c_N+i\sqrt{\Gamma}\,c_g=S_T\tilde c_N$, with
\beq\label{eq:ST}
S_T=\frac{2+\Gamma K}{2-\Gamma K}.
\eeq
This is the Lee--Wick $S=(\Delta+i\Gamma/2)/(\Delta-i\Gamma/2)$, with the energy $\Delta$ replaced by the operator $iK^{-1}=i\,d/dt$ acting on functions with $h(T)+h(0)=0$, the fakeon condition.
Since $K$ is anti-hermitian, $S_T$ is unitary for every $T$.
Its eigenvectors are the antiperiodic modes $e^{-i\nu_n t}$ with $\nu_n=(2n+1)\pi/T$, on which $K=i/\nu_n$, so that $S_T$ equals the Lee--Wick $S$-matrix at $\Delta=\nu_n$.
These are fermionic Matsubara frequencies in real time: the fakeon condition closes time into a circle with a sign flip, and the factor $1/(1+e^{-\Gamma T/2})$ in eq.\eq{fakeonKernel} is a Fermi factor.
At finite $T$ the ghost is thus sampled only at these frequencies.
When both switching times are far from the collision, $S_T$ converges to the Lee--Wick $S$-matrix on any fixed packet, also with an energy-dependent width.\footnote{Write the evolution over the interval in ghost and normal blocks,
$U_T=\big(\begin{smallmatrix}\alpha&B\\ C&D\end{smallmatrix}\big)$.
The condition $c_g(T)=-c_g(0)$ gives $S_T=D-CB/(1+\alpha)$, isometric by conservation of the indefinite norm.
Applied to the stationary Lee--Wick packet, it differs from the exact evolution by $-C[c_g(0)+c_g(T)]/(1+\alpha)$.
Since $|\alpha|$ grows as $e^{T\Im z_+}$ and $\|C\|^2=|\alpha|^2-1$, the coefficient stays bounded, while the ghost components of the packet at $t=0,T$ vanish.
The convergence is not uniform: a pulse $\propto e^{-\Gamma t/2}$ arriving at switch-on is mapped by $S_T$ into the pulse $\propto e^{-\Gamma(T-t)/2}$ leaving at switch-off, however long the interval, while the Lee--Wick evolution sends it to earlier times.}
The dressed kernel shows how the arrow of time, absent in $K$, emerges by combining it with $\Gamma$:
\beq\label{eq:fakeonKernel}
\big[(1-\Gamma K/2)^{-1}K\big](t,t')=e^{\Gamma(t-t')/2}\left[\theta(t-t')-\frac{1}{1+e^{-\Gamma T/2}}\right]\ \xrightarrow{\Gamma T\to\infty}\ -\theta(t'-t)\,e^{-\Gamma(t'-t)/2}.
\eeq
The time-symmetric kernel of the bare fakeon has turned into the advanced response of section~\ref{sec:LWone}.
What matters is the total duration $T$ of the interactions, including the future, rather than the time already elapsed:
for $\Gamma T\gg1$ the response is advanced from the beginning.
This does not rely on the details of the fakeon rule: the same limit arises if $c_g(T)$ is any finite multiple of $c_g(0)$.
The needed input is that the rule links the two ends of the interval, rather than only fixing initial data.

\medskip

The important point is that the limits $\Gamma\to0$ and $T\to\infty$ do not commute.
Taking $\Gamma\to0$ first, and then $T\to\infty$, gives the principal value that defines the fakeon.
Taking first the scattering limit $T\to\infty$, at fixed $\Gamma$, gives the Lee--Wick amplitude $\propto1/(\Delta-i\Gamma/2)$, whose limit $\Gamma\to0$ is ${\rm PV}(1/\Delta)+i\pi\delta(\Delta)$.
In real processes the interactions are never switched off, so that the second order applies:
the bare fakeon prescription only describes interactions that last less than the ghost lifetime.

This answers the objection to the resummation (section~\ref{sec:fakeonOne}): the contact terms at the peak reflect the order of limits.
At finite $T$ the series converges for $\Gamma T<2\pi$, its sum $S_T$ is analytic in the coupling for all real values,
and its limit $T\to\infty$ is the Lee--Wick amplitude.

\medskip

The finite-time maps do not compose: splitting the interval imposes a new condition at the intermediate time,
so that $S_T$ is not the product of the maps over $[0,t]$ and $[t,T]$, and the fakeon cannot be derived from a Hamiltonian~\cite{2304.07642}.
This is the price of keeping kets of normal particles at all times, which do not form a subspace invariant under the Hamiltonian evolution (section~\ref{sec:LWone}).
Lee--Wick keeps a Hamiltonian evolution on the real-energy subspace, but needs a future condition to prepare its states.

The general lesson is that the LW and fakeon descriptions differ at finite times and agree in the scattering limit.
In both, the ghost component of the initial state depends on what happens later~\cite{Pauli58}.

\begin{figure}[t]
\centering
$$\includegraphics[width=\textwidth]{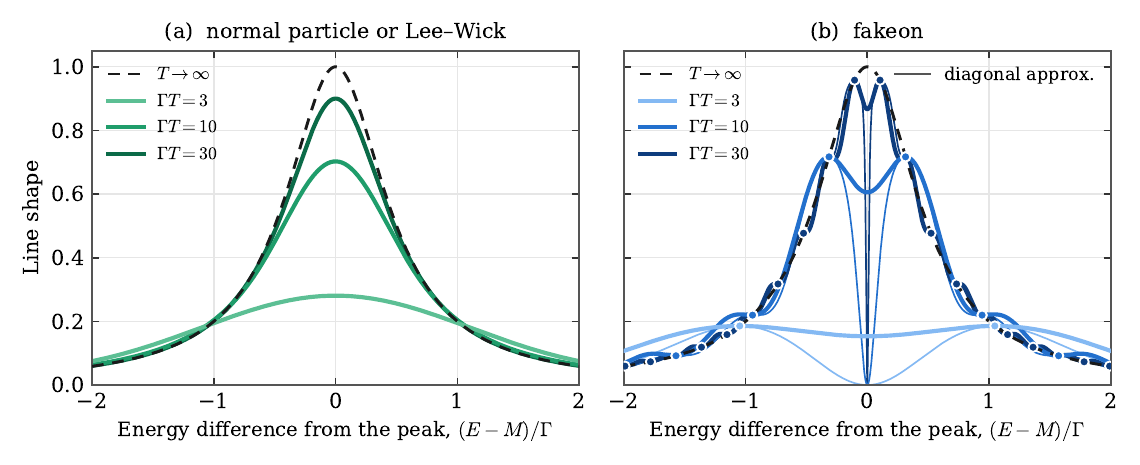}$$
\caption{\em\label{fig:twinpeaks}Line shape of eq.\eq{lineshape} for a pulse filling the interval $[0,T]$ during which the ghost is coupled, compared with the Breit--Wigner (dashed).
(a) Normal particle, or Lee--Wick: the Breit--Wigner is broadened by the energy spread of the pulse, and lowered since part of the probability is left in the resonance.
(b) Fakeon: dots mark the antiperiodic frequencies $\nu_n$, where it equals the Lee--Wick line shape, and the energy spread of the pulse interpolates between them;
the ripples come from the sharp switching of the interaction.
Thin lines show the diagonal approximation of~\cite{2304.07643}, which vanishes at the centre.}
\end{figure}

\subsubsection{The line-shape of a fakeon resonance}\label{sec:fakeonTwin}
We finally compare with a different result in the literature; this comparison is not needed in the following.
Anselmi supported the `peak uncertainty' (section~\ref{sec:fakeonOne}) with a line shape computed in the finite-interval formulation,
where the interaction is switched on at $t=0$ and off at $t=T$~\cite{2304.07642,2304.07643}.
To compare, we here compute the same setup:
a pulse of normal particles $\tilde c_N(t)=e^{-i\Delta t}/\sqrt T$ with mean energy $M+\Delta$ fills the interval $[0,T]$ during which the ghost is coupled.
The scattered wave is $(S_T-1)\,\tilde c_N$, so that the cross section in units of its unitarity bound, which we call line shape, is
\beq\label{eq:lineshape}
\frac14\int dt\,\big|(S_T-1)\,\tilde c_N\big|^2 .
\eeq
For $T\to\infty$ it reduces to $|a|^2$, the Breit--Wigner of the Lee--Wick amplitude, which is the same as for a normal particle.
The line shape is then $|a|^2$ averaged over the energy spread $\sim2\pi/T$ of the pulse, a broadened Breit--Wigner that is the same for all prescriptions:
for the fakeon this is the limit $T\to\infty$ at fixed pulse, where $S_T$ tends to the Lee--Wick $S$-matrix.

In the switched setup a normal particle gives a lower peak, since part of the probability is left in the resonance when the interaction is switched off (fig.\fig{twinpeaks}a).
Lee--Wick gives the same line shape, as its advanced response is the time reverse of the retarded one of a normal particle.

The fakeon adds a non-trivial structure (fig.\fig{twinpeaks}b).
At the antiperiodic frequencies $\nu_n$ the pulse is an eigenvector of $S_T$, and the line shape equals the Lee--Wick one.
At other energies the pulse, whose energy spread is comparable to the spacing $2\pi/T$, interpolates between them.
Near the centre this gives two maxima at $\Delta=\pm\pi/T$, and a dip down to $1-\tanh(\Gamma T/4)/(\Gamma T/4)$ at $\Delta=0$, below the normal line shape with the same switching.
These features are specific to the fakeon, whose kernel feels both ends of the interval.
For $\Gamma T\gg1$ all line shapes approach the Breit--Wigner.

Anselmi computed the same finite-time line shape approximately, finding `twin peaks' at $\Delta=\pm\pi/T$ with a zero between them~\cite{2304.07643} (thin lines in fig.\fig{twinpeaks}b).
The maxima agree with the exact result, but the zero is an artefact of the approximation,
which replaces the finite-time energy kernel by a $\delta$ function inside the series of self-energy insertions, so that powers of $K$ are replaced by powers of its average.
For the pulse at the centre this fails already at second order: $\langle K^2\rangle=-T^2/12$, whereas $\langle K\rangle^2=0$.

The twin peaks are thus a property of switching the interaction, not an observable effect.
In a collider the coupling stays on, the energy spread is set by the beams, and the observed cross section is the beam average of the Lee--Wick line shape,
which resolves the peak once the beam duration exceeds $1/\Gamma$: no peak uncertainty arises.

\subsection{Two ghosts: do pairs remain purely virtual?}\label{sec:fakeonPairs}
We have seen that for one ghost the decay width dynamically overrides the fakeon prescription,
so that the fakeon inherits the Lee--Wick success in one-ghost states.
The key question is whether this implies that the fakeon also inherits the Lee--Wick failure in multi-ghost states,
or whether the dynamics keeps the fakeon prescription where it is needed, for two and more ghosts.
We first recall what the prescription says about pairs, and next discuss if the widths override it.

\medskip

According to the fakeon prescription, ghost pairs propagate as standing waves, $\eta_S=\eta_A=0$ in the notation of section~\ref{sec:2ghostunitarity}:
they have virtual effects, but never appear among the final states.
This is what unitarity among normal particles requires when $S$ and $A$ can be excited independently, and what Lee--Wick was missing.
The same idea was proposed in~\cite{GMRS} as `shadow' states.
The fakeon implements it in a Lorentz-invariant way, the `average continuation' of~\cite{1703.04584,1801.00915}, at the price of analyticity~\cite{2503.01841}.

For example, consider the bubble diagram of fig.\fig{bubble},
in which two normal particles turn into two ghosts, which then turn back into two normal particles.
\begin{itemize}
\item Its imaginary part gives the probabilities of real final states:
the fakeon keeps the cut through the normal decay products of the ghosts (fig.\fig{bubble}a), and removes the cut through the ghost pair (fig.\fig{bubble}b).
\item Its real part describes the virtual ghost pair.
Below the threshold $s=(2M)^2$ it follows by continuation from Euclidean momenta, and contains a term $\propto\sqrt{4M^2-s}$.
For normal particles this term becomes, above threshold, the imaginary part due to the production of the pair.
Here this imaginary part must be absent, so that a rule is needed to cross the threshold: the average continuation.\footnote{In the simplest cases the CLOP prescription~\cite{0805.2156} agrees with the average continuation.
But~\cite{1703.04584} found that CLOP is ambiguous already in the bubble with unequal internal masses,
where the pinch gives ${\rm PV}\pm i\pi\delta$ depending on the order of limits.
The average continuation has no such ambiguity~\cite{1703.04584}.}
\end{itemize}
Do the widths override this rule?
The fakeon rule acts at real energies, where the free ghost would go on shell.
One ghost with momentum $\vec p$ acquires a complex energy $z_\pm=E_p\pm i\Gamma_p/2$, where $E_p=(M^2+p^2)^{1/2}$ and $\Gamma_p\simeq\Gamma M/E_p$ is its time-dilated width:
its pole moves away from real energies, so that nothing is left to prescribe.
A pair in which one ghost grows and the other decays has instead real energy, $z_++z_-=2E_p$:
the widths cancel, so that the threshold remains at real energies and the prescription is still needed.
Technically, when the total energy is $E=2E_p$, the integration path over the loop energy $k^0$, continued from Euclidean momenta, is pinched between the pole of one ghost at $k^0=z_+$ and the pole of the other at $k^0=E-z_-$, and the width moves the two poles together~\cite{0805.2156,1703.04584}.
Physically, the growth of one ghost compensates the decay of the other (section~\ref{sec:2ghoststates}):
in the language of section~\ref{sec:fakeonFiniteT}, the pair behaves as one ghost with $\Gamma=0$, and never acquires an arrow of time, no matter how long it waits.

\medskip

What survives of the fakeon prescription?
To see it, we apply the fakeon prescription to a particle with sign $\sigma=\pm1$ of its kinetic term: $\sigma=-1$ is the ghost.
Considering also $\sigma=+1$ (a normal particle quantized as a fakeon) is not needed, but the comparison helps to understand the result.
We start from two bare particles with the usual average continuation, and switch on their decay.
Consider first one particle in the loop, with energy $k^0=E_p+\Delta$, where $\Delta$ is the distance from its peak.
The fakeon regulator $\epsilon$ splits its bare pole, giving the bare propagator $G_0=\sigma\Delta/(\Delta^2+\epsilon^2)$.
As for one ghost in eq.\eq{fakeonDyson}, self-energies are resummed by the Dyson equation $1/G_g=1/G_0-\Sigma$, where $\Sigma$ is the loop of the decay products.
Near the resonance we approximate the continuum of decay products by a flat spectrum and absorb the real mass shift into $M$.
By eq.\eq{G}, $\Sigma$ is then approximately $-i\Gamma_p/2$ above the cut and $+i\Gamma_p/2$ below it.
The resummed propagator is
\begin{equation}\label{eq:regDressed}
G_g(\Delta\pm i0)=\frac{\sigma\Delta}{\Delta^2+\epsilon^2\pm i\sigma\Gamma_p\Delta/2},
\end{equation}
where the two signs are the two sides of the cut~\cite{2201.00832}.
For a ghost, above the cut and for $\epsilon\to0$, this is the advanced propagator of eq.\eq{fakeonDyson}.
The loop needs both sides of the cut, and we keep $\epsilon$ finite in order to start from bare particles.
Each side of the cut contains one pole, and the two poles are complex conjugate for any width.

\begin{figure}[!t]
\centering
$$\includegraphics[width=\textwidth]{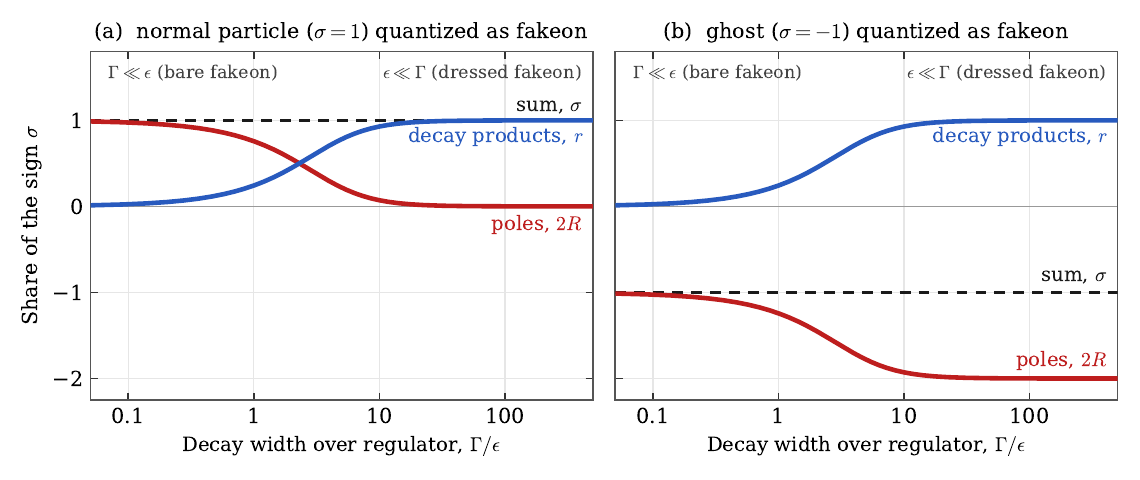}$$
\caption{\em\label{fig:fakeonWeights}What the decay width $\Gamma$ does to a particle quantized as a fakeon with regulator $\epsilon$. The particle is at rest, so that $\Gamma_p=\Gamma$.
Its sign $\sigma$ (dashed) is shared between its two conjugate poles (red, $2R$) and its decay products (blue, $r$), eq.\eq{residuesR}.
(a) If $\sigma=+1$ the decay products take the whole sign: the poles disappear, and the fakeon prescription with them.
(b) For a ghost, $\sigma=-1$, the decay products have the opposite sign, so the poles become stronger: a pair of ghosts keeps its standing wave.
Only the right side of the panels, $\epsilon\ll\Gamma$, is physical, as the regulator must be removed.}
\end{figure}

The loop contains two such propagators, for particles with energies $k^0$ and $E-k^0$.
Their distances from the peak depend on $k^0$, but their sum $x=E-2E_p$ does not: so the integral over $k^0$ gives a function of $x$ only.
When the two particles are on conjugate poles, their imaginary parts cancel in this sum:
the pair contributes as $1/x$ with no width, and its average can be followed continuously from $\Gamma=0$.
Indeed, at fixed regulator each self-energy insertion costs a factor $|\Gamma_p\Delta/2(\Delta^2+\epsilon^2)|\le\Gamma_p/4\epsilon$.
For small enough width the series converges, and the singular denominators $x\pm i0$ of the pair do not change:
their average can be taken order by order, and the result continued to larger widths.

What $\Gamma$ changes is the residue $R$ of the two poles, at $\Delta=\pm i\kappa$.
To compute it, we write the propagator as the sum of the poles and of the continuum of decay products,
\begin{equation}\label{eq:regSpectral}
G_g(\Delta)=\frac{R}{\Delta-i\kappa}+\frac{R}{\Delta+i\kappa}+\int d\Delta'\,\frac{\rho(\Delta')}{\Delta-\Delta'},\qquad r\equiv\int d\Delta'\,\rho(\Delta').
\end{equation}
The decay products are normal particles, so that their density is $\rho\ge0$, and their total weight $r$ grows with the width.
Far from the peak the width and the regulator are negligible, and $G_g$ reduces to the bare propagator $\sigma/\Delta$.
Comparing the coefficients of $1/\Delta$ gives $2R+r=\sigma$: the sign $\sigma$ is shared between the poles and the decay products. So
\begin{equation}\label{eq:residuesR}
R=\frac{\sigma-r}{2},\qquad r=\frac{\Gamma_p}{\sqrt{\Gamma_p^2+16\epsilon^2}}.
\end{equation}
In the limit where the width dominates over the regulator, $\Gamma\gg\epsilon$, one has $r\to1$.

For a normal particle, $\sigma=+1$, its poles disappear (fig.\fig{fakeonWeights}a):
this just means that an unstable particle is not a final state, 
and after a long time one only finds its decay products~\cite{2505.10890}.

For a ghost the situation is different, as it cannot disappear in this way:
its decay products are normal particles, and cannot carry its sign, $\sigma=-1$.
The poles must compensate for the decay and become stronger, as illustrated in fig.\fig{fakeonWeights}b.
The same phenomenon was found in eq.\eq{sumrule}.

We can now compute the loop ${\cal A}_\epsilon$ at given loop momentum, for narrow particles and omitting common factors.
Each of its two lines is the sum of the terms in eq.\eq{regSpectral}, so that the loop is the sum over their pairs:
two poles, one pole and the decay products of the other particle, the decay products of both,
\begin{equation}\label{eq:loopEps}
\begin{aligned}
{\cal A}_\epsilon(x)={}&R^2\left[2\,{\rm PV}\frac1x+\frac1{x-2i\kappa}+\frac1{x+2i\kappa}\right]
+2R\int d\Delta\,\rho(\Delta)\left[\frac1{x-i\kappa-\Delta}+\frac1{x+i\kappa-\Delta}\right]\\
&+\int d\Delta\,d\Delta'\,\frac{\rho(\Delta)\,\rho(\Delta')}{x-\Delta-\Delta'+i0},
\qquad \kappa=\frac{\sqrt{\Gamma_p^2+16\epsilon^2}-\sigma\Gamma_p}{4}.
\end{aligned}
\end{equation}
The principal value comes from the average, applied to the pair of conjugate poles.
For $\Gamma\gg\epsilon$ the loop becomes
\begin{equation}\label{eq:loopRealFakeon}
{\cal A}=\frac{\sigma}{x+i\sigma\Gamma_p}+(1-\sigma)\,{\rm PV}\frac1x.
\end{equation}
For $\sigma=+1$ this is an ordinary pair of unstable particles: nothing remains of the fakeon quantization prescription
if it is applied to particles with positive kinetic energy.
For two ghosts, $\sigma=-1$, the widths add in the first term, that contains the cut through the decay products,
and cancel in the second term, the standing wave of the ghost pair.
Both effects follow from the same resummed propagator.

As for one ghost, the behaviour of a pair depends on whether the width or the regulator is sent to zero first.
The two limits are shown in fig.\fig{fakeonWeights}b:
\begin{itemize}
\item If $\Gamma\ll\epsilon$ the fakeon remains bare: $\displaystyle\lim_{\epsilon\to0}\lim_{\Gamma\to0}{\cal A}_\epsilon={\rm PV}(1/x)$ is a standing wave, and the decay products are not produced.
\item If $\epsilon\ll\Gamma$ the fakeon is dressed: $\displaystyle\lim_{\Gamma\to0^+}\lim_{\epsilon\to0}{\cal A}_\epsilon=\sfrac1{(x+i0)}$ contains the production of the decay products, no matter how small the width is.
\end{itemize}
The second case is the physical one, because the width is a property of the particle, while the regulator is a mathematical device.
Furthermore, this is the choice that gives the resonance of one ghost found in section~\ref{sec:fakeonOne}, with $r=1$.
Two ghosts that decay independently must then have the product of their decay probabilities, $r^2=1$.
Perturbation theory in $\Gamma$ describes instead the first case, as the expansion of $r$ in eq.\eq{residuesR} converges only for $\Gamma_p<4\epsilon$.
So the regulator must be removed, $\epsilon\to0$, after resumming all orders in $\Gamma$, and not at each order.

The final result of our resummed computation is that the loop with two ghosts, eq.\eq{loopRealFakeon}, respects unitarity.
Indeed unitarity demands that the imaginary part of the loop equals the probability of producing normal particles.
For any value of $\Gamma/\epsilon$ only the last term of eq.\eq{loopEps} has an imaginary part,
\begin{equation}\label{eq:ImLoop}
-\frac{1}{\pi}\Im{\cal A}_\epsilon(x)=\int d\Delta\,\rho(\Delta)\,\rho(x-\Delta),\qquad \rho(\Delta)=\frac{\Gamma_p}{2\pi}\big|G_g(\Delta+i0)\big|^2.
\end{equation}
The density $\rho$ is the squared propagator of a ghost times its decay width: the probability that the ghost is produced and decays.
So the right-hand side is the positive spectral density of the decay products of both ghosts, and its integral over $x$ is the product $r^2$ of their weights.
Nothing else contributes: in eq.\eq{loopEps} the other terms with complex energies come in complex-conjugate pairs, and the standing wave of the ghost pair is real, whatever its coefficient $2R^2$ is.
The width makes the virtual effects of the pair stronger, but the pair is never produced and remains purely virtual.

Remarkably, for a narrow width eq.\eq{loopRealFakeon} becomes the usual $1/(x+i0)={\rm PV}(1/x)-i\pi\delta(x)$, as if the two ghosts were ordinary particles.
But the $\delta(x)$ entirely comes from their decay products, in agreement with~\cite{0805.2156}, while the ghost pair remains a standing wave.
If the pair too were outgoing, $2\,{\rm PV}(1/x)\to2/(x+i0)$, the total weight would be 3 instead of 1: this is the unitarity problem of section~\ref{sec:2ghostunitarity}, that the fakeon avoids.

\medskip

A different computation is advocated in~\cite{1908.02416}: inserting in the loop
the advanced propagator $-1/(\Delta-i\Gamma_p/2)$ found for one ghost (section~\ref{sec:fakeonOne}), and integrating along real energies.
This would give only the first term of eq.\eq{loopRealFakeon}, as if nothing were left of the fakeon.
The second term is missed because it comes from poles between this path and the one continued from Euclidean momenta.
The imaginary part is the same, so that unitarity does not tell which result is correct in this approximation.
Perturbation theory does:
below threshold, for $\Gamma\ll2M-E\ll M$, the width is a small correction, and the loop is $+1/x$, as the negative signs of the two ghosts cancel.
Eq.\eq{loopRealFakeon} agrees, while its first term alone gives $-1/x$: an arbitrarily small width would reverse the sign of the loop.\footnote{Integrating
over real energies can also give non-local ultraviolet divergences, as in higher-derivative gravity~\cite{1612.06510}, and violates unitarity if the ghost masses are complex already at tree level~\cite{1703.05563}.}

\subsubsection{Multiple ghosts}\label{sec:fakeonMulti}
We computed one loop with two resummed fakeons, finding that unitarity is respected.  
We argue that this extends to any number of ghosts that decay into normal particles, and the reason is that only normal particles can be produced.
The bare propagator of a fakeon is real, so that the ghost by itself is never produced.
An imaginary part only comes from its self-energy $\Sigma$, namely from its decay products: the Dyson eq.\eq{fakeonDyson} gives
\begin{equation}\label{eq:DysonIm}
-2\Im G_g=|G_g|^2\,(-2\Im\Sigma).
\end{equation}
This is the probability that a virtual ghost turns into normal particles.
It is positive even if the ghost has negative sign, because $G_g$ appears squared.

This holds for any number of ghosts because a fakeon that decays is again a fakeon, plus its decay products.
Indeed the two poles of eq.\eq{regSpectral} combine into
\begin{equation}
\frac{R}{\Delta-i\kappa}+\frac{R}{\Delta+i\kappa}=\frac{2R\Delta}{\Delta^2+\kappa^2},
\end{equation}
which is the bare propagator $G_0=\sigma\Delta/(\Delta^2+\epsilon^2)$ of a fakeon, with a different weight and a different distance between its poles.
So a diagram with ghosts that decay is a sum of diagrams with fakeons that do not decay and normal particles.
Anselmi proved that these respect unitarity~\cite{2109.06889}: fakeons only give real interactions among normal particles, which then conserve probability as usual.\footnote{His proof
includes fakeons with complex conjugate poles at finite distance.
The decays must be resummed before using it, because each of their orders is singular at the peak of the ghost.
The other interactions are included order by order.
A decomposition similar to eq.\eq{regSpectral} was considered in~\cite{2202.10483}, with a new normal particle added to the theory in place of the decay products.}

For example, consider a collision that excites three ghosts, each decaying into two normal particles $N$.
Six $N$ can emerge.
Energy conservation would also allow two $N$ plus a ghost pair, as the growth of one ghost compensates the decay of the other.
Lee--Wick does not forbid this process, that violates unitarity.
For fakeons the pair is instead a standing wave, that carries nothing away from the collision.

In conclusion, the fakeon inherits the Lee--Wick success with one ghost, but not its failure with two.
This needs one input, that comes from the prescription rather than from the dynamics: pairs of stable ghosts must be standing waves, as demanded by unitarity among normal particles (section~\ref{sec:2ghostunitarity}).
That this survives when ghosts decay is instead a result of the dynamics.
The costs of this success are discussed in section~\ref{sec:fakeonMeaning}.

Applied diagram by diagram, the fakeon rule gives standing waves of the free pair, which diverge when the two ghosts feel a long-range force. Standing waves of the interacting pair avoid this, but differ by a real term that unitarity cannot fix.
In gravity two further points remain open: whether the resummation respects gauge invariance~\cite{1908.02416},
and how to describe the long-range force between two ghosts.\footnote{Free standing waves extend to any distance $r$,
with amplitude $\propto\cos(kr)/r$, where $k$ is the momentum of each ghost.
So the exchange of a graviton, with Newton potential $V\propto1/r$, corrects the loop by $\int d^3r\,[\cos(kr)/r]^2\,V(r)\propto\int dr\,\cos^2(kr)/r$, that diverges logarithmically.
The same would happen for normal charged particles, and the remedy is the same: using standing waves that include the long-range force.
This turns $\cos^2(kr)$ into $\cos(2kr)$, and the integral converges.
We verified that this respects unitarity for a static potential, while a covariant extension remains to be found.
The exchange of one ghost, used in section~\ref{sec:cosmo}, is not affected.}

\subsection{The classical limit}\label{sec:fakeonClassical}
The classical limit of a fakeon is still a ghost.
What removes the growing mode of one fakeon is its decay width (section~\ref{sec:fakeonOne}), which in vacuum is a quantum effect.
For example, the decay of the spin-2 ghost into two light matter particles~\cite{1808.07883} gives a width at one loop that vanishes in the classical limit.
What remains is the bare time-symmetric rule, which applies when interactions last less than $1/\Gamma$: the classical and long-time limits do not commute.
We now show that this rule alone does not remove the ghost.

Following~\cite{1809.05037,2510.05276} we consider a degree of freedom $q(t)$ with a four-derivative action and an elastic potential,
\begin{equation*}
S=\int dt\,\bigg[\frac{\dot q^2}{2}-\frac{\ddot q^2}{2M^2}-\frac{\omega^2q^2}{2}\bigg],
\qquad \Big(1+\frac{\partial_t^2}{M^2}\Big)\ddot q=-\omega^2q,\qquad
\omega_\pm^2=M^2\,\frac{1\pm\sqrt{1-4\omega^2/M^2}}{2}.
\end{equation*}
As in section~\ref{sec:classical}, the two modes are a normal oscillation at $\omega_-$ and a ghost at $\omega_+$.
Can the fakeon prescription reduce the four initial conditions to $q(0)$ and $\dot q(0)$?
It inverts $1+\partial_t^2/M^2$ with the principal value,
\beq\label{eq:fakeonAcceleration}
\ddot q(t)=-\omega^2\int_{-\infty}^{\infty}dt'\,\frac{M}{2}\sin\big(M|t-t'|\big)\,q(t').
\eeq
For $0<\omega<M/2$ both frequencies are real. The potential shifts the ghost from $M$ to $\omega_+$,
so neither frequency coincides with the bare pole $M$ where the principal value acts.
Both modes therefore solve eq.\eq{fakeonAcceleration}, and all four initial conditions remain.
On a finite interval the rule of section~\ref{sec:fakeonFiniteT} would instead fix the ghost in terms of $q(0)$ and $\dot q(0)$.
But, without decays, the result depends on the length of the interval, and has no limit when this becomes infinite.
For example, a solution with $q(0)=\dot q(0)=0$ becomes the growing mode of the Jordan block in section~\ref{sec:classical} at degeneracy,
\begin{equation*}
q(t)=\frac{\cos(\omega_-t)-\cos(\omega_+t)}{\omega_+-\omega_-}
\quad\xrightarrow{\omega\to M/2}\quad t\sin\frac{Mt}{\sqrt{2}}.
\end{equation*}
Ref.~\cite{2510.05276} argues that their regulator leaves only $\omega_-$. We find that both modes survive.\footnote{The regulator used in section~4.1.4 of~\cite{2510.05276} and section~III.E.2 of~\cite{2510.15157} gives
$z[(1-z)^2+\epsilon^2]=(1-z)\,\omega^2/M^2$ for solutions $e^{-iMt\sqrt z}$.
For $0<\omega<M/2$ the three roots $1,\omega_\pm^2/M^2$ at $\epsilon=0$ are distinct and positive, so all three remain real and positive for sufficiently small $\epsilon>0$; the third root, at the bare pole $z\simeq1$, is an artefact of the regulator.
The regulated kernel decays exponentially, so its convolution with all six oscillatory solutions converges, contrary to the statement preceding eq.~(4.15) of~\cite{2510.05276}.
In the numerical example of~\cite{2510.15157}, $\omega=M$ and $\omega_\pm$ form a complex pair. The remaining real frequency tends to the bare pole $M$, an artefact of the regulator.}

Classically, the ghost can be removed by adding a different rule: the reduction of order used by Landau and Lifshitz~\cite{LandauLifshitz} to remove the runaway of a radiating charge.
Solving perturbatively in $1/M^2$ at fixed $q(0),\dot q(0)$ selects $\omega_-$, the only frequency regular as $M\to\infty$.
This amounts to projecting out the shifted ghost pole $\omega_+$~\cite{1809.05037}, whose position depends on the interaction.
But this works only where the ghost is harmless, case a).
The series in $1/M^2$ converges up to the degeneracy at $\omega=M/2$, case b).
Beyond it both frequencies are complex, case c), and no solution bounded in both time directions remains.

The difference with the quantum fakeon is where the interaction moves the ghost pole.
The elastic potential moves it along the real axis: the ghost stays bounded in both time directions, and the time-symmetric rule has nothing to select.
A decay width moves it off the real axis: the ghost grows in one time direction, and the time-symmetric rule selects the bounded solution.
So the fakeon removes the ghost thanks to its degeneracy with the continuum of its decay products, the feature that defeats the other attempts.
In the classical limit the ghost thereby remains, but for gravitational couplings its runaway is slow on cosmological time scales~\cite{2007.05541}.


\begin{figure}[!tp]
$$\includegraphics[width=0.45\textwidth]{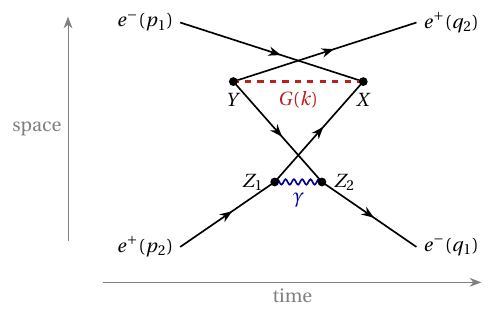}$$
\caption{\em\label{fig:beamFeedback} {\bf The grandfather paradox}.
An $e^+e^-$ collision at $X$ produces a ghost resonance $G$ that decays at $Y$, before $X$.
Could the emitted electron deflect the incoming positron and thereby prevent its own production?
Replacing photon exchange by a contact interaction identifies $Z_1=Z_2=Z$.}
\end{figure}

\subsection{Can a produced ghost prevent its own production?}\label{sec:paradox}
Consider a positron that hits an electron at $X$, producing a ghost resonance $G$ that decays at $Y$ into $e^+e^-$.
The ghost decay can precede the collision, as discussed in section~\ref{sec:fakeonOne}.
By exchanging a photon as in fig.\fig{beamFeedback}, the final-state $e^\pm$ could then deflect the initial-state $e^\pm$, preventing the collision at $X$ (``grandfather paradox'')
or enabling it (``grandson paradox'').
The momentum $k$ of $G$ is no longer fixed by the beam: it becomes a loop momentum in a box diagram.

To simplify, we replace $e^\pm$ by a neutral scalar $e$ of mass $m<M/2$ and photon exchange by a contact interaction at $Z$, so that the loop becomes a triangle.
With couplings $-\mu Ge^2/2-\lambda e^4/4$ the loop amplitude is $\mathcal{A}=6\lambda\mu^2 C(u)/16\pi^2$, where
\beq\label{eq:beamTriangle}
C(u)=\frac{i}{\pi^2}\!\int\!\! \frac{d^4k}{(k^2-M^2)[(k-p_1)^2-m^2][(k-q_2)^2-m^2]}=\!
\int_0^1\!\! dy\!\int_0^{1-y}\!\!\!\frac{dz}{xM^2+(y+z)^2m^2-yzu}
\eeq
depends only on $u=(p_1-q_2)^2\le 0$, where $p_1$ is the momentum of the initial electron and $q_2$ the final positron as in fig.\fig{beamFeedback}.
The usual $+i0$ prescription is understood, and the negative residue of the ghost is included in $\mathcal{A}$.
In the second expression $x=1-y-z$, $y$, $z$ are the Feynman parameters of $G$ and of the two internal $e$ lines.

A singularity associated with three widely separated vertices arises if all three particles are on shell and if
their displacements, proportional to their momenta times the corresponding Feynman parameters, close the path $X\to Y\to Z\to X$~\cite{LandauVertex,ColemanNorton}.
For $s\ge M^2$ all three lines can be on shell throughout the range $u_*\le u\le0$, where $u_*\equiv 4m^2-M^2$.
The path can close only at $u=u_*$, where $k=p_1+q_2$ and the internal $e$ lines carry momenta $p_1$ and $q_2$.
Closure requires $x=-1$, so $G$ would have to move opposite to its momentum, from $X$ back to $Y$.
This lies outside the integration region, so the denominator in eq.\eq{beamTriangle} stays positive and $C(u)$ is finite.
For a normal particle this just says that it cannot travel backwards in time.
Without its width, the ghost differs from a normal particle only by the overall sign.

The backward propagation of $G$ arises after summing its self-energy, which gives the negative width.
Inserting by hand the advanced propagator $-1/(k^2-M^2-iM\Gamma)$ in eq.\eq{beamTriangle}, keeping $k^0$ real,
would allow $x<0$ and add a term $\propto\ln[(u-u_*+iM\Gamma)/M^2]$.
This logarithm is the symptom of the closed history:
its singularity at $u=u_*$ for $\Gamma\to0$ would mean that the amplitude contains the sequence
of production at $X$, decay at $Y$ and deflection at $Z$, with all particles travelling over long distances.
Such a closed trajectory would give only a logarithmic singularity in four dimensions,
as the particles emitted at $Y$ spread over a sphere, and only a small fraction of them meets the positron at $Z$.

At fixed external energy the dressed fakeon gives precisely the Lee--Wick resonance of section~\ref{sec:fakeonOne}.
The position of its pole alone does not determine the contour for the loop energy $k^0$.
The Lee--Wick contour passes above the positive-energy ghost pole even as it moves into the upper half-plane~\cite{CLOP,0805.2156}.
The triangle stays below all its thresholds at every order in the self-energy insertions,
so no pinch of the kind discussed for two ghosts in section~\ref{sec:fakeonPairs} obstructs the contour rotation.
We can therefore rotate the Lee--Wick contour to Euclidean energies, where the fakeon prescription gives the same integral order by order~\cite{2109.06889}.
At weak coupling the series converges uniformly there, giving in both cases
\beq
C_{\rm dressed}(u)=\int_0^1 dy\int_0^{1-y}\frac{dz}{x}\,\frac{1}{Q^2+M^2+\Pi_E(Q^2)},\qquad Q^2=\frac{(y+z)^2m^2-yz\,u}{x}\ge0,
\eeq
where $\Pi_E$ is the Euclidean self-energy due to the $ee$ bubble.
With the mass shift absorbed into $M$, this bubble gives $\Pi_E(-M^2-i0)=iM\Gamma$.
The very self-energy that produces the advanced resonance is real throughout the integration range $Q^2\ge0$, since its cut starts at $Q^2=-4m^2$.
In both prescriptions the dressed triangle is smooth at $u=u_*$, with no enhancement from a long closed trajectory.
One cannot simply multiply the probability for an isolated resonance to decay at $Y$ by the probability for the emitted electron to deflect the very positron needed at $X$.

Restoring photon exchange turns the triangle into a box that also depends on $s$.
At the would-be classical path the photon has virtuality $t=M^2-s$.
For $s>M^2$ it is off shell and cannot travel over long distances, so that the path closes under the same condition as in the triangle.
The Euclidean computation instead does not extend directly to the box, as $G$ and the photon can be produced together for $s>M^2$.
At $s\approx M^2$ the photon becomes soft and real radiation must be included.

In conclusion, the decay of a ghost can precede its production when external particles put it on resonance.
When instead its decay products act back on its own production, there is no sequence of separate events:
production, decay and deflection are parts of a single amplitude, which shows no sign of a paradox.
This first test is limited: the contact interaction removes the long range of the photon. With photon exchange near resonance, $s\approx M^2$, the photon on the closed path becomes soft, and the box remains to be computed.

\subsection{Status of the hybrid Lee--Wick/fakeon}\label{sec:fakeonMeaning}
In the previous sections we reconsidered the time-symmetric fakeon prescription, expecting a failure at degeneracy. 
Instead we found that interactions dynamically supply an arrow of time, turning the fakeon into something else, a hybrid with Lee--Wick.
\begin{itemize}
\item {\bf One fakeon}. The fakeon prescription could not predict what happens if a fakeon is produced resonantly at a collider.
A resummation showed that interactions give a negative decay width $-\Gamma$, that turns the fakeon into a Lee--Wick ghost with its opposite arrow of time.
A collider would observe a time-advanced Breit--Wigner peak (section~\ref{sec:fakeonOne}).
It would still behave as a fakeon if interactions lasted less than $1/\Gamma$;
this logic will be applied during inflation in section~\ref{sec:cosmo}.

\item {\bf Two fakeons}. The fakeon prescription was introduced to avoid the Lee--Wick problems with multi-ghost states.
If dynamics always turns the fakeon into a Lee--Wick state, it would have the same problems with unitarity.
In section~\ref{sec:fakeonPairs} we found that dynamics turns the fakeon into something that preserves 
unitarity: the ghost pair remains a standing wave.

\item {\bf More fakeons} apparently bring nothing new: when growing and decaying ghosts are in equal number they behave as pairs (even if accompanied by the decay products of other ghosts), otherwise no threshold needs a rule (section~\ref{sec:2ghostlorentz}).
\end{itemize}
The result is a hybrid Lee--Wick/fakeon theory: one ghost behaves as in Lee--Wick, pairs of ghosts as fakeons.
It could provide a covariant perturbative completion of the Lee--Wick idea~\cite{1801.00915}, that respects unitarity among normal particles, although the rule for pairs that interact through long-range gravity is not yet complete (section~\ref{sec:fakeonMulti}).
This success has three costs.

\smallskip

The first cost is that the fakeon has no Hamiltonian: so far it is only a set of rules for perturbative amplitudes, including the rule for pairs of stable ghosts (section~\ref{sec:fakeonPairs}).
Time evolution does not compose, and the boundary rule cannot be imposed globally without correlating independent experiments, so that factorization must be imposed separately~\cite{2210.14240}.
This extra rule is needed for stable ghosts and for pairs, while independent experiments with one decaying ghost each factorize automatically.

\smallskip

The second cost is acausality.
This could have killed the idea, but a first test, a loop that implements the grandfather paradox, gives a finite amplitude with no sign of contradictions (section~\ref{sec:paradox}).
One fakeon is acausal on time scales $1/\Gamma$, like Lee--Wick.
In principle this is observable, although beyond experimental reach: the phase recorded by an interferometer can depend on how a later one is prepared~\cite{2610.25994}, although a conclusive answer needs describing the apparatus within the same theory~\cite{2601.06346}.
The analysis of~\cite{2610.25994} used the bare time-symmetric kernel, which holds if interactions last less than $1/\Gamma$;
otherwise eq.\eq{fakeonKernel} makes the ghost-mediated response advanced, as for Lee--Wick, and cuts it off after a time $1/\Gamma$.
For two fakeons, instead, no net width confines the advanced half of the standing wave:
the acausal tail of the pair falls only as a power of time, as found for the CLOP contour (section~\ref{sec:2ghostlorentz}).
For gravitational couplings this is unobservable: the pair channel needs energies above $2M$, where the ghost couples with strength $\approx M^2/M_{\rm Pl}^2$, so that the tail is suppressed by $(M/M_{\rm Pl})^4$ and a loop factor.

\smallskip

The third cost is the growth of gravitational cross sections with energy: as all probabilities are positive, ghosts cannot cancel it.
Indeed the fakeon gives up analyticity, so that its imaginary parts need not share the soft high-energy behaviour of its real parts.
Cuts only contain normal particles, including the decay products of ghosts.
They contribute positively to elastic channels, and to channels related by a symmetry,
so that nothing cancels the cuts through massless gravitons:
in quadratic gravity the imaginary parts of matter scattering grow at high energy as in Einstein gravity,
and fixed-order perturbation theory breaks down around the Planck scale.
For example, consider the gravitational contribution to $e^-e^+\to\mu^-\mu^+$.
Its $J=4$ partial-wave amplitude $a_4$ vanishes at tree level, because one graviton has at most $J=2$.
At one loop $e^-e^+$ can turn into two real gravitons, which then turn into $\mu^-\mu^+$. This gives an imaginary part that grows with energy,
\beq {\rm Im}\,a_4(e^-e^+\to\mu^-\mu^+)\ge|a_4(e^-e^+\to gg)|^2\propto s^2/M_{\rm Pl}^4,\eeq
for $e$ and $\mu$ with the same helicities.
Ghosts, seen as their decay products, add up with the same sign, because $e$ and $\mu$ have the same gravitational couplings.
One hope behind quantizations with negative norm was that it could cancel this growth through negative probabilities (e.g.~\cite{2412.08690}).
But our analysis selected a theory with positive probabilities.

Nevertheless, the Euclidean theory is renormalizable~\cite{Stelle,1801.00915}, and the cross-section growth has an infrared origin~\cite{1808.07883}.
This suggests seeking a resummation within the theory~\cite{1808.07883,2312.09045}.
In the example above, matter turns into gravitons, and gravitons turn back into matter.
This effect is known as re-scattering, and becomes large around the Planck energy.
Summing this process alone turns a partial-wave amplitude $a$ that grows with energy, such as $a_4(e^-e^+\to gg)$, into $a/(1+|a|^2)$:
the production of gravitons becomes large around the Planck scale, and then decreases.
This result is not applicable in Einstein gravity, where virtual gravitons give equally large (non-renormalizable) corrections.
In four-derivative gravity, at energies above $M$, virtual gravitons are cancelled by virtual ghosts, that have opposite sign.
Real gravitons and ghosts instead add up, as their probabilities are positive.
The negative sign of the ghost acts in virtual effects, rather than in probabilities.
The physical reason is acausality: for ghosts re-scattering becomes {\em pre-scattering}, as they act on matter before being produced.
Together, gravitons and ghosts act equally before and after, so that their production limits itself.
This resembles the grandfather paradox of section~\ref{sec:paradox}, that quantum mechanics solves with a smaller amplitude.
This mechanism works in simple toy models. In gravity with a large number $N$ of matter particles we found partial evidence for it,
while extra processes and diagrams are relevant in general.
In conclusion: acausality, the second cost, might cure the third.



\section{Ghost signals at the cosmological collider}\label{sec:cosmo}\label{sec:fakeonCosmo}
Particles with Hubble-sized mass $M\sim H$ during inflation can leave oscillations in curvature correlators as functions of momentum ratios~\cite{1503.08043}.
For a ghost these oscillations probe its arrow of time~\cite{2510.05204}.
Cosmological expansion supplies its own arrow of time and limits the time available to a ghost.
We compare the exchange of normal particles, Lee--Wick ghosts and fakeons in Schwinger--Keldysh correlators evaluated at the end of inflation, with results summarised in table~\ref{tab:cosmo}.

Lee--Wick ghosts were found to give signals without the Boltzmann suppression expected for heavy particles~\cite{2510.05204}.
We will find that this is not due to a reversed arrow of time, but to an inverted state, as if heavy particles were already present (section~\ref{sec:cosmoLW}).
Scattering in flat space does not distinguish these two possibilities, while cosmology does.
A fakeon that can decay acquires the first: its decays into normal particles reverse its arrow of time, but do not put it in an inverted state.
So its signals remain  smaller than for Lee--Wick: they are Boltzmann suppressed (sections~\ref{sec:cosmoBare} and~\ref{sec:cosmoDressed}), up to a term due to the end of inflation (section~\ref{sec:cosmoEnd}).
If the ghost mixes with the inflaton, the two are degenerate deep inside the horizon, where the initial vacuum is imposed.
Predictions are then reliable only if the mixing is small (section~\ref{sec:cosmoDegeneracy}).
This is the case for the spin-2 ghost of four-derivative gravity, whose signals we finally compute (section~\ref{sec:cosmoSpin2}).

\subsection{Normal particles}\label{sec:cosmoNormal}
We here summarize the standard but non-trivial formalism used to compute cosmo-collider effects of normal particles.
Cosmological collider signals are expectation values of fields at the end of inflation (in-in correlators), rather than scattering amplitudes.
The Schwinger--Keldysh formalism~\cite{1703.10166} allows to compute such signals:
the density matrix is evolved forward and backward in time, so that each field is doubled into copies on the two branches, labelled by $a=\pm$.
The field $G$ exchanged between the inflaton fluctuations, for now a normal scalar with mass $M$, thereby has four propagators $D_{ab}(k;\tau_1,\tau_2)$,
where $k$ is the comoving momentum and $\tau$ is conformal time.
They are written in terms of the Bunch--Davies mode functions~\cite{2510.05204}
\beq\label{eq:uBD}
u_k(\tau)=-i\,e^{-\pi\mu/2+i\pi/4}\,\frac{\sqrt\pi}{2}\,H\,(-\tau)^{3/2}\,H^{(1)}_{i\mu}(-k\tau),\qquad \mu=\sqrt{\frac{M^2}{H^2}-\frac94},
\eeq
which reduce to $-i\,e^{-ik\tau}/[a(\tau)\sqrt{2k}]$ at early times, as
\beq\label{eq:DN}
\begin{aligned}
D^{\rm N}_{\mp\pm}(k;\tau_1,\tau_2)&=u_k(\tau_{1,2})\,u_k^*(\tau_{2,1}),\\
D^{\rm N}_{++}(k;\tau_1,\tau_2)&=\theta(\tau_1-\tau_2)\,D^{\rm N}_{-+}(k;\tau_1,\tau_2)+\theta(\tau_2-\tau_1)\,D^{\rm N}_{+-}(k;\tau_1,\tau_2),\\
D^{\rm N}_{--}(k;\tau_1,\tau_2)&=\theta(\tau_2-\tau_1)\,D^{\rm N}_{-+}(k;\tau_1,\tau_2)+\theta(\tau_1-\tau_2)\,D^{\rm N}_{+-}(k;\tau_1,\tau_2),
\end{aligned}
\eeq
so that $D^{\rm N}_{++}$ is the usual time-ordered Feynman propagator,
$D^{\rm N}_{--}=D^{\rm N*}_{++}$ is anti-time-ordered, and $D^{\rm N}_{\pm\mp}$ are the Wightman functions.
Each insertion of the interaction Lagrangian on branch $a$ carries a factor $ia$,
and its time is integrated from the remote past to the end of inflation, $\tau=0$.
External lines connect a vertex on the branch $a$ to the late-time curvature perturbation,
through the propagator of the massless inflaton, proportional to $(1-iak\tau)\,e^{iak\tau}$.

\begin{figure}[t]
\centering
$$\includegraphics[width=0.65\textwidth]{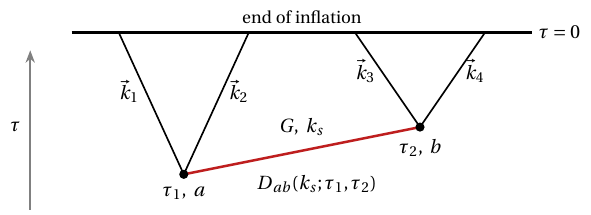}$$
\caption{\em\label{fig:cosmoCollider}Tree-level contribution to the trispectrum of curvature perturbations at the end of inflation, $\tau=0$.
Two pairs of inflaton fluctuations with momenta $\vec k_1,\vec k_2$ and $\vec k_3,\vec k_4$ are connected to vertices at conformal times $\tau_1$ and $\tau_2$,
on the Schwinger--Keldysh branches $a$ and $b$, which exchange the field $G$ with momentum $k_s=|\vec k_1+\vec k_2|$ through the propagator $D_{ab}$.}
\end{figure}

We consider the trispectrum of curvature perturbations at the end of inflation.
Like $2\to2$ scattering, its kinematics is rich enough to reveal the properties of the exchanged particle;
the bispectrum is more easily measured, but has the restricted kinematics of a $1\to2$ decay.

To start, we assume a cubic coupling of $G$ to two curvature perturbations $\zeta$,
so that at tree level $G$ is exchanged with momentum $k_s=|\vec k_1+\vec k_2|$ between the pairs $\vec k_1,\vec k_2$ and $\vec k_3,\vec k_4$, see fig.~\ref{fig:cosmoCollider}.
In general, inflaton interactions with $G$ also lead to extra $\zeta G$ mixing effects that complicate the analysis;
we postpone their discussion to section~\ref{sec:cosmoDegeneracy}.

The two vertices, at $\tau_1$ on the branch $a$ and at $\tau_2$ on the branch $b$, give the factor $(ia)(ib)=-ab$,
while the external lines give $e^{iak_{12}\tau_1+ibk_{34}\tau_2}$, where $k_{ij}=|\vec k_i|+|\vec k_j|$.
Together with the scale factors and possible time derivatives at the vertices, the remaining polynomials in $\tau_{1,2}$ give factors $(-\tau_i)^{p_i}$,
where the powers depend on the assumed interaction.
In a given model the trispectrum is thereby a combination of the seed integrals~\cite{2510.05204}, known analytically~\cite{2208.13790,2301.07047},
\beq\label{eq:seed}
I_{ab}^{p_1 p_2}(r_1, r_2)=-ab\,\frac{k_s^{5+p_1+p_2}}{H^2}\int_{-\infty}^0 d\tau_1\,d\tau_2\,(-\tau_1)^{p_1}(-\tau_2)^{p_2}\,e^{iak_{12}\tau_1+ibk_{34}\tau_2}\,D_{ab}(k_s;\tau_1,\tau_2),
\eeq
with coefficients fixed by the interaction. 
For example, the vertex $G\zeta^2$ gives terms with $p_{1,2} =\{-2,-3,-4\}$,
and the vertex $a^2(\tau)G \zeta'^2$ gives  $p_1=p_2=0$.
We will compare  $I^{p_1p_2}\equiv\sum_{a,b=\pm}I^{p_1p_2}_{ab}$ for normal and ghost exchange.

Scale invariance leaves two ratios, $r_1=k_s/k_{12}$ and $r_2=k_s/k_{34}$.
In the squeezed limit $r_1\ll r_2\ll1$ a normal scalar heavier than $3H/2$ gives two kinds of oscillations~\cite{2510.05204}.
Non-local oscillations, in $\ln(r_1r_2)$, arise from the resonant exchange of particles produced by the expansion,
and are suppressed by the Boltzmann factor $e^{-\pi\mu}$ of the de Sitter temperature $H/2\pi$.
Local oscillations, in $\ln(r_1/r_2)$, arise from virtual exchange between the two vertices, and are local in position space;
for a normal particle they carry the same Boltzmann suppression.
Keeping the leading power of $\mu$ in each oscillation, we obtain
\beq\label{eq:Anormal}
I_{\rm osc}^{p_1p_2}\stackrel{\mu\gg1}{\simeq}-2\pi e^{-\pi\mu}\,r_1^{p_1+5/2}r_2^{p_2+5/2}\,\mu^{3+p_1+p_2}\bigg[\cos\Big(\mu\ln\frac{r_1r_2}{4}\Big)+\sin\Big(\mu\ln\frac{r_1}{r_2}-\pi p_2\Big)\bigg].
\eeq
Here and below we omit the analytic background, equivalent to local interactions in the effective theory obtained by integrating out $G$.
In the bispectrum, obtained for $r_2\to1$, the distinction between local and non-local oscillations is lost.

Finally, a mode with comoving momentum $k$ was relativistic at early times, so that time dilation slowed its evolution.
For $M\gg H$ its proper time between the scale factors $a_{\rm in}$ and $a_f$ is
\beq\label{eq:Tk}
T_k=\int_{t_{\rm in}}^{t_f}\frac{M\,dt}{\sqrt{M^2+k^2/a^2}}=\frac1H\left[{\rm arsinh}\frac{Ma}{k}\right]_{a_{\rm in}}^{a_f}.
\eeq
It stays finite as $a_{\rm in}\to0$, and grows without bound towards the future:
a mode that became non-relativistic $N_e\gg1$ $e$-folds before $a_f$ has $T_k\approx N_e/H$.
For a normal unstable particle the proper time between the vertices controls the damping of the exchange.
Unitarity cancels any subsequent evolution beyond the observation time.
For a ghost the whole interval $T_k$ can matter, as its prescription can involve a future boundary condition.

\subsection{Lee--Wick interpretation of the ghost}\label{sec:cosmoLW}
A Lee--Wick resonance has inverted arrow of time. This was implemented by exchanging the branches~\cite{2510.05204}
\beq\label{eq:LWSK}
D^{\rm LW}_{ab}(k;\tau_1,\tau_2)=D^{\rm N}_{-a,-b}(k;\tau_1,\tau_2)=D^{\rm N*}_{ab}(k;\tau_1,\tau_2),
\eeq
where $D^{\rm N}$ are the propagators of eq.\eq{DN} for a normal scalar of the same mass.
Scattering in flat space only tests $D_{++}$ and its conjugate $D_{--}$. 
Interchanging also the two Wightman functions $D_{\pm\mp}$ is an extra assumption, discussed in section~\ref{sec:cosmoDressed}.
With the Bunch--Davies modes of eq.\eq{uBD} this gives a Boltzmann-unsuppressed local oscillation for $r_1\ll r_2\ll1$~\cite{2510.05204},
\beq\label{eq:Ighostnaive}
I_{\rm osc}^{p_1p_2}\stackrel{\mu\gg1}{\simeq}2\pi\,r_1^{p_1+5/2}r_2^{p_2+5/2}\,\mu^{3+p_1+p_2}
\bigg[\cos\Big(\mu\ln\frac{r_1}{r_2}\Big)+{\cal O}(e^{-\pi\mu})\bigg].
\eeq
The analytic background comes from the branches $a=b$ and has the opposite sign to normal exchange~\cite{2510.05204}.
The unsuppressed term arises from the mixed branches $a=-b$, where the external phases $e^{iak_{12}\tau_1+ibk_{34}\tau_2}$ of eq.\eq{seed} have opposite signs.
For a normal particle the phases of $D^{\rm N}_{+-}$ add to them at both vertices.
Interchanging the two Wightman functions as in eq.\eq{LWSK} allows both vertices to be resonant:
the phase of the heavy mode can cancel the external phases at both $\tau_1$ and $\tau_2$,
as if a heavy particle were already present and could decay, so that the time integrals avoid the Boltzmann suppression.

\medskip

The Lee--Wick condition on the flat-space $S$-matrix does not fix the state of the ghost in de Sitter.
The Bunch--Davies modes describe the vacuum in the remote past.
At fixed observation time, the growth due to the width alone gives a finite factor $e^{\Gamma T_k/2}$ even as $a_{\rm in}\to0$, by eq.\eq{Tk}.
At late times these modes contain a Boltzmann-suppressed component due to particle production by the expansion.
For a ghost with reversed arrow one can instead impose the vacuum at late times, removing this component.
The resulting modes $u_k\propto(-\tau)^{3/2}J_{i\mu}(-k\tau)$ give~\cite{2510.05204}
\beq\label{eq:Ighost}
I_{\rm osc}^{p_1p_2}\stackrel{\mu\gg1}{\simeq}2\pi\,r_1^{p_1+5/2}r_2^{p_2+5/2}\,\mu^{3+p_1+p_2}
\bigg[\cos\Big(\mu\ln\frac{r_1}{r_2}\Big)+e^{-\pi\mu}\sin\Big(\mu\ln\frac{r_1}{r_2}+\pi p_1\Big)+{\cal O}(e^{-2\pi\mu})\bigg].
\eeq
The two choices of modes, eq.s\eq{Ighostnaive} and\eq{Ighost}, differ in the non-local oscillation: with Bunch--Davies modes a Boltzmann-suppressed non-local oscillation survives, while the late-time vacuum removes it.
The dynamical arrow of time, supplied by the width through the decay products, gives a specific answer (section~\ref{sec:cosmoDressed}).

As $r_2\to1$ the seed can diverge as $(1-r_2)^{-2-p_2}$ for $p_2>-2$, or logarithmically for $p_2=-2$~\cite{2510.05204}.
This limit enters the bispectrum, and taking both $r_1,r_2\to1$ gives the corresponding limit for the power spectrum.
The divergence arises at early times, when the ghost is relativistic.
Since $T_k$ stays finite towards the past, the width does not regulate it: the divergence is cut off by the onset of inflation, or by the cutoff of the effective theory (section~\ref{sec:cosmoDegeneracy}).

\subsection{Bare fakeon interpretation of the ghost}\label{sec:cosmoBare}
When the ghost width is negligible, we use the bare time-symmetric kernel of section~\ref{sec:fakeonFiniteT}, built from de Sitter modes.
On each branch this keeps half the difference between the reversed and normal propagators,
\beq\label{eq:fkrule}
D^{\rm fk}_{ab}(k;\tau_1,\tau_2)=-\frac12\,\delta_{ab}\,\big[D^{\rm N}_{ab}(k;\tau_1,\tau_2)-D^{\rm N}_{-a,-b}(k;\tau_1,\tau_2)\big].
\eeq
So $D^{\rm fk}_{+-}$ and $D^{\rm fk}_{-+}$ vanish, and $D^{\rm fk}_{\pm\pm}$ equal $\mp\frac12\,{\rm sign}(\tau_1-\tau_2)$ times the commutator $D^{\rm N}_{-+}-D^{\rm N}_{+-}$,
which does not depend on the state, so that no choice of ghost vacuum is needed.
The Bunch--Davies modes of eq.\eq{uBD} and the late-time modes $u_k\propto J_{i\mu}(-k\tau)$ of section~\ref{sec:cosmoLW} give the same
\beq\label{eq:fkSK}
D^{\rm fk}_{\pm\pm}=\mp\frac{\pi H^2}{4\sinh\pi\mu}\,{\rm sign}(\tau_1\!-\!\tau_2)(\tau_1\tau_2)^{3/2}
\big[J_{i\mu}(-k\tau_1)J_{-i\mu}(-k\tau_2)\!-\!J_{-i\mu}(-k\tau_1)J_{i\mu}(-k\tau_2)\big].
\eeq
The products $J_{i\mu}J_{i\mu}$ and $J_{-i\mu}J_{-i\mu}$ behave as $(\tau_1\tau_2)^{\pm i\mu}$ at late times and give non-local oscillations.
They  cancel, as no fakeon is produced.
At late times only the local terms remain,
\beq\label{eq:fkLate}
D^{\rm fk}_{\pm\pm}(k;\tau_1,\tau_2)\approx\mp\frac{iH^2}{2\mu}\,(\tau_1\tau_2)^{3/2}\,{\rm sign}(\tau_1-\tau_2)\,\sin\Big(\mu\ln\frac{\tau_1}{\tau_2}\Big),
\eeq
with no Boltzmann factor.
We focus on real $\mu$, where the modes oscillate and the fakeon kernel is simplest, as in~\cite{2005.10293}.
For imaginary $\mu$ the kernel grows exponentially also towards the past, so that the acausality is no longer confined to short times~\cite{2306.04687}.

\begin{figure}[t]
\centering
\includegraphics[width=0.97\textwidth]{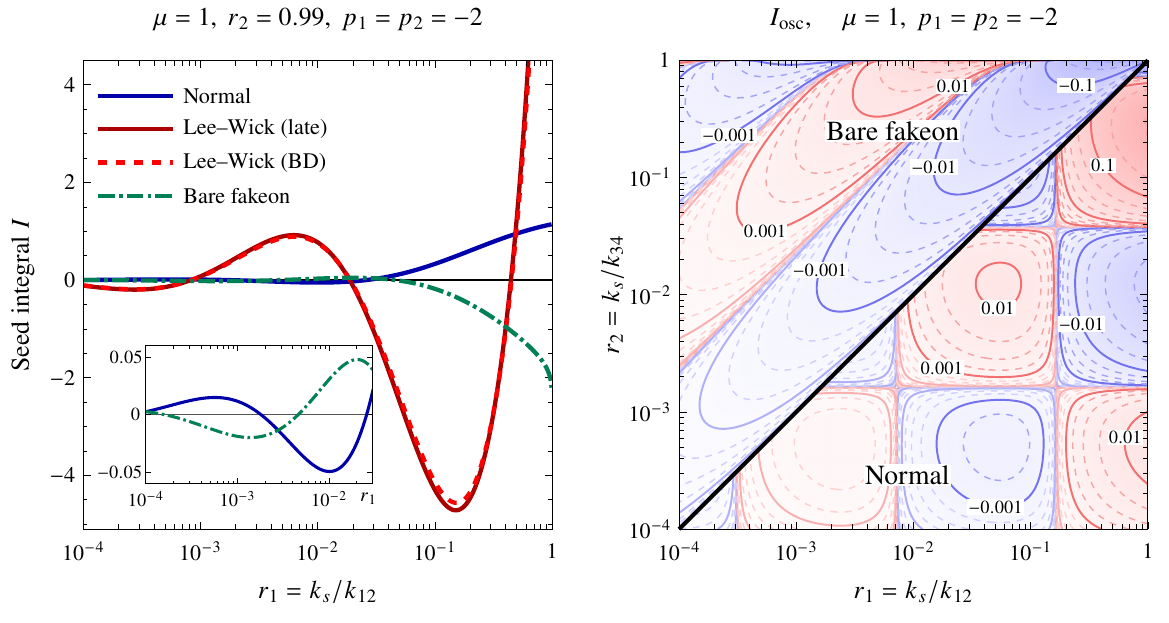}
\caption{\em Numerical seeds for $\mu=1$ and $p_1=p_2=-2$.
The left panel shows the full result at $r_2=0.99$, with the normal and fakeon curves magnified in the inset.
The right panel shows the oscillatory part (red for positive, blue for negative), for the fakeon above the diagonal and for normal exchange below.
The fakeon gives diagonal bands (local oscillations). Normal exchange gives a checkerboard (local and non-local oscillations).}
\label{fig:cosmoSeeds}
\end{figure}

Only the same-branch seeds contribute, and $I^{p_1p_2}_{--}=I^{p_1p_2*}_{++}$.
For $r_1\ll r_2\ll1$ and $p_1,p_2>-5/2$
we obtain the oscillatory contribution
\beq\label{eq:fkosc}
\begin{aligned}
I_{\rm osc}^{p_1p_2}
&\stackrel{\mu\gg1}{\simeq}\pi e^{-\pi\mu}\,r_1^{p_1+5/2}r_2^{p_2+5/2}\,\mu^{3+p_1+p_2}
\bigg[\sin\Big(\mu\ln\frac{r_1}{r_2}-\pi p_2\Big)+\sin\Big(\mu\ln\frac{r_1}{r_2}+\pi p_1\Big)\bigg].
\end{aligned}
\eeq
The time-symmetric kernel gives equal weight to the sin terms of eq.s\eq{Anormal} and\eq{Ighost}, with the normal exchange sign reversed.

Unlike for Lee--Wick, the local oscillation of the bare fakeon is Boltzmann suppressed, as for a normal particle (table~\ref{tab:cosmo}).
Physically, the mixed propagators $D_{\pm\mp}$ describe on-shell heavy particles crossing a cut.
For a normal particle they carry the Boltzmann-suppressed abundance produced by the expansion.
Interchanging them, as for Lee--Wick, acts as if heavy particles were already present with an unsuppressed abundance (section~\ref{sec:cosmoLW}).
A fakeon has no abundance at all, $D^{\rm fk}_{\pm\mp}=0$: it is only exchanged virtually,
and in the vacuum a virtual heavy exchange costs a Boltzmann factor.

For $p_1=p_2=-2$ (fig.~\ref{fig:cosmoSeeds}), the full fakeon seed grows as $\ln(1-r_2)$ near $r_2=1$, with a Boltzmann-suppressed coefficient. The normal seed stays finite.
The logarithm arises when the phases match at early times and is regulated by the onset of inflation or by the cutoff of the effective theory.

\subsection{Fakeon/Lee--Wick hybrid interpretation of the ghost}\label{sec:cosmoDressed}
In flat space a fakeon coupled to normal particles acquires a width $\Gamma$ and, if the coupling lasts longer than $1/\Gamma$, the advanced response of Lee--Wick (section~\ref{sec:fakeonFiniteT}).
Does this also interchange the two Wightman functions, as assumed for Lee--Wick in eq.\eq{LWSK}?
This now becomes a dynamical question.
To answer in de Sitter we couple the ghost to a normal scalar $N$ as $\mathcal L_{\rm int}=-g\,GN^2$, and resum the bubbles of $N$ in all four Schwinger--Keldysh propagators.%
\footnote{With $n$ species $N_j$ coupled as $\mathcal L_{\rm int}=-(g/\sqrt n)\,G\sum_jN_j^2$, only the chain of $N$ bubbles survives in the ghost propagator at large $n$ and fixed $g$.
Diagrams such as ghost exchange inside the $N$ loops are suppressed by $1/n$.}
We assume that $N$ is in the Bunch--Davies state and, for simplicity, that it is massless and conformally coupled, so that $aN$ propagates as in flat space.
The result will only depend on the width $\Gamma$ and on the state of $N$.
Starting from the bare fakeon propagators of eq.\eq{fkSK}, the dressed propagators obey the matrix Dyson equation
\beq\label{eq:DysonSK}
D=D^{\rm fk}+D^{\rm fk}\,\Sigma\,D,\qquad
\Sigma_{ab}=-ab\,g^2\langle N_a^2 N_b^2\rangle_{\rm c},
\eeq
where products include integration over the vertices and $\Sigma$ includes their signs.
It is convenient to use the Keldysh combinations
\beq\label{eq:Keldysh}
G_{\rm R}=D_{++}-D_{+-},\qquad G_{\rm A}=D_{++}-D_{-+},\qquad G_{\rm K}=D_{-+}+D_{+-}.
\eeq
Here $G_{\rm A}(t_1,t_2)=G_{\rm R}(t_2,t_1)$.
For a normal particle $G_{\rm R}=\theta(t_1-t_2)(D_{-+}-D_{+-})$ is retarded.
For the bare fakeon $G_{\rm R}=G_{\rm A}=D^{\rm fk}_{++}$ is time-symmetric and $G_{\rm K}=0$.
In this basis the Dyson equation becomes triangular. The response to a source obeys
\beq\label{eq:dressedSK}
G_{\rm R}=G^0_{\rm R}+G^0_{\rm R}\,\Sigma_{\rm R}\,G_{\rm R},\qquad
G^0_{\rm R}=D^{\rm fk}_{++},\qquad \Sigma_{\rm R}=\Sigma_{++}+\Sigma_{+-}.
\eeq
Since $D^{\rm fk}_{\mp\pm}=0$ and $D^{\rm fk}_{--}=-D^{\rm fk}_{++}$, the other propagators follow as
\beq\label{eq:dressedD}
D_{\mp\pm}=-G_{\rm R}\,\Sigma_{\mp\pm}\,G_{\rm A},\qquad D_{++}=\frac{D_{-+}+D_{+-}+G_{\rm R}+G_{\rm A}}{2}.
\eeq
The state of the ghost does not enter: the initial-state term of the Keldysh equation, proportional to $G^0_{\rm K}=D^{\rm fk}_{-+}+D^{\rm fk}_{+-}$, vanishes,
so that the cut propagators are fixed by the decay products alone.
Unlike for Lee--Wick, no choice of ghost mode functions is needed.\footnote{These propagators describe the tree-level exchange of one ghost, while loops with more ghosts need the extra rule of section~\ref{sec:fakeonPairs}. Loops with one ghost also need a rule: the integration path continued from Euclidean momenta (section~\ref{sec:paradox}). We leave the implementation of these loop rules during inflation open.}

\medskip

At late times, for $k/a\ll H$, the source $g\,a^{3/2}N^2$ of the rescaled field $a^{3/2}G$ becomes stationary.
Let $T$ be the proper time for which the ghost is coupled to its decay products.
To exhibit the pole, we take $\Gamma T\gg1$ before the narrow-width limit.
With $G(\omega)=\int d(t_1-t_2)\,e^{i\omega(t_1-t_2)}G(t_1,t_2)$, eq.\eq{dressedSK} gives for the rescaled field near the positive-frequency pole $\Omega=\mu H$
\beq\label{eq:dressedPole}
G_{\rm R}(\omega)\simeq\frac{-i}{2\Omega(\omega-\Omega-i\Gamma/2)},\qquad
2\Omega\Gamma=\Sigma_{-+}(\Omega)-\Sigma_{+-}(\Omega),
\eeq
where we absorbed the mass shift into $\Omega$: the width is the net rate of emission minus absorption of pairs $NN$.
The pole lies above the real axis, giving the advanced response $G_{\rm R}\simeq-G^{\rm N}_{\rm A}$.

The two terms in the width describe emission and absorption of a pair of normal particles.
Their ratio fixes the relative weights of the two frequencies in the ghost propagator.
Indeed, $G_{\rm A}(\omega)=-G_{\rm R}(\omega)^*$, so that the common factor $|G_{\rm R}(\omega)|^2$ in eq.\eq{dressedD} cancels in
\beq\label{eq:dressedBalance}
\frac{D_{+-}(\omega)}{D_{-+}(\omega)}
=\frac{\Sigma_{+-}(\omega)}{\Sigma_{-+}(\omega)}
=e^{-2\pi\omega/H}.
\eeq
The last equality follows from the Bunch--Davies correlator of $N^2$~\cite{1511.06649},
and holds for any source in equilibrium at the de Sitter temperature.
At the pole the weights are thus in the usual thermal ratio $n/(1+n)$ with $n=1/(e^{2\pi\mu}-1)$.\footnote{If the
ghost lives longer than inflation, one needs to take into account an extra effect (to be discussed in section~\ref{sec:cosmoEnd}): 
what happens after the end of inflation affects the ghost during inflation, modifying $n$ and correlating its positive and negative frequencies $\pm\Omega$.}
So the width makes the response advanced while the decay products keep the usual thermal weights of the two frequencies, rather than inverted ones.
The branch interchange of eq.\eq{LWSK} instead interchanges the Wightman functions and keeps the response retarded,
$G^{\rm LW}_{\rm R}=D^{\rm N}_{--}-D^{\rm N}_{-+}=-G^{\rm N}_{\rm R}$.
Near the pole an advanced response with the usual state and a retarded response with the inverted state give the same $D_{++}\simeq D^{\rm N}_{--}$:
flat-space scattering does not distinguish them, while the mixed branches of cosmological correlators do.

\medskip

The proper time between the vertices controls the damping of the exchange.
The total proper time $T$ controls how far the time-symmetric response has turned into the advanced one.
In flat space we varied $T$ by switching the interaction on and off (section~\ref{sec:fakeonTwin}).
During inflation time dilation limits the proper time towards the past, eq.\eq{Tk}.
Taking the end of inflation as the future boundary gives $T\approx N_e/H$.

\begin{table}[t]
\centering\small
\renewcommand{\arraystretch}{1.3}
\begin{tabular}{llll}
\toprule
\textbf{Exchanged particle} & \textbf{Oscillation in $\ln(k_{12}/k_{34})$} & \textbf{Oscillation in $\ln(k_{12}k_{34}/K^2)$} & $K$\\
\midrule
Normal particle & Boltzmann suppressed & Boltzmann suppressed & $k_s$\\
\rowcolor{orange!7}
Lee--Wick ghost, Bunch--Davies modes & unsuppressed & Boltzmann suppressed & $k_s$\\
\rowcolor{orange!7}
Lee--Wick ghost, late-time vacuum & unsuppressed & absent & \\
\rowcolor{yellow!10}
Bare fakeon & Boltzmann suppressed & absent & \\
\rowcolor{green!5}
Lee--Wick/fakeon hybrid & Boltzmann suppressed & exponentially suppressed & $k_{\rm end}$\\
\bottomrule
\end{tabular}
\caption{\em\label{tab:cosmo}Oscillations in the squeezed trispectrum due to the exchange of a heavy particle.
The first (local) measures the time between the two vertices.
The second measures the sum of their time separations from particle production.
For the usual non-local oscillation this happens when $k_s$ exits the horizon, $K=k_s$.
For the hybrid it happens at the end of inflation, $K=k_{\rm end}$ (section~\ref{sec:cosmoEnd}).
We neglect the mixing with the inflaton (section~\ref{sec:cosmoDegeneracy}).
All ghosts also give a smooth background, with sign opposite to a normal particle.}
\end{table}

On this late-time interval we use the envelope of eq.\eq{fakeonKernel} in eq.\eq{dressedD}.
In the narrow-width limit at fixed $\Gamma T$ and negligible damping between the vertices, $\Gamma|t_1-t_2|\ll1$, we obtain
\beq\label{eq:dressedMixed}
[a(t_1)a(t_2)]^{3/2}D_{+-}(k;t_1,t_2)\simeq\frac{\tanh(\Gamma T/4)}{2\Omega}\left[(1+n)\,e^{i\Omega(t_1-t_2)}+n\,e^{-i\Omega(t_1-t_2)}\right].
\eeq
To the same accuracy $D_{++}\simeq D^{\rm fk}_{++}+(D_{-+}+D_{+-})/2$, and the other two propagators follow by complex conjugation.
The phases depend only on the time difference, so that no non-local oscillation arises.
Using eq.\eq{fkrule}, this can be written in terms of the propagators $D^{\rm N}$ of a normal particle 
(here in the thermal state selected by the decay products, rather than in the Bunch--Davies vacuum)
\beq\label{eq:hybridDN}
D_{\pm\mp}\simeq\tanh\frac{\Gamma T}{4}\,D^{\rm N}_{\pm\mp},\qquad
D_{\pm\pm}\simeq\frac12\Big(1+\tanh\frac{\Gamma T}{4}\Big)D^{\rm N}_{\mp\mp}-\frac12\Big(1-\tanh\frac{\Gamma T}{4}\Big)D^{\rm N}_{\pm\pm},
\eeq
For $\Gamma T\ll1$ eq.\eq{hybridDN} reduces to the bare fakeon.
For $\Gamma T\gg1$ it gives $D_{\pm\pm}\simeq D^{\rm N}_{\mp\mp}$ as in Lee--Wick, but $D_{\pm\mp}\simeq D^{\rm N}_{\pm\mp}$ unlike in Lee--Wick, eq.\eq{LWSK}:
the arrow of time is reversed, but the state is not inverted.

Inserting eq.\eq{hybridDN} in eq.\eq{seed} gives, for $r_1\ll r_2\ll1$, $p_1,p_2>-5/2$ and $(\Gamma/H)|\ln(r_1/r_2)|\ll1$
\beq\label{eq:fkdressed}
\begin{aligned}
I_{\rm osc}^{p_1p_2}
&\stackrel{\mu\gg1}{\simeq}\pi e^{-\pi\mu}\,r_1^{p_1+5/2}r_2^{p_2+5/2}\,\mu^{3+p_1+p_2}\\
&\quad\times\bigg[\Big(1-\tanh\frac{\Gamma T}{4}\Big)\sin\Big(\mu\ln\frac{r_1}{r_2}-\pi p_2\Big)
+\Big(1+\tanh\frac{\Gamma T}{4}\Big)\sin\Big(\mu\ln\frac{r_1}{r_2}+\pi p_1\Big)\bigg].
\end{aligned}
\eeq
The bare fakeon gives equal weight to the two sin terms, as in eq.\eq{fkosc}.
For $\Gamma T\gg1$ the first weight tends to zero and the second to two.
Comparing with the Lee--Wick result for the late-time vacuum, eq.\eq{Ighost}, we recover its Boltzmann-suppressed sin term with the same coefficient and phase.
The unsuppressed cos term is absent, so that in table~\ref{tab:cosmo} the dressed fakeon has the same local oscillations as the bare one.
So the decay width dynamically gives the fakeon the reversed arrow of Lee--Wick, but not the inverted state of eq.\eq{LWSK}:
the unsuppressed signals of section~\ref{sec:cosmoLW} do not arise, because few heavy particles are present at the de Sitter temperature.

Some values of $p_{1,2}$ behave in special ways.
For $p_1=-2$, $p_2=-1$ the two sin terms in eq.\eq{fkdressed} have opposite signs.
They cancel for the bare fakeon. For the dressed fakeon the oscillation amplitude grows as $\tanh(\Gamma T/4)$:
the oscillation exists only because of the width and directly measures the future boundary, although it remains Boltzmann suppressed.
For $p_1=p_2=-2$ (fig.~\ref{fig:cosmoSeeds}) or $p_1=p_2=0$ (the vertex $a^2G\zeta'^2$) the two sin terms coincide and the leading result is independent of $\Gamma T$.
Keeping the full $\mu$ dependence we find
\begin{align}
I_{\rm osc}^{-2,-2}&\simeq\frac{\pi\sqrt{r_1r_2}}{\mu\cosh\pi\mu}\bigg[\sin\Big(\mu\ln\frac{r_1}{r_2}\Big)+\frac{\tanh(\Gamma T/4)}{\sinh\pi\mu}\cos\Big(\mu\ln\frac{r_1}{r_2}\Big)\bigg],\label{eq:fkdressedMinusTwo}\\
I_{\rm osc}^{0,0}&\simeq(r_1r_2)^2\Big(\mu^2+\frac14\Big)\Big(\mu^2+\frac94\Big)I_{\rm osc}^{-2,-2}.\label{eq:fkdressedZero}
\end{align}
In both cases the width correction on the same branches cancels after integration, leaving only the mixed branches to shift the phase.
As $\Gamma T$ increases from zero to infinity the phase increases by $\arctan(1/\sinh\pi\mu)$ and the amplitude by a factor $\coth\pi\mu$.
Both effects are exponentially small at large $\mu$.

The results above assume that the ghost decays during inflation, into particles in the de Sitter state.
A ghost that lives longer than inflation, as in four-derivative gravity, decays later.
Its arrow of time is still reversed during inflation, as $\Gamma T\gg1$, but its state is now selected by what happens after inflation, that we discuss next.

\subsection{Ghost production after inflation end}\label{sec:cosmoEnd}
So far we ignored what happens after inflation.
For normal particles this is justified: inflationary predictions do not depend on the uncertain subsequent phase,
as curvature perturbations are conserved outside the horizon.
However, while a normal particle keeps memory of its past for a time $1/\Gamma$, 
a ghost is acausal.
If $1/\Gamma$ is longer than inflation, as in four-derivative gravity, the ghost propagators during inflation are affected by what happens afterwards.
For example, normal particles produced at reheating or during the later big bang can change $n$ during inflation.

Let us consider a minimal case: universal gravitational production.
This is relevant for the spin-2 ghost with gravitational couplings and decay rate $\Gamma\sim M^3/\bar M_{\rm Pl}^2 \ll H$.
When inflation ends, the changing expansion rate produces quanta with mass $M\sim H$~\cite{2312.09042}.
This can be seen from the mode equation.
Far outside the horizon a spin-2 ghost becomes a homogeneous shear $G$, the same for all helicities. The rescaled $\tilde G=a^{3/2}G$ obeys~\cite{1703.08012}
\beq\label{eq:spinMode}
\ddot{\tilde G}+ \Omega^2 \tilde G=0,\qquad \Omega^2 = M^2-\frac{H^2}{4}-\frac{\dot H}{2}.
\eeq
So the ghost oscillates with frequency $\sqrt{M^2-H^2/4}=\mu H$ during inflation, and with frequency $M$ long after it.
When $H$ changes at the end of inflation, positive and negative frequencies mix.
The real field is $\tilde G(t)=c\,u(t)+c^* u^*(t)$ in terms of a complex wave $u$. The wave that later is $e^{-iMt}/\sqrt{2M}$ was during inflation
\beq
u(t)=\frac{\alpha\,e^{-i\Omega t}+\beta\,e^{i\Omega t}}{\sqrt{2\Omega}},\qquad |\alpha|^2-|\beta|^2=1,
\eeq
where the time $t$ is measured from the end of inflation, and $|\beta|^2$ is the number of normal particles that would be produced in each mode.
For small $\beta$ the solution is $|\beta|\simeq\big|\int dt\,(\dot\Omega/2\Omega)\,e^{-2i\int\Omega\,dt}\big|$.
For the ghost we can use eq.\eq{hybridDN}, where the state in $D^{\rm N}$ is selected by the decay products.
Long after inflation they are in their vacuum at energies $\sim M$, so that they select the wave $u$: the rescaled $D^{\rm N}_{+-}$ is $u^*(t_1)u(t_2)$.
Compared to eq.\eq{dressedMixed}, $n$ is replaced by $|\beta|^2$: this changes the local cos term of eq.\eq{fkdressedMinusTwo}, a small effect for $M\gtrsim H$.
More importantly, an interference term $2\Re[\alpha\beta^*e^{-i\Omega(t_1+t_2)}]$ appears.
It is linear in $\beta$, and contributes to eq.\eq{fkdressedMinusTwo} as
\beq\label{eq:endInflation}
\Delta I_{\rm osc}^{-2,-2}\simeq\frac{2\pi\sqrt{r_1r_2}}{\mu}\,|\alpha\beta|\,\cos\Big(\mu\ln\frac{k_{12}k_{34}}{k_{\rm end}^2}+\varphi\Big),
\eeq
where $k_{\rm end}$ is the momentum that exits the horizon at the end of inflation and $\varphi$ is a constant phase.
Unlike the non-local oscillation of a normal particle, it does not depend on $k_s$.
This oscillation counts the time left before the end of inflation: it depends on the overall size of the momenta and breaks scale invariance.

This extra term is exponentially suppressed for $M\gg H$, because the expansion rate changes too smoothly to produce heavy particles.
However, the suppression differs from the Boltzmann factor, and depends on how inflation ends.
Solving eq.\eq{spinMode} in Starobinsky inflation we find $|\beta|\approx0.03$ for $M=H$, decreasing roughly as $e^{-2M/H}$ for heavier ghosts.
The extra term is then half of the sin term of eq.\eq{fkdressedMinusTwo} for $M=H$, and dominates for heavier ghosts.


\subsection{Ghost degeneracy with the inflaton}\label{sec:cosmoDegeneracy}
The coupling of a ghost $G$ to two inflatons $\phi$ generally also mixes $G$ with $\zeta$, since one of the two inflaton fields can be replaced by its rolling background.
For example, consider the shift-symmetric coupling 
$G (D_\mu \phi)^2/\Lambda=G[\dot\phi^2-(\nabla\phi)^2/a^2]/\Lambda$.
Writing $\phi=\phi_0(t)+\delta\phi$, with $\zeta=-H\,\delta\phi/\dot\phi_0$ in spatially flat gauge, 
gives the cubic vertex responsible for the trispectrum together with the mixing~\cite{0909.0496}
\beq\label{eq:transfer}
\mathscr{L}_{\rm mix}=\rho\,G\,\delta\dot\phi,\qquad \rho=\frac{2\dot\phi_0}{\Lambda},\qquad
\frac{|\rho|}{H}=2\sqrt{2\epsilon}\,\frac{\bar M_{\rm Pl}}{\Lambda}.
\eeq
The mixing mass $\rho$ is slow-roll suppressed by $\sqrt\epsilon$, but can be of order $H$ if $\Lambda\ll\bar M_{\rm Pl}$.

Even a small mixing matters near degeneracy.
Between modes with physical momentum $p$ the derivative interaction gives a mixing coefficient $\rho$ independent of $p$:
the time derivative supplies a factor $p$, compensated by the normalisation of the two modes.
Deep inside the horizon the two modes are relativistic, and their frequencies differ only by $M^2/2p$, up to corrections of order $H^2/p$.
Normal particles would undergo level repulsion.
In the ghost case, the two frequencies merge at $p_*=|M^2-\rho^2|/2|\rho|$ (at fixed  background).
Above $p_*$ the mixing exceeds the splitting and, as in case c) of section~\ref{sec:classical},
the ghost and the inflaton fluctuation form a pair with complex frequencies.
In flat space Lorentz invariance prevents this: a mass mixing $m^2G\,\delta\phi$ gives a matrix element $m^2/2p$, which decreases like the splitting.
The rolling background selects a frame, allowing a mixing that does not decrease.

\smallskip

At $p\gtrsim p_*$ the two frequencies nearly coincide and the mixing acts coherently:
the waves keep their direction in field space, while the inflaton and $G$ directions turn with the trajectory.
For normal fields this turn of the inflationary trajectory is a rotation~\cite{2408.07069},
which converts adiabatic into isocurvature modes with bounded amplitudes.
For a ghost the field-space metric is indefinite, so that the turn becomes a boost, by a hyperbolic angle that grows by about $\rho/2H$ per $e$-fold.
A mode thereby accumulates the `rapidity' $B_k\simeq(\rho/2H)\ln(p_{\rm in}/p_*)$ above $p_*$, where $p_{\rm in}$ is its physical momentum when it enters the regime of validity of the effective theory.
Since $p_{\rm in}$ is bounded by the cutoff $\Lambda$, so is $B_k$: what matters is the state in which modes are born, as in the trans-Planckian problem, rather than the onset of inflation.
Neglecting the subsequent dressing and phase accumulation, the amplitudes $c_n$ of the free inflaton wave and $c_g$ of the free ghost wave, as in section~\ref{sec:2states},
before (unprimed) and after (primed) are related by
\beq\label{eq:boost}
\binom{c_n'}{c_g'}=\begin{pmatrix}\cosh B_k&-\sinh B_k\\-\sinh B_k&\cosh B_k\end{pmatrix}\binom{c_n}{c_g}.
\eeq
The consequences depend on how the ghost is treated.
\begin{itemize}
\item[-] With an indefinite norm and Bunch--Davies modes for both fields, $c_g=0$, the amplitudes grow as $\cosh B_k$.

\item[-] The fakeon condition fixes the free ghost coefficients at the two ends of the interval to opposite values, $c_g'+c_g=0$ (section~\ref{sec:fakeonFiniteT}).
Eq.\eq{boost} then gives $c_n'=c_n$ and $c_g'=-\tanh(B_k/2)\,c_n$:
the inflaton wave, suppressed in the middle of the regime, leaves it with its original amplitude,
while the ghost acquires a correlated wave.
The inflaton power spectrum is thereby unaffected at leading order, while correlators involving the ghost change:
the correlated ghost wave restores non-local oscillations in the trispectrum, absent for the bare fakeon (section~\ref{sec:cosmoBare}), with weight $\tanh^2(B_k/2)$,
and gives the bispectrum a local oscillation proportional to $\rho\tanh(B_k/2)$, still Boltzmann suppressed.

\item[-] If the ghost has the time to decay, $\Gamma T\gg1$, the dressed fakeon acquires the advanced response of Lee--Wick (section~\ref{sec:cosmoDressed}).
This amounts to the future condition $c_g'=0$: no ghost wave leaves the degenerate regime.
Eq.\eq{boost} then gives $c_n'=c_n/\cosh B_k$: the coherent inflaton wave is reduced,
and the missing part is replaced by incoherent noise from the decay products of the ghost,
so that the inflaton power spectrum changes only by Boltzmann-suppressed terms.
\end{itemize}
A second effect concerns the definition of the fakeon itself.
The fakeon prescription is attached to a pole of the quadratic propagator.
For a normal particle a mass correction can be included in the free propagator or resummed as an interaction, with the same result.
For the fakeon the two differ: as for the width
the prescription does not commute with resumming the self-energy, unless it is reapplied to the shifted pole.
In flat space only the real part of the self-energy can be absorbed in this way (section~\ref{sec:fakeonClassical}).
In cosmology, however, time-dependent vacuum expectation values, such as the rolling inflaton, make masses and mixings, and thereby the identity of the fields, change with time.
The fakeon must then specify which quadratic operator and which degrees of freedom it projects.

In the present case, after horizon exit the mixing shifts the frequency of $a^{3/2}G$ from $\mu H$ to $\Omega=\sqrt{M^2-9H^2/4-\rho^2}$.
Imposing the fakeon condition $c_g(T)+c_g(0)=0$ of section~\ref{sec:fakeonFiniteT} on the unmixed modes,
the two frequencies accumulate over $N_e$ $e$-folds the relative phase $\delta\simeq\rho^2N_e/2\mu H^2$,
which combines with the width as $\Gamma T/2+i\delta$ in eq.\eq{fakeonKernel}.
Even without a width, the late-time response then depends on the duration of inflation,
and the local oscillation of section~\ref{sec:cosmoBare} is shifted in phase by $\delta/2$.
Imposing the fakeon condition instead on the exact free solutions of the full quadratic operator
gives the time-symmetric kernel $\frac12(G_{\rm R}+G_{\rm A})$ of that operator, and removes $\delta$,
even where the evolution is not adiabatic, as at the end of inflation, provided that the frequency stays real.
This suggests applying the fakeon prescription to the full quadratic theory. 

But which of its modes should be projected out?
In the degenerate regime the instantaneous eigenmodes of the inflaton--ghost system have complex frequencies and zero norm, as in case c) of section~\ref{sec:2states},
so that neither can be identified as the ghost.
One can keep the original field $G$, as done above, or transport backwards the ghost identified at late times;
nothing in the instantaneous spectrum selects one choice.
The fakeon becomes ill-defined precisely where the ghost is degenerate with a normal state.

The previous sections neglect the mixing, and remain valid for $B_k\ll1$.
Large signals, however, need large couplings, and the transfer vertex and the cubic vertex arise from the same coupling.
For $\rho\sim H$, a ghost strong enough to leave an observable signal in next-generation experiments
has $B_k$ of order one, so that its degeneracy with the inflaton modifies the signal at leading order:
the ghost becomes visible where its degeneracy problem appears.

\subsection{Spin-2 ghost of quadratic gravity}\label{sec:cosmoSpin2}
We now focus on a special motivated theory: the spin-2 ghost of four-derivative gravity.
This ghost couples to the energy-momentum tensor with gravitational strength, so that its effects are predicted but small, at the level of other gravitational effects.

\subsubsection{The power spectrum}
The spin-2 part of the four-derivative graviton propagator has a massless graviton pole and a massive ghost pole.
Outside the horizon the massless mode freezes, while the massive mode decays even if retained as a quantum state.
The residue $M^2/(M^2+2H^2)$ of the massless graviton therefore suppresses the late-time tensor power spectrum.
For a canonical inflaton and the Bunch--Davies graviton vacuum, the fakeon prescription~\cite{2005.10293} and indefinite-norm quantisation~\cite{2502.03543} give the same $r\simeq16\epsilon M^2/(M^2+2H^2)$ and $n_T\simeq-r/8$ at tree level and to leading order in slow roll.

In de Sitter space the massive mode $\tilde G=a^{3/2}G$ obeys eq.\eq{spinMode} with constant $\Omega^2=M^2-H^2/4$ outside the horizon~\cite{1210.7733}.
Ref.~\cite{2005.10293} requires $\tilde G$ to oscillate, giving $M>H/2$.
Below this bound one solution for $\tilde G$ grows exponentially, while both solutions for $G$ still decay.
The time-symmetric Green function for $\tilde G$ then grows exponentially with $|t-t'|$, enhancing the fakeon response to sources in the distant future~\cite{2306.04687}.
Whether this response converges depends on how fast the source decays, as we check below for the bispectrum.

If the inflaton is the scalaron, the spin-0 component of the graviton, one gets Starobinsky inflation.
On the plateau $H\simeq m_\phi/2$, where $m_\phi$ is the scalaron mass, so the bound reads $M>m_\phi/4$.
Since $N_e^2r\simeq12M^2/(M^2+2H^2)$, where $N_e$ is the number of $e$-folds from horizon exit to the end of inflation, imposing this bound gives $4/3<N_e^2r<12$~\cite{2005.10293}.

\subsubsection{The scalar bispectrum}
We focus on a spin-2 ghost with $M\sim H\ll M_{\rm Pl}$.
Its gravitational decay width $\Gamma\sim M^3/M_{\rm Pl}^2$ gives $\Gamma N_e/H\ll1$ over the last 60 $e$-folds: {the ghost lifetime is longer than inflation.}
We first use the bare fakeon propagator, as if interactions stopped at the end of inflation,
and next include the reversed arrow of time (section\sect{cosmoDressed}) and the end of inflation (section\sect{cosmoEnd}).
The mixing with the inflaton discussed in section\sect{cosmoDegeneracy} remains important.

In the rolling background the stress tensor couples the ghost both to one inflaton fluctuation and to a pair.
Only helicity zero can mix with a single scalar, so only this component contributes to the tree-level exchange in the bispectrum.
Its canonically normalised field $G_0$ obeys the scalar mode equation with mass squared $M^2+2H^2$~\cite{1210.7733,2005.10293}, so that $\mu=[(M/H)^2-1/4]^{1/2}$.

Consider a single canonical inflaton in the Einstein frame, possibly the scalaron.
In spatially flat gauge, eliminating the lapse and shift generates a kinetic mixing between $\delta\phi$ and $G_0$.
We remove it by the field redefinition $\delta\phi\to\delta\phi+\dot\phi_0 G_0/\sqrt6\,H\bar M_{\rm Pl}$.
Since $G_0$ decays, this leaves $\zeta$ unchanged at late times.
Integrating by parts and using the free equations of motion for the external inflaton modes gives, to leading order in slow roll, the interaction Lagrangian per unit physical volume
\beq\label{eq:spinVertices}
\mathscr L_{\rm int}=\frac{G_0}{\sqrt6\,\bar M_{\rm Pl}}\bigg[
2\dot\phi_0\,\delta\dot\phi+(\delta\dot\phi)^2
+(2\delta_{ij}-3(\hat k_3)_i(\hat k_3)_j)\frac{\partial_i\delta\phi\,\partial_j\delta\phi}{a^2}
+6H\frac{\partial_i}{\nabla^2}(\delta\dot\phi\,\partial_i\delta\phi)\bigg],
\eeq
where $\vec k_3$ is the momentum of the ghost and of the inflaton at the mixing vertex, and spatial derivatives are comoving.
The first term gives the transfer vertex of eq.\eq{transfer} with $|\rho|=2\sqrt{\epsilon/3}\,H$.
The other terms give the angular dependence of the bispectrum.

For $k_i=|\vec k_i|$ the seed ratios are $r_1=k_3/(k_1+k_2)$ and $r_2=1$. The angular dependence also involves $d=(k_1-k_2)/k_3$.
We normalize the late-time bispectrum to the dimensionless power $P_\zeta=H^2/8\pi^2\epsilon\bar M_{\rm Pl}^2$ 
in terms of a shape function $S$ as
\beq
\langle\zeta_{\vec k_1}\zeta_{\vec k_2}\zeta_{\vec k_3}\rangle
=(2\pi)^3\delta^3(\vec k_1+\vec k_2+\vec k_3)
\frac{(2\pi)^4P_\zeta^2}{(k_1k_2k_3)^2}\,S(k_1,k_2,k_3).\eeq
For Bunch--Davies inflaton modes both vertices give $(-\tau)^{-2}$ times the phases of eq.\eq{seed}.
We obtain the spin-2 ghost contribution $\Delta S$ to $S$ from a single seed integral,
\beq\label{eq:spinBispectrum}
\Delta S=\frac{\epsilon}{12\,k_1k_2k_3}
\sum_{\rm cyclic}k_3^3\,{\cal D}_{r_1}\,I^{-2,-2}(r_1,1).
\eeq
The cyclic sum puts each leg in turn at the mixing vertex.
The differential operator
\beq\label{eq:spinOperator}
{\cal D}_{r_1}=d^2-1+P_2(d)\bigg[\frac{1-r_1^2}{r_1^2}
-\frac{2-3r_1^2+d^2r_1^4}{2r_1}\,\frac{\partial}{\partial r_1}
-\frac{(1-r_1^2)(1-d^2r_1^2)}4\,\frac{\partial^2}{\partial r_1^2}\bigg]
\eeq
arises by replacing each factor $iak_3\tau$ at the cubic vertex with $-r_1^2\,\partial/\partial r_1$ acting on $e^{iak_3\tau/r_1}$.
The derivative $\partial/\partial r_1$ acts at fixed $k_3,d$ on the full seed, including its analytic background.
Here $P_2(d)=(3d^2-1)/2$ is the second Legendre polynomial, giving the characteristic spin-2 quadrupole~\cite{1503.08043}
in the squeezed limit $r_1\ll1$, where $d\simeq-\hat k_1\cdot\hat k_3$.
For scale-invariant initial conditions $S$ depends only on $k_1/k_3$ and $k_2/k_3$.
For a given initial preparation the result is independent of the inflaton potential at fixed $H,\epsilon,M$.
The bare fakeon and Lee--Wick give the same operator $\mathcal D_{r_1}$ but different propagators in $I$.

\begin{figure}[!t]
\centering
\includegraphics[width=\textwidth]{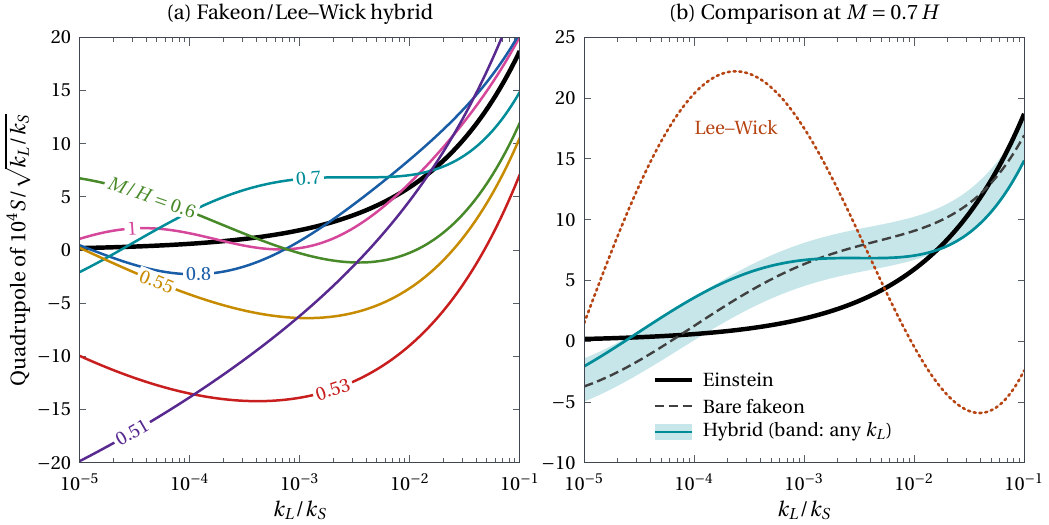}
\caption{\em\label{fig:spin2Quadrupole}Predicted coefficient of  the spin-2 part $P_2(d)$ of the squeezed bispectrum shape function $S$, rescaled by $10^4/\sqrt{k_L/k_S}$.
The thick black curve is the minimal gravitational effect of eq.\eq{einsteinQuadrupole}.
The other curves add the spin-2 ghost contribution of eq.\eq{spinSqueezed}.
Left: Lee--Wick/fakeon hybrid for different ghost masses, including the end of inflation, eq.\eq{spinEnd}, for $k_L$ that exits the horizon $N_e$ $e$-folds before.
Right: comparison at $M=0.7\,H$ with the bare fakeon, eq.\eq{spinFNL}, and with Lee--Wick with Bunch--Davies modes, eq.\eq{spinLW}. The hybrid also depends on $k_L$ itself, through the phase in eq.\eq{spinEnd}: the band is obtained by varying $k_L$ at fixed $k_L/k_S$.
We assume scalaron Starobinsky inflation, $\epsilon\simeq3/4N_e^2$ and $n_s\simeq1-2/N_e$ at $N_e=55$, and prepare each mode at $p_{\rm in}=10^5 H$.}
\end{figure}

In the bispectrum limit $r_2=1$ the bare fakeon seed diverges logarithmically, as found in section~\ref{sec:cosmoBare}.
This divergence is the perturbative manifestation of the degeneracy discussed in section~\ref{sec:cosmoDegeneracy}.
Deep inside the horizon the inflaton and ghost frequencies coincide. The inflaton phase cancels one of the two phases of $J_{\pm i\mu}(-k_3\tau)$ in eq.\eq{fkSK}, leaving a logarithmic integral $\int d\tau/\tau$.
To regulate it we gradually switch on the mixing around conformal time $\tau_{\rm in}<0$,
multiplying the mixing term in eq.\eq{spinVertices} by $e^{\tau/|\tau_{\rm in}|}$.
In the squeezed limit $k_L\equiv k_3\ll k_S\equiv(k_1+k_2)/2$, so $r_1=k_L/2k_S$.
The initial physical momentum of the long mode is $p_{\rm in}=k_L/a(\tau_{\rm in})\simeq Hk_L|\tau_{\rm in}|$.
For $p_{\rm in}\gg H$ at fixed $\mu$ we expand the massive mode only at the short vertex.
For $M>H/2$ we find
\beq
\label{eq:spinSqueezed}
\Delta S_{\rm osc}\simeq P_2(d)\bigg[f_{\rm NL}^{\rm osc} 
\Big(\frac{k_L}{k_S}\Big)^{1/2+i\mu}+{\rm c.c.}\bigg],\qquad
f_{\rm NL}^{\rm osc} =\frac{\epsilon\sqrt\pi\,4^{-i\mu}}{48i\sinh\pi\mu}
\Big(\frac12-i\mu\Big)\Big(\frac92+i\mu\Big)
\frac{\Gamma(\frac12+i\mu)}{\Gamma(1+i\mu)}B,
\eeq
with a prescription-dependent $B$.
For $\mu\gg1$ the prefactor of $B$ has modulus $\simeq(\epsilon\sqrt\pi/24)\mu^{3/2}e^{-\pi\mu}$.
\begin{subequations}\label{eq:spinB}
\begin{itemize}
\item For the bare fakeon, eq.\eq{fkSK} gives
\beq\label{eq:spinFNL}
B_{\rm fk}(0)=\ln\frac{2p_{\rm in}}{H}-2\gamma_{\rm E}-2\psi\Big(\frac12-i\mu\Big),
\eeq
where $\psi=\Gamma'/\Gamma$. The oscillation is therefore Boltzmann suppressed at large $\mu$.

\item For Lee--Wick we use eq.\eq{LWSK} with Bunch--Davies modes.
The oscillation comes from the region $\tau_2<\tau_1$, where the long inflaton mode mixes with the ghost before the ghost couples to the short modes.
Then $D^{\rm LW}_{++}=D^{\rm LW}_{-+}$ and $D^{\rm LW}_{--}=D^{\rm LW}_{+-}$, so summing over $a,b=\pm$ gives
\beq\label{eq:spinLW}
B_{\rm LW}=2(1+i\sinh\pi\mu)\Re B_{\rm fk}(0)-\pi\cosh\pi\mu .
\eeq
The hyperbolic functions cancel the Boltzmann suppression, as in section\sect{cosmoLW}.

\item Since the ghost remains coupled after inflation, its decays give it the Lee--Wick arrow of time, as in the scalar model of section\sect{cosmoDressed}.
Using the thermal weights of eq.\eq{dressedMixed} in the narrow-width limit at fixed $\Gamma T$ and $\mu>0$, and neglecting damping between the vertices, we find
\beq\label{eq:spinDressed}
\frac{B_{\rm fk}(\Gamma T)}{B_{\rm fk}(0)}
=1+i\tanh\frac{\Gamma T}{4}\bigg[\frac{1}{\sinh\pi\mu}-\frac{\pi\coth\pi\mu}{2B_{\rm fk}(0)}\bigg].
\eeq
For $\Gamma T\to0$ we recover the bare fakeon.
For $\Gamma T\gg1$, the physical case, the response becomes advanced, but the thermal weights of the decay products preserve the Boltzmann suppression, unlike in $B_{\rm LW}$.
The relative correction is small if $\sinh\pi\mu\gg1$ and the logarithm in eq.\eq{spinFNL} makes $|B_{\rm fk}(0)|\gg1$:
for $M\gtrsim H$ the dressed fakeon behaves as the bare fakeon.

\item Finally, for the hybrid with $\Gamma T\gg1$ we include the end of inflation.
As discussed in section~\ref{sec:cosmoEnd} it adds the interference term and replaces $n$ with $|\beta|^2$, giving the extra contribution
\beq\label{eq:spinEnd}
\begin{aligned}
\Delta B_{\rm fk}={}&2|\alpha\beta|\,e^{i\varphi}\Big(\frac{k_{\rm end}}{k_L}\Big)^{2i\mu}\Big[(1+i\sinh\pi\mu)B^*_{\rm fk}(0)-\frac\pi2\cosh\pi\mu\Big]\\
&+2i(|\beta|^2-n)\Big[B_{\rm fk}(0)\cosh\pi\mu-\frac\pi2(1+i\sinh\pi\mu)\Big],
\end{aligned}
\eeq
where $\varphi$ is a constant phase.
The first term dominates for $M\gtrsim H$. Its phase depends on $k_L$, breaking scale invariance.
The second term matters near $M=H/2$.
\end{itemize}
\end{subequations}
We compare the ghost signal with the quadrupole already present in Einstein gravity.
For a single canonical inflaton, expanding eq.s (4.5)--(4.6) of~\cite{astro-ph/0210603} gives the universal slow-roll result
\beq\label{eq:einsteinQuadrupole}
S_{\rm Einstein}\simeq \frac{1-n_s}{4}\frac{k_S}{k_L}
+\frac{k_L}{12k_S}\bigg[1-n_s+13\epsilon+\big(2(1-n_s)-7\epsilon\big)P_2(d)\bigg],
\eeq
where $n_s$ is the scalar spectral index. 
Both this result and the ghost signal are below the sensitivity of present and planned observations.
The quadrupole falls as $k_L/k_S$, so the ghost oscillation of eq.\eq{spinSqueezed}, which falls only as $\sqrt{k_L/k_S}$, can dominate it for sufficiently squeezed triangles,
as illustrated in fig.~\ref{fig:spin2Quadrupole}.

Quadratic gravity also contains the spin-0 scalaron associated with the $R^2$ term.
In Starobinsky inflation the scalaron itself is the canonical inflaton in the Einstein frame~\cite{2005.10293}, so eq.\eq{einsteinQuadrupole} already includes its contribution.
If another field drives inflation, scalaron exchange can give an additional, model-dependent contribution.\footnote{In the squeezed limit the leading oscillation is a monopole for scalaron exchange~\cite{2408.07069} and a quadrupole for spin-2 exchange~\cite{1503.08043}.
The derivative coupling of the scalaron to the inflaton can also give a smooth quadrupole.
For an inflaton minimally coupled in the Jordan frame, integrating out a heavy scalaron of mass $m_\phi\gg H$ generates $c[(\partial\phi)^2]^2/4\bar M_{\rm Pl}^4$ with $c=\bar M_{\rm Pl}^2/3m_\phi^2$.
Beyond 4-derivative gravity one also expects such Planck-suppressed operators~\cite{astro-ph/0306122}.
To first order in $c$ at fixed $H,\epsilon,n_s$, this operator gives (eq.~(4.39) of~\cite{hep-th/0605045})
\beq\label{eq:spinContact}
 S_{\rm NRO}\simeq c\epsilon\frac{H^2}{\bar M_{\rm Pl}^2}\frac{k_L}{k_S}
\bigg[-\frac73+\frac56 P_2(d)\bigg].
\eeq}

For $M=H$ and the parameters of fig.~\ref{fig:spin2Quadrupole} the coefficient of the oscillating quadrupole is $2|f_{\rm NL}^{\rm osc}|\approx1.4~10^{-4}$ for the bare fakeon, $(0.7-2.1)~10^{-4}$ for the hybrid, depending on $k_L$, and $21~10^{-4}$ for Lee--Wick.
These signals  lie below the reach of galaxy surveys (see~\cite{1801.07265} for forecasts with a related spin-2 shape).

The logarithm $\ln(2p_{\rm in}/H)$ common to all three cases measures how long the two waves mix coherently before horizon exit.
In fig.~\ref{fig:spin2Quadrupole} the mixing switches on for each mode around the same physical momentum $p_{\rm in}=10^5H$.
Only the long mode mixes in the oscillating contribution, so $|\tau_{\rm in}|\simeq p_{\rm in}/Hk_L$ and the logarithm is independent of $k_L$.
Changing $p_{\rm in}$ changes the amplitude and phase of the oscillation, leaving its period $2\pi/\mu$ in $\ln(k_L/k_S)$ unchanged.
At $M=H$, raising $p_{\rm in}/H$ from $10^3$ to $10^5$ increases $2|f_{\rm NL}^{\rm osc}|/\epsilon$ from $0.36$ to $0.57$ for the bare fakeon and from $5.00$ to $8.31$ for Lee--Wick.
At $p_{\rm in}=10^5H$ the dressed fakeon of eq.\eq{spinDressed} gives $0.55$ for $\Gamma T\gg1$.

In the degenerate regime the two eigenmodes have complex frequencies and zero norm, so that diagonalising the quadratic theory does not tell us which mode to project out.
One can prepare each mode as it enters the effective theory, setting $p_{\rm in}=\Lambda$.
If instead all modes are prepared at a common time $\tau_{\rm in}$, requiring $k_S/a(\tau_{\rm in})\lesssim\Lambda$ gives $p_{\rm in}=k_L/a(\tau_{\rm in})\lesssim(k_L/k_S)\Lambda$.
For fixed Bunch--Davies modes, changing the smooth real switching function shifts only the real constant in $B_{\rm fk}(0)$.
The coefficient of $\ln(p_{\rm in}/H)$ in $B_{\rm fk}(0)$ and $\Im B_{\rm fk}(0)=\pi\tanh(\pi\mu)$ are unchanged at this order.

The accumulated mixing must satisfy $B_{k_L}\ll1$ (section\sect{cosmoDegeneracy}).
For the spin-2 ghost the mass squared entering the frequency splitting is $M^2+2H^2$, so that $p_*\simeq(M^2+2H^2)/2|\rho|$ at leading order in slow roll.\footnote{Previous analyses of the scalar sector of quadratic gravity treated the mixing as a slow-roll correction to exact de Sitter space~\cite{1703.08012,1610.05330,2005.10293},
where $\dot\phi_0=0$ and the inflaton fluctuation decouples from the ghost, or studied only the late-time evolution~\cite{1012.5202}.
This expansion is not uniform in momentum.
Deep inside the horizon the decoupled modes are degenerate at leading order, as visible in eq.\,(B.6) of~\cite{1610.05330},
and a small mixing between degenerate modes is not a small effect.
The Bunch--Davies vacuum was imposed precisely in this regime.
The large ghost mass does not protect it: what matters is not the energy compared to $M$, but the mixing compared to the splitting, which decreases at higher energies.}
The mixing accumulated above $p_*$ is $B_{k_L}\simeq\sqrt{\epsilon/3}\,\ln(p_{\rm in}/p_*)$ for nearly constant $\epsilon$.
In Starobinsky inflation with $M=H$ at horizon exit and $p_{\rm in}=\bar M_{\rm Pl}$, integrating $\sqrt{\epsilon/3}$ per $e$-fold gives $B_{k_L}\approx0.06$ for modes exiting 60 to 50 $e$-folds before the end of inflation.

Using the exact free solutions of the coupled system after horizon exit removes the relative phase accumulated with the unmixed ghost modes (section~\ref{sec:cosmoDegeneracy}).
The dependence on the initial preparation in eq.\eq{spinFNL} remains.

\medskip

Figure~\ref{fig:spin2Quadrupole} also shows that the period $2\pi/\mu$ of the oscillation in $\ln(k_L/k_S)$ grows as $M$ decreases.
For the bare fakeon and for Lee--Wick the oscillation disappears at $M=H/2$ as the two conjugate terms in eq.\eq{spinSqueezed} combine into $\sqrt{k_L/k_S}$ times a function linear in $\ln(k_L/k_S)$.
For $0<M<H/2$, $\mu=i\nu$ with $\nu=\sqrt{1/4-M^2/H^2}$, and the oscillation is replaced by the two real powers $(k_L/k_S)^{1/2\pm\nu}$.
The same transition occurs for a normal scalar at mass $3H/2$~\cite{2408.07069}, since the helicity-zero ghost obeys the scalar mode equation with mass squared $M^2+2H^2$.

As $M$ approaches $H/2$ from above, the relative correction in eq.\eq{spinDressed} grows as $1/\mu$, first shifting the phase and then enhancing the amplitude.
At fixed nonzero $\Gamma T$ this formally gives $f_{\rm NL}^{\rm osc}\propto 1/\mu^2$.
This enhancement cannot be extrapolated to $\mu=0$, since the narrow-width approximation requires $\Gamma\ll\mu H$.
It is absent if the ghost lifetime is longer than inflation: the signal is then determined by the wave $u$ of section~\ref{sec:cosmoEnd}, that remains finite.

Finally, the bound $M>H/2$ proposed in~\cite{2005.10293} is relevant for the hybrid.
For $M<H/2$ the rescaled ghost grows exponentially instead of oscillating.
The bispectrum of the bare fakeon nevertheless remains finite, because the expansion dilutes the sources of the ghost.
In the hybrid the vacuum fluctuations of the decay products are not diluted: going back in time from the end of inflation, $D_{+-}$ grows as $e^{2\nu N_e}$.
This is not a strict inconsistency, as inflation lasts a finite time, but the growth can invalidate the perturbative expansion unless $M$ is very close to $H/2$.
%

\subsubsection{The scalar trispectrum}
In the bispectrum the long inflaton mode and the ghost are degenerate deep inside the horizon,
so their mixing accumulates and gives the early-time enhancement $\ln(p_{\rm in}/H)$ of eq.\eq{spinFNL} (section\sect{cosmoDegeneracy}).
The trispectrum is more characteristic and predictable (the ghost couples to a pair of inflatons at each vertex,
each pair can have large energy but small total momentum, avoiding the degeneracy at both vertices)
but measurements are more difficult and the ghost effect is relatively smaller, since the massless graviton gives an enhanced effect.

Indeed, let $\vec k_s=\vec k_1+\vec k_2=-(\vec k_3+\vec k_4)$ and $\theta$ be the angle between the projections $\vec k_{1\perp},\vec k_{3\perp}$ transverse to $\vec k_s$.
For $k_s\ll k_1,k_3$ massless graviton exchange gives~\cite{0811.3934}
\beq\label{eq:spinGraviton}
\langle\zeta_{\vec k_1}\zeta_{\vec k_2}\zeta_{\vec k_3}\zeta_{\vec k_4}\rangle'_{12|34,\,{\rm grav}}
\simeq r \frac{9}{16}\frac{(2\pi^2P_\zeta)^3}{k_1^3k_3^3k_s^3}
\frac{k_{1\perp}^2 k_{3\perp}^2}{k_1^2 k_3^2}\cos(2\theta),
\eeq
where the prime removes $(2\pi)^3\delta^3(\sum_i\vec k_i)$ and the tensor-to-scalar ratio is
$r\simeq16\epsilon M^2/(M^2+2H^2)$ in quadratic gravity.
The $1/k_s^3$ enhancement comes from the power spectrum of the long graviton mode, which freezes outside the horizon.
For $M>H/2$ the massive ghost amplitude falls instead as $a^{-3/2}$, 
so that its signal relative to graviton exchange is suppressed by $(k_s/k_1)^{3/2}(k_s/k_3)^{3/2}$, one factor per vertex.

All five ghost polarisations can couple to a pair. To leading order in slow roll and in the mixing they obey the same mode equation after canonical normalisation~\cite{2005.10293}.
Their exchange therefore involves the scalar seed of eq.\eq{seed}, with the bare fakeon, hybrid or Lee--Wick propagator.
For general $r_1=k_s/(k_1+k_2)$ and $r_2=k_s/(k_3+k_4)$ we find
\begin{subequations}\label{eq:spinTrispectrumSeed}
\beqa\label{eq:spinTrispectrumAll}
\langle\zeta_{\vec k_1}\zeta_{\vec k_2}\zeta_{\vec k_3}\zeta_{\vec k_4}\rangle'_{12|34,\,{\rm ghost}}
&\simeq \frac{\epsilon(2\pi^2P_\zeta)^3 k_s^3}{(k_1k_2k_3k_4)^3}
\bigg[\frac{{\cal D}_{r_1}{\cal D}_{r_2}}6\,I_0-2\cos\theta\,{\cal V}_{r_1}{\cal V}_{r_2}\,I_1
+2\cos(2\theta)\,{\cal T}_{r_1}{\cal T}_{r_2}\,I_2\bigg].
\eeqa
The three terms exchange helicities $0$, $\pm1$ and $\pm2$, with seeds $I_0$, $I_1$ and $I_2$, respectively.
Helicity zero gives the operator $\mathcal D_{r_1}$ of eq.\eq{spinOperator}.
The transverse shift couples to the inflaton momentum density and the transverse traceless tensor to the spatial stress, giving
\beqa\label{eq:spinTransverse}
{\cal V}_{r_1}&=\frac{M}{H}\frac{k_{1\perp}}{k_s}\,d
\bigg[\frac1{r_1}+\frac{1-d^2r_1^2}4\frac{\partial}{\partial r_1}\bigg],\\
{\cal T}_{r_1}&=\frac{M}{\sqrt{M^2+2H^2}}\frac{k_{1\perp}^2}{k_s^2}
\bigg[1+\frac{3-d^2r_1^2}2\,r_1\frac{\partial}{\partial r_1}
+\frac{1-d^2r_1^2}4\,r_1^2\frac{\partial^2}{\partial r_1^2}\bigg].
\eeqa
Here the derivatives act only on the seeds, and $d=(k_1-k_2)/k_s$ is defined relative to the ghost momentum, as in the bispectrum.
The operators ${\cal D}_{r_2},{\cal V}_{r_2},{\cal T}_{r_2}$ at the second vertex follow from the same expressions with $r_1\to r_2$, $d\to(k_3-k_4)/k_s$ and $k_{1\perp}\to k_{3\perp}$.

For the bare fakeon and for Lee--Wick the seeds are equal, $I_0=I_1=I_2=I^{-2,-2}(r_1,r_2)$.
For the hybrid they differ in the interference term of eq.\eq{endInflation}, that acquires a different constant phase for each helicity $h$:
\beq\label{eq:spinSeeds}
\begin{aligned}
&\Delta I_{h}\simeq\frac{2\pi\sqrt{r_1r_2}}{\mu}\,|\alpha\beta|\,\cos\Big(\mu\ln\frac{k_{12}k_{34}}{k_{\rm end}^2}+\varphi_{h}\Big),\\
&\varphi_0=\varphi-2\arg(\tfrac12+i\mu),\qquad \varphi_1=\varphi,\qquad \varphi_2=\varphi+2\arg(\tfrac32+i\mu).
\end{aligned}
\eeq
Indeed $\varphi$ is the phase for the shear $G$ of eq.\eq{spinMode}, while the inflaton couples to the metric.
For helicity $\pm2$ the metric perturbation is the time integral of the shear, so that a wave $e^{-i\Omega t}$ gets the factor $1/(\frac32+i\mu)$.
For helicity $0$ the constraints similarly give the factor $\frac12+i\mu$, and no phase for helicity $\pm1$.
\end{subequations}

\begin{figure}[!t]
\centering
\includegraphics[width=\textwidth]{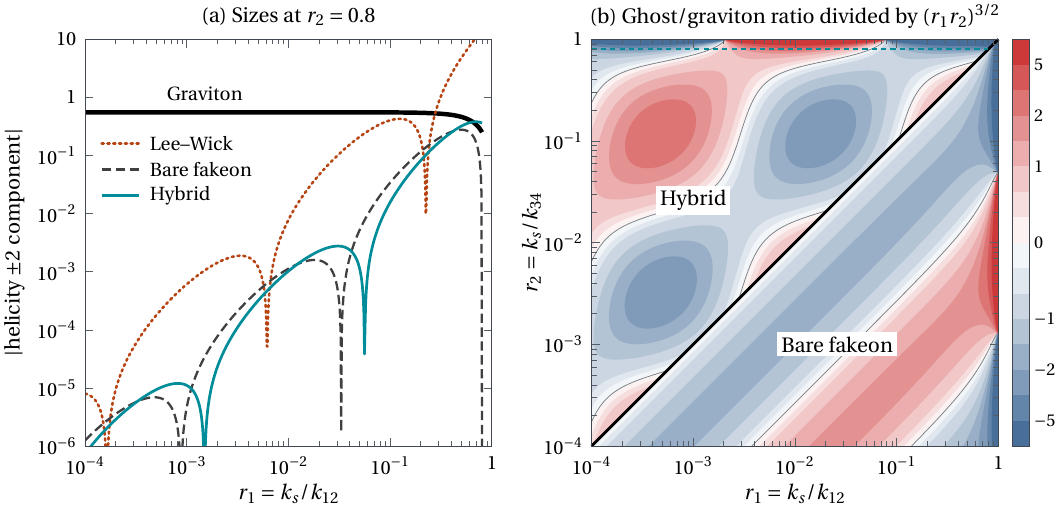}
\caption{\em\label{fig:spin2Trispectrum}The {helicity $\pm2$ component, proportional to} $\cos(2\theta)$, of the scalar trispectrum from $12|34$ exchange, 
for $M=H$, $k_1=k_2$, $k_3=k_4$.
Left: sizes at $r_2=0.8$, in units of $(9r/16)(2\pi^2P_\zeta)^3/(k_1k_3k_s)^3$.
The ghost oscillations are a small correction to graviton exchange~\cite{0811.3934}, unless $r_1$ too is of order one.
Right: pattern of the oscillations (red for positive, blue for negative), shown by dividing the ghost/graviton ratio by its scaling $(r_1r_2)^{3/2}$.
The hybrid (above the diagonal) gives local oscillations and the oscillation in $k_{12}k_{34}$ due to the end of inflation.
The bare fakeon (below) gives  local oscillations only.
The dashed line is the section shown on the left.
The hybrid is computed for $k_s$ that exits the horizon $N_e=55$ $e$-folds before the end of Starobinsky inflation: other values of $k_s$ shift its pattern along the diagonal.
We assume $(k_3+k_4-k_s)|\tau_{\rm in}|\gg1$.}
\end{figure}

The angular dependence provides a handle to isolate the ghost effect.
Massless graviton exchange in the $12|34$ channel gives only $\cos(2\theta)$ for any momenta~\cite{0811.3934}.
Averaging over $\theta$ at fixed $k_i,k_s$ removes it while retaining the helicity-zero ghost. 
Crossed channels and contact interactions can still contribute.
In the $\cos(2\theta)$ term the ghost is only a small correction.
For $M=H$ and small $r_1,r_2$ its oscillations are smaller than graviton exchange by $\sim2(r_1r_2)^{3/2}$ for the fakeon and $\sim25(r_1r_2)^{3/2}$ for Lee--Wick, and the end of inflation changes this small effect by an order one factor.
From a theoretical point of view, it is interesting that
the pattern of the oscillations is predicted depending on how the ghost is quantized (fig.~\ref{fig:spin2Trispectrum}, right).

The ghost can dominate only in a special configuration: $r_2$ close to 1.
For $r_1\ll r_2<1$ at fixed $r_2$ the ratio of the ghost oscillation amplitude to graviton exchange scales as $r_1^{3/2}$ (fig.~\ref{fig:spin2Trispectrum}, left).
However, when $\vec k_3$ and $\vec k_4$ become nearly parallel at fixed $k_3/k_4$, graviton exchange vanishes as $k_{3\perp}^2\propto1-r_2$.
At the same time $k_3+k_4\simeq k_s$ restores the early-time degeneracy at the second vertex.
For the bare fakeon and Lee--Wick, the two derivatives in $\mathcal T_{r_2}$ acting on the logarithm $\ln(1-r_2)$ in the seed give a double pole.
The ghost contribution thus grows as $1/(1-r_2)$ and the ratio as $r_1^{3/2}/(1-r_2)^2$.
For $M=H$ and $r_1=0.02$ the two amplitudes become equal at $r_2\approx0.95$ for Lee--Wick and $r_2\approx0.99$ for the bare fakeon.
The initial preparation cuts off the enhancement when $(k_3+k_4-k_s)|\tau_{\rm in}|\lesssim1$.

\smallskip

To avoid this sensitivity we take $k_s\ll k_3\simeq k_4\ll k_1\simeq k_2$, namely $r_1\simeq k_s/2k_1\ll r_2\simeq k_s/2k_3\ll1$.
The local oscillation comes from conjugate powers at the two vertices, so the helicity phases cancel.
The polarisation sum replaces
$P_2(\hat k_1\cdot\hat k_s)P_2(\hat k_3\cdot\hat k_s)$ by $P_2(\hat k_1\cdot\hat k_3)$ with the same coefficient.
For real $\mu>0$ we find
\begin{subequations}\label{eq:spinTrispectrum}
\beqa\label{eq:spinTrispectrumLocal}
\langle\zeta_{\vec k_1}\zeta_{\vec k_2}\zeta_{\vec k_3}\zeta_{\vec k_4}\rangle'_{12|34,\,{\rm loc}}
&\simeq \frac{\epsilon(2\pi^2P_\zeta)^3}{(k_1k_3)^{9/2}}
\frac{\pi(\mu^2+\tfrac14)(\mu^2+\tfrac{81}4)}{12\mu\cosh\pi\mu}
P_2(\hat k_1\cdot\hat k_3)
\bigg[\sin\Big(\mu\ln\frac{k_3}{k_1}\Big)
+B^{(4)}\cos\Big(\mu\ln\frac{k_3}{k_1}\Big)\bigg].
\eeqa
The phase $\mu\ln(k_3/k_1)$ measures the time between the vertices independently of $k_s$.
The sin term comes from $a=b$ in eq.\eq{seed} and the cos term from $a=-b$.
\begin{itemize}
\item For the bare fakeon the mixed branches vanish, so $B_{\rm fk}^{(4)}(0)=0$.
\item For Lee--Wick, eq.\eq{LWSK} gives $B_{\rm LW}^{(4)}=\cosh(2\pi\mu)/\sinh\pi\mu$ with Bunch--Davies modes and $e^{\pi\mu}$ with the late-time vacuum.
Both choices give an unsuppressed cos term.
\item For the dressed fakeon of section\sect{cosmoDressed}, eq.\eq{fkdressedMinusTwo} gives $B_{\rm fk}^{(4)}(\Gamma T)=\tanh(\Gamma T/4)/\sinh\pi\mu$.
At large $\mu$ the cos term carries an extra Boltzmann factor even for $\Gamma T\gg1$.
\item Finally, for the hybrid with $\Gamma T\gg1$ we include the end of inflation. This gives $B_{\rm fk}^{(4)}=e^{-\pi\mu}+2|\beta|^2\cosh\pi\mu$ and adds to the square bracket in eq.\eq{spinTrispectrumLocal} the term
\beq\label{eq:spinTrispectrumEnd}
2|\alpha\beta|\cosh(\pi\mu)\,\cos\Big(\mu\ln\frac{4k_1k_3}{k_{\rm end}^2}+\varphi{}-2\arg(\tfrac92+i\mu)\Big).
\eeq
It does not depend on $k_s$. The differences between the $\varphi_h$ in eq.\eq{spinSeeds} cancel against the phases from the operators ${\cal D},{\cal V},{\cal T}$, leaving the same $P_2(\hat k_1\cdot\hat k_3)$, as demanded by rotational invariance: the ghost wave is homogeneous on the scale of the hard modes.
\end{itemize}
A non-local oscillation in $\ln(k_s^2/k_1k_3)$ arises only for Lee--Wick with Bunch--Davies modes.
To obtain it, insert in eq.\eq{spinTrispectrumAll} the part of the seed with equal powers at the two vertices,
\beq\label{eq:spinTrispectrumNonlocal}
I_{\rm nonloc}^{-2,-2}\simeq-\frac{\pi\sqrt{r_1r_2}}{\sinh^2\pi\mu}
\Re\bigg[(1+i\sinh\pi\mu)
\bigg(\frac{\Gamma(\tfrac12+i\mu)}{\Gamma(1+i\mu)}\bigg)^2
\Big(\frac{r_1r_2}{4}\Big)^{i\mu}\bigg].
\eeq
\end{subequations}
This non-local term is Boltzmann suppressed and retains the helicity phases of eq.~(3.27) of~\cite{1503.08043}.

The crossed channels $13|24$ and $14|23$ exchange a hard momentum of order $k_1$, with $r_1\simeq r_2\simeq1$.
They give powers and logarithms of $k_3/k_1$ but no oscillations in its logarithm.
For generic angles the initial time cuts off the logarithms when $k_3|\tau_{\rm in}|\lesssim1$.


\section{Conclusions}\label{sec:concl}
When is a ghost a problem?
We found that the answer depends on one property, already visible in classical physics.
A ghost is harmless when its mixing with normal states is smaller than their energy splitting, and problematic when it is degenerate with them.
Quantization does not remove the problem, but only changes what runs away: particle production if the ghost has negative energy, the coefficients of states if it has negative norm.
We found that in relativistic quantum field theory the degeneracy is unavoidable for a ghost that can decay, since its decay products form a continuum of states.

Most attempts to make sense of ghosts succeed when the ghost is harmless, and stop at the degeneracy (table~\ref{tab:summary}).
With negative energy the vacuum decays at an infinite rate.
With negative norm, rules that assign positive probabilities to each measurement convert the growth into a probability $1/2$ of observing the ghost.
A positive norm cannot be defined, because the spectrum is complex.

Lee--Wick tried a different approach: imposing, as a boundary condition in the future, that the bad growing mode is not excited.
The price is microscopic acausality~\cite{Pauli58,LeeWick,Coleman,BoulwareGross}: the ghost becomes a particle with opposite arrow of time.
One ghost then becomes a  time-advanced Breit--Wigner resonance.
But the problem remains in states with two ghosts: the Lee--Wick condition does not remove 
states with real energy and negative norm~\cite{AscoliMinardi,Tanaka63,GleesonSudarshan}, and unitarity is violated if they are kept as outgoing states.
A symmetry  could forbid their production~\cite{2609.04342},
but we found that four-derivative gravity does not respect it, and produces them.
Conserving probability among normal particles then requires standing waves for ghost pairs~\cite{GMRS}.

\smallskip

The fakeon assumes these standing waves by construction.
The multi-ghost problem is solved at the price of re-opening a problem in one-ghost states: what happens at degeneracy? 
Concretely, what is observed if the energy of a collider is varied to produce one ghost resonantly?
The fakeon could not provide an answer because it acquires a decay width $\Gamma$ with a sign that clashes with its $\epsilon$ prescription,
giving apparently ill-defined expressions.
Using Dyson and Heitler techniques we managed to compute what happens, finding that one fakeon
acquires the Lee--Wick arrow of time, opposite to normal particles, if interactions last longer than $1/\Gamma$.
This answers the question (a collider would observe a time-advanced Breit--Wigner resonance), but opens another problem:
what happens with more ghosts?
Does the fakeon/Lee--Wick hybrid undergo the same unitarity failure as Lee--Wick?
By computing a loop with two ghosts we found in section~\ref{sec:fakeonPairs} that it does not: the decay modifies the ghost pair, but in a way that preserves unitarity.
The growth of one ghost compensates the decay of the other, so that no arrow is selected and the pair remains virtual.
The reason appears general: a ghost that decays is the sum of a purely virtual particle and of normal particles with positive probability,
and conservation of the indefinite norm forbids the virtual part from disappearing.
We found no sign of a ``grandfather paradox''  in a first simple test where the decay products of the ghost act back on its own production (section~\ref{sec:paradox}).
Acausality might even be useful: ghosts act on matter before being produced, and this could stop the growth of gravitational cross sections above the Planck scale, without negative probabilities (section~\ref{sec:fakeonMeaning}).



Unexpectedly, each half of the fakeon/Lee--Wick hybrid
provides what the other was missing: the future condition postulated by Lee and Wick follows from a time-symmetric rule, and pairs respect unitarity and Lorentz invariance.
Section~\ref{sec:fakeonMeaning} discusses the costs and the open issues.

\smallskip

We next computed the signals that ghosts coupled to the inflaton leave in cosmological correlators during inflation with Hubble constant $H$.
Lee--Wick ghosts suspiciously give signals without the Boltzmann suppression expected for heavy particles~\cite{2510.05204}, because they are assumed to be in an inverted state, as if heavy particles were already present.
In section~\ref{sec:cosmoBare} we showed that a bare fakeon leads to different, Boltzmann-suppressed signals, with local oscillations only at leading order.
In section~\ref{sec:cosmoDressed} we extended the analysis to a fakeon that has the time to decay, finding that it dynamically acquires the
inverted arrow of time of a Lee--Wick resonance, but not the inverted state, so that its signals remain Boltzmann suppressed, up to an extra oscillation that depends on how inflation ends.
This is a form of acausality: a ghost with lifetime longer than inflation is sensitive to what happens afterwards (section~\ref{sec:cosmoEnd}).
We also explored the possibility that the ghost mixes with the inflaton, finding that the two become degenerate deep inside the horizon (section~\ref{sec:cosmoDegeneracy}).
Predictions are reliable when the mixing is small.

This is the case for the spin-2 ghost of four-derivative gravity.
If its mass is comparable to the Hubble scale, $M\sim H$, its width is so small that its lifetime is longer than inflation.
Its arrow of time is reversed also during inflation, so that its signals also depend on how inflation ends.
We included this effect, that changes cosmo-collider signals by an order one factor.
The ghost reduces the tensor power spectrum by the factor $M^2/(M^2+2H^2)$~\cite{2005.10293,2502.03543}, which is the same for fakeons and for indefinite norm.
This is a single number, that other models could reproduce.
The bispectrum and trispectrum of curvature perturbations are instead a fingerprint:
the frequency of their oscillations gives the mass of the ghost, their angular dependence its spin, their amplitude and phase the way it is quantized.
These oscillations are comparable to the effects of Einstein gravity.
In the squeezed limit of the bispectrum they are enhanced relative to the Einstein quadrupole,
while the trispectrum is generically dominated by the exchange of massless gravitons.
Observing the oscillations is possible in principle, but would need most of the information contained in the 21 cm signal~\cite{1506.04152},
beyond planned experiments.
It would be a distinctive signal of a quantum theory of gravity that could make sense.


\small
\paragraph{Acknowledgements.}
I thank Anthropic for a `Claude Team plan for scientists' discount,
OpenAI for complimentary access to ChatGPT through the `ChatGPT for Academic Researchers' program,
and Claude and ChatGPT, which took an active part in this work.
This paper started as an attempt to show that all proposals to make sense of ghosts fail at degeneracy,
but the hybrid candidate survived.


\appendix

\section{On the indefinite-norm quantization}\label{sec:invert}
In this section we elaborate on the indefinite-norm quantization.

For fermions, the classical Hamiltonian of the Dirac field is unbounded from below,
since negative-frequency modes carry negative energy.
Each such mode can be quantized in two ways, with vacuum annihilated by $b$ or by $b^\dagger$.
Since the anticommutator $\{b,b^\dagger\}=1$ is symmetric under $b\leftrightarrow b^\dagger$, both choices give positive norm:
the standard one, filling the Dirac sea, gives positive energy.

For bosons, exchanging $a\leftrightarrow a^\dagger$ instead flips the sign of the commutator, $[a^\dagger,a]=-[a,a^\dagger]$,
and thereby of the norm.
Equivalently, the infinite ladder of an oscillator has no positive-norm state annihilated by $a^\dagger$.
Denoting the two choices by the signs of (energy, norm),
the anti-particles of an ordinary scalar field can be quantized as $(+,+)$ 
(the standard quantization)   or as $(-,-)$ (a doubly problematic alternative).
Instead, a scalar with negative kinetic term (dubbed `ghost')
can be quantized as $(+,-)$ (negative norm) or as $(-,+)$ (negative energy)~\cite{Pauli43,BoulwareGross}.
The product of the two signs is the sign of the classical energy of the mode, which no choice can change.

\medskip

\begin{table}
$$\begin{array}{c|cc|cc|c}
\hbox{norm} & \bAk{x}{ q}{\psi} & T\hbox{-parity} &  \bAk{x}{p}{\psi} & T\hbox{-parity} & \hbox{harmonic oscillator with $E>0$}\\ \hline
\hbox{positive}  &x\psi(x) & \hbox{even} & -i\,d\psi/d x & \hbox{odd} &\hbox{$\bk{x}{0} \propto e^{-x^2/2}$ and $H = +\frac12 (q^2+p^2)$}\\
\hbox{indefinite}  &-ix'\psi(x') & \hbox{odd} & d\psi/d x' & \hbox{even} &\hbox{$ \bk{x'}{0'} \propto e^{-x'^2/2}$ and $H =-\frac12 (q^2+p^2)$}
\end{array}$$
\caption{\label{tab:DPtab}\em Coordinate representations of a pair of canonical variables $[q,p]=i$, and the associated ground-state wave functions for the positive-energy
harmonic oscillator.}
\end{table}  

The ghosts in real physical systems realize the quantization with negative energy and positive norm.

The alternative  quantization as positive energy and negative norm has no known physical realization.
The indefinite-norm vacuum is a sort of filled Dirac sea, but for bosons.
Consider a harmonic oscillator: the usual vacuum with $a\ket{0}=0$ is related to the 
indefinite-norm vacuum with $a^\dagger \ket{0'}=0$ by $\bk{x}{0'}\propto e^{x^2/2}$, a formal solution on the real axis outside the usual Hilbert space
of normalizable wave-functions.
The occupation number of the indefinite-norm vacuum is $\bAk{0'}{N}{0'}=-\bk{0'}{0'}$, where $N=a^\dagger a$ and $[a,a^\dagger]=1$.
Vice versa $\bAk{0}{N'}{0}=-\bk{0}{0}$, where $N'=-a'^\dagger a'=-a a^\dagger=-N-1$ counts the quanta of $\ket{0'}$,
annihilated by $a'=a^\dagger$ and created by $a'^\dagger=a$, with $[a',a'^\dagger]=-1$.
So (unlike in the fermion case) the connection between $\ket{0}$ and $\ket{0'}$  is dominated by regions infinitely far away in field space,
where the free theory might not be applicable (as in all physical examples above).

This connection moves the normalizable wave-functions from real $x$ to imaginary $x$,
as described by the Dirac--Pauli representation~\cite{Dirac42,Pauli43}
\beq x'=ix, \qquad p'=-ip=-d/dx=-i\,d/dx',\eeq 
which preserves $[x',p']=i$.
The scalar product $\int dx \, \psi'(x^*)^* \psi(x)$ acquires a reflection $x^*=-x$, so that it becomes indefinite.\footnote{In the Dirac--Pauli representation $x'$ is naturally $T$-odd, see table~\ref{tab:DPtab}.
According to~\cite{1512.01237}, this makes it the natural representation for the extra canonical coordinate $\dot q$ of 4-derivative theories, which is $T$-odd;
it is also the representation obtained by continuing the well-defined Euclidean path integral.
}

\begin{figure}[t]
$$\includegraphics[width=\textwidth]{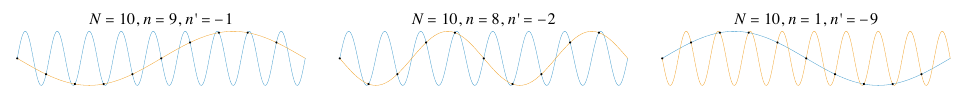}$$
\begin{center}
\caption{\em\label{fig:tHooftDuality} The blue and orange curves show $\sin(n\phi)$ and $\sin(n'\phi)$ over one clock cycle, with $N=10$ and $n'=n-N$.
At each clock angle $\phi_s=2\pi s/N$ (black dots), $e^{in\phi_s}=e^{in'\phi_s}$, so the two labels describe the same discrete state.}
\end{center}
\end{figure}

\subsection{A discrete model of indefinite-norm quantization}
A regularized version of the divergent connection between the two bosonic quantisations
can be obtained along the lines of~\cite{PeggBarnett,2407.18153}, who
consider the lowest $N$ levels $\ket{n}$ of an ordinary harmonic oscillator
and form $N$ combinations $\ket{\phi}$ (where $\phi = 2\pi s/N$ and $s=\{0,1,\ldots N-1\}$ is a discrete angle)
\beq \ket{\phi}\equiv\frac{1}{\sqrt{N}}\sum_{n=0}^{N-1}e^{-in\phi}\ket{n},\qquad\hbox{i.e.}\qquad
\ket{n}=\frac{1}{\sqrt{N}}\sum_{\phi}e^{in\phi}\ket{\phi}.\eeq
This is a discrete Fourier transform between the number $n$ and the discrete angle $\phi$, so it is a unitary change of basis for any finite $N$.
Each $\ket{\phi} $ is concentrated on a ray with angle $\phi$ in phase space $(x,p)$.
Time evolution by $\delta t=2\pi/N\omega$ (one $N$-th of the oscillation period $2\pi/\omega$) 
rotates each $\ket{\phi}$ into the next one, $\ket{\phi + 2\pi/N}$. 
For $\phi=0$ the state has $\med{p}=0$ and wave-function is $|\psi(x)|^2\propto x$ for  $0<x\lesssim\sqrt{2N}$;
its Fourier transform $\psi(p)$ peaks at zero, concentrated within $|p|\lesssim 1/\sqrt{N}$.
The opposite happens a quarter of a cycle later, when $\med{x}=0$.
The usual vacuum is $\ket{0}=\sum_\phi\ket{\phi}/\sqrt{N}$.
The first excited state is $\ket{1}=\sum_\phi e^{i\phi}\ket{\phi}/\sqrt{N}$, which can be seen as one quantum winding once around the discrete circle, and so on.

The key point is that this construction defines states with negative $n$: for example 
\beq \ket{-1}\equiv  \frac{1}{\sqrt{N}}  \sum_\phi e^{-i\phi}\ket{\phi}= \ket{N-1}\eeq
as its energy $(N-1)\omega$ is equivalent to $-\omega$ modulo $2\pi/\delta t=N\omega$~\cite{quant-ph/0604008}.
$\ket{N-1}$ is the `anti-vacuum' state, annihilated by the truncated $a^\dagger$,
and happens to be the state with $-1$ quanta on the discrete circle.
The first anti-excited state can be written as $\ket{N-2}=\sum_\phi e^{-2i\phi}\ket{\phi}/\sqrt{N}$
with negative energy $E_{N-2}< E_{N-1}$ with respect to the anti-vacuum. 
Fig.\fig{tHooftDuality} illustrates this identity geometrically.
The exchange $a\leftrightarrow a^\dagger$ keeps all norms positive and leads to negative energy.
This discretisation generalises the usual inversion done for fermions, where two states exist,
to a finite number $N$ of bosonic levels.

\subsection{The continuum limit}
The pattern found for finite $N$ persists in the continuum.
In the limit $N\to\infty$ the angle $\phi$ becomes continuous and the discrete Fourier transform becomes a Fourier series,
which remains mathematically sensible even though $\ket{\phi}$ is no longer normalizable.
These are the eigenstates in action-angle canonical variables $\phi =\arctan(-p/m\omega x)$ and $p_\phi=H/\omega$. 
The Schr\"odinger equation
$i\partial_t \psi = H \psi$ is solved by a rigid rotation, $\psi(\phi,t) = e^{-i\omega t/2}\psi(\phi-\omega t,0)$
since $H =\omega(\hat{N}+1/2)$ with $\hat{N}=-i \partial_\phi$.

The  operators $R_N$ that reverse each $N$-ladder, $R_N\ket{k}=\ket{N-1-k}$, act as 
$(R_N\psi)(\phi_s)=e^{-i\phi_s}\psi(-\phi_s)$ on the discrete $\phi_s$ values.
These $R_N$ define a unique geometric operation $R$ in the continuum:
\beq  R = e^{-i \hat\phi} P_\phi,\qquad  \psi(\phi) \to (R\psi)(\phi)=e^{-i\phi} \psi(-\phi),\qquad R^2=1.\eeq
This is parity $P_\phi$ on the angle variable $\phi$.\footnote{More precisely, the extra $e^{-i\phi}$
shifts the zero-point energy $\tfrac12$. 
Writing the theory in terms of $\tilde\psi=e^{i\phi/2}\psi$, antiperiodic on the circle,
would avoid this extra detail and make the description of two sectors cleanly symmetric.}
So the unitary operator $R$ flips the rotation sense, transforming $e^{in\phi}$ into $e^{-i(n+1)\phi}$ (i.e.\ $n\to-n-1$),
and flips the sign of the Hamiltonian, $RHR^{-1}=-H$.
On wave-functions $\psi(x)$ it corresponds to the Dirac--Pauli continuation $D:\psi(x)\to\psi(ix)$, which satisfies
\beq DHD^{-1}=-H,\qquad D\,q\,D^{-1}=i\,q,\qquad D\,p\,D^{-1}=-i\,p .\eeq
The circle is a larger system than the harmonic oscillator:
functions on the circle allow all windings $n\in\mathbb{Z}$
and $H=\omega(\hat N+1/2)$ has eigenvalues $\omega(n+1/2)$ unbounded in both directions.
The usual harmonic oscillator is the half with $n\ge0$; 
the anti-oscillator is the half with $n\le-1$, mapped into each other by $R$.
$D=R$ on the oscillator half-system, while on the anti-oscillator half $R=P_xD$, so that $D^2=P_x$.
The variables $x,p$ are not self-adjoint on the negative half with respect to the positive norm $\int d\phi\,|\psi(\phi)|^2/2\pi$,
but are self-adjoint with respect to the indefinite norm.
Indeed, acting with $a=(x+\partial_x)/\sqrt2$ and $a^\dagger=(x-\partial_x)/\sqrt2$ on the continued states $\chi_n(x)\equiv\psi_n(ix)$ gives
\beq a\,\chi_n=-i\sqrt{n+1}\,\chi_{n+1},\qquad a^\dagger\chi_n=-i\sqrt{n}\,\chi_{n-1}:\eeq
if the $\chi_n$ are orthonormal, $a^\dagger$ is minus the adjoint of $a$, while the metric $(-1)^n$ makes $a^\dagger$ the adjoint of $a$.
This metric is minus the half-turn of the clock (for even $N$), i.e.\ the parity $x'\to-x'$ in the Dirac--Pauli coordinate,
the reflection found in the Dirac--Pauli scalar product.

At finite $N$ the two halves are the same $N$ states, as windings are defined modulo $N$; in the continuum they separate.
For $N\to\infty$ the anti-vacuum moves to infinite energy and 
all its coefficients $\bk{n}{0'}$ vanish up to increasingly large $n<N-1$:
this gives a regularised sense to $a^\dagger\ket{0'}=0$, which is formal for $N=\infty$,
and is solved by the function $e^{x^2/2}$, which lies outside the Hilbert space.
What survives is the phase profile at fixed distance from the top: at the clock angles
$e^{in\phi}=e^{in'\phi}$ with $n'=n-N$ for any $N$, so that the top state and its descendants are exactly labelled by $n'=-1,-2,\ldots$.

The $\phi$-parity can be explicitly verified on the wave-functions $\psi_n(x)$ of the energy eigenstates:
$\psi_n( i x)$ solves $H\psi = E_{n'} \psi$ with negative energy $n'=-n-1$. 
In particular,  in agreement with the geometry, for $n=0$, $\psi_{-1}(x)=\psi_0 (ix) \sim e^{+x^2/2}$
solves the anti-vacuum equation for $n'=-1$, $(x-\partial_x)\psi_{-1}(x)=0$.

At finite $N$ one has the extra equality $\ket{-1}=\ket{N-1}$.
The wave-function $\psi_{N-1}(x) =H_{N-1}(x) e^{-x^2/2}$
satisfies $(x-\partial_x)\psi_{N-1}(x)\propto\psi_N(x)$:
this equals 0 on the zeros of $H_N(x)$, which are the eigenvalues of the truncated position operator
$\Pi_N x \Pi_N$.
At each such zero $x_j$, the finite-$N$ anti-vacuum has the same logarithmic derivative as the continuum solution $e^{x^2/2}$,
$\psi'_{N-1}(x_j)/\psi_{N-1}(x_j)=x_j$.
At finite $N$ the flip $R_N$ can keep the truncated $x$ self-adjoint with positive norm because the truncated algebra cannot be canonical,
$[a,a^\dagger]=\diag(1,\ldots,1,1-N)$, and because energy is defined modulo $N\omega$.

This discussion applies to a ghost harmonic oscillator.
Its quantization with negative energy and positive norm can be flipped into
either positive energy and positive norm (but $x,p$ are not self-adjoint) or into 
positive energy and indefinite norm (such that $x,p$ are self-adjoint).
So the product of the signs of energy and norm equals the sign of the classical energy whenever $x,p$ are self-adjoint:
positive energy and positive norm for a ghost require giving up its canonical variables as observables.

\section{Lee-Wick and two-ghost states}\label{sec:pairProduction}
Which interactions produce the negative-norm state $A$ of eq.\eq{SA}?
In a real-energy pair one ghost grows while the other decays, and there are two ways of choosing which one grows.
The states $S$ and $A$ are the even and odd combinations of these two assignments.
So $A$ is produced when the production amplitude depends on which of the two ghosts grows.

In the notation of eq.\eq{pairCut} we need ${\cal A}_{+-}\neq {\cal A}_{-+}$,
where ${\cal A}_{ij}$ is the amplitude for producing two ghosts with opposite momenta and complex masses $M_i,M_j$, with $M_\pm=M\pm i\Gamma/2$.
A contact interaction does not distinguish the two assignments, and produces $S$ only.
This can be seen by writing $\psi_\pm=|g\rangle+|n_\pm\rangle$ with
$|n_\pm\rangle=-\int dE\,f(E)\,|E\rangle/(z_\pm-E)$ as in eq.\eq{psipm}:
\begin{equation}\label{eq:Adec}
A=\big(g\otimes b'-b\otimes g'\big)+\big(n_+\otimes n'_--n_-\otimes n'_+\big),\qquad
|b\rangle\equiv|n_-\rangle-|n_+\rangle=-2i\,\Im z_+\int dE\,\frac{f(E)}{|E-z_+|^2}\,|E\rangle .
\end{equation}
The component $g\otimes g'$ with two bare ghosts cancels in $A$.
The first term contains one ghost and a Breit--Wigner packet $b$ of decay products of the other ghost, the second only normal particles.

The exchange of a particle, instead, depends on how the energy is shared between the two ghosts.
This differs in the two assignments by an amount proportional to $M_+^2-M_-^2=2iM\Gamma$.
So the production of $A$ is suppressed by the ghost width, but does not vanish in general.

Bose symmetry restricts the production of $A$ without forbidding it.
It exchanges all properties of the two ghosts, including which one grows.
Since $A$ is odd under this last exchange, the rest of its wave function must be odd too.
Two scalar ghosts thereby form $A$ in odd partial waves and $S$ in even ones, so that the two contributions cannot cancel in a given partial wave.
Two identical incident scalars then produce $S$ only, while scalars with different masses can produce $A$ in $p$ wave (section~\ref{sec:scalarGhost}).
The spin of the ghosts allows for more possibilities: two identical scalars can then produce $A$, as happens in four-derivative gravity (section~\ref{sec:spinTwoGhost}).

Holdom~\cite{2609.04342} forbids the production of $A$ from normal particles by imposing a superselection rule under the exchange of the two assignments at fixed momenta.
This extra rule is not respected by the interactions considered below.

\subsection{Scalar ghosts}\label{sec:scalarGhost}
As a simple toy model, consider two normal scalars $N_1,N_2$ with masses $m_1,m_2$, that produce two scalar ghosts $G$ by exchanging a normal scalar $X$ with mass $m_X$,
via the interactions ${\cal L}_{\rm int}=-\mu_1N_1XG-\mu_2N_2XG$.%
\footnote{The particle $X$ can be $N_1$ itself, with a factor $1/2$ in the first interaction.}
In the centre-of-mass frame let $\sqrt s$ be the total energy, $p$ and $k$ the initial and final momenta, and $x=\cos\theta$.
Exchange in the $t$ and $u$ channels gives, up to an overall sign,
\beq
{\cal A}_{+-}(x)=\mu_1\mu_2\left[\frac1{d+(y-\delta)}+\frac1{d-(y-\delta)}\right],
\eeq
where $y=2pkx$ contains the scattering angle, $d=(m_1^2+m_2^2+M_+^2+M_-^2-s)/2-m_X^2$, and
\beq
\delta=\frac{(m_1^2-m_2^2)(M_+^2-M_-^2)}{2s}
\eeq
is the effect of the different energies of the two ghosts.
Above threshold $d,y$ are real and $\delta$ is imaginary.
Exchanging the two assignments is equivalent to exchanging the two ghosts, ${\cal A}_{-+}(x)={\cal A}_{+-}(-x)$, so that $A$ is produced by the part odd in $x$,
\beq\label{eq:oddExchange}
{\cal A}_A=\frac{{\cal A}_{+-}-{\cal A}_{-+}}{2}=\frac{-4\mu_1\mu_2\,d\,y\,\delta}{|d^2-(y-\delta)^2|^2}.
\eeq
This is proportional to $\cos\theta$ times an even function with constant sign, so that its $p$-wave component does not vanish.
It vanishes when $\delta=0$: producing $A$ needs both ghosts with a width and incident particles with different masses.

\subsection{The spin-2 ghost of four-derivative gravity}\label{sec:spinTwoGhost}
We next show that $A$ is produced in four-derivative gravity, considering $g_0g_0\to g_2g_2$,
where $g_2$ is the spin-2 ghost with mass $M$ and $g_0$ is the scalaron with mass $m$, due to the $R^2$ term.
In the Einstein frame $g_0$ is minimally coupled to gravity~\cite{1804.09944}, and for $M>2m$ the ghost can decay as $g_2\to g_0g_0$~\cite{2611.10128,1808.07883}.

The two incident scalarons are identical, so only even total angular momentum $J$ is possible.
This does not forbid $A$, because the spins of the ghosts also contribute to the symmetry of the wave function.
For total spin $S_{\rm tot}$ and orbital angular momentum $L$ the exchange of two spin-2 particles gives $(-1)^{L+S_{\rm tot}}$, so that $A$ needs $L+S_{\rm tot}$ odd.
For example $L=2$ and $S_{\rm tot}=3$ can give $J=4$.

To isolate a simple amplitude we choose final helicities $+2$ and $-1$.
Their angular momenta along the direction of motion add up to $3$, more than what contact interactions and $s$-channel exchanges can provide.
Only the exchange of a scalaron in the $t$ and $u$ channels contributes.
Each vertex is proportional to $\epsilon_{\mu\nu}p^\mu p^\nu$, where $p$ is the momentum of the incident scalaron and $\epsilon_{\mu\nu}$ the polarisation of the ghost.
The two assignments differ because the polarisation with helicity $\pm1$ contains one longitudinal vector, that depends on the mass and energy of the ghost.
We denote by $\omega_i=\sqrt{k^2+M_i^2}$ the energies of the two ghosts, with $\omega_++\omega_-=\sqrt s$,
and by $p_z$ and $p_\perp$ the components of the incident momentum along and transverse to the ghost momentum $k$.
If the ghosts with helicities $+2$ and $-1$ have masses $M_i$ and $M_j$, we find, up to a common factor,
\beq\label{eq:spinTwoExchange}
{\cal A}_{ij}=\frac{p_\perp^3\,p_z}{D_tD_u}\,M_j\,\omega_i,\qquad
D_{t,u}=\Re M_+^2-\frac s2\pm2kp_z .
\eeq
The propagators $D_{t,u}$ are the same for both assignments, unlike the factor $M_j\omega_i$.
The even and odd combinations ${\cal A}_{S,A}=({\cal A}_{+-}\pm {\cal A}_{-+})/2$ are in the ratio
\beq\label{eq:spinTwoOdd}
\frac{{\cal A}_A}{{\cal A}_S}=\frac{M_-\omega_+-M_+\omega_-}{M_-\omega_++M_+\omega_-}
=-i\frac{\Gamma}{2M}\,\frac{s-4M^2}{s+\Gamma^2}.
\eeq
So $A$ is produced for $s>4M^2$, with an amplitude suppressed by $\Gamma/M$.
Since ${\cal A}_S$ and ${\cal A}_A$ have the same angular dependence, both states are produced in the same partial waves.
The lowest one is $J=4$, as the helicities require $J\ge3$ and $J$ must be even.%
\footnote{Its angular function is $d^4_{0,3}\propto x(1-x^2)^{3/2}\propto p_zp_\perp^3$, as in the numerator of eq.\eq{spinTwoExchange},
while the denominator $D_tD_u=|M_+|^4+4k^2(m^2+p_\perp^2)$ is always positive. So the projection does not vanish.}

The ghost width arises at one loop, so that other loop corrections can contribute to ${\cal A}_A$ at the same order as eq.\eq{spinTwoOdd}.
They cannot cancel the pole due to the exchanged scalaron.
Its residue contains the two on-shell vertices $g_2g_0g_0$, one with the ghost at $M_+$ and one at $M_-$:
their loop corrections multiply ${\cal A}_{+-}$ and ${\cal A}_{-+}$ by the same factor.
The production of $A$ is thus a general feature of four-derivative gravity.
Its consequences for unitarity are discussed in section~\ref{sec:2ghostunitarity}.

\subsection{Probability balance in a toy model}\label{sec:bubble}
We here verify the general result of eq.\eq{sourceInclusive} in an explicit model.
Consider a normal real scalar $N$ and a real scalar ghost $G$ with
\begin{equation*}
 {\cal L}_{\rm int}=-\frac{\lambda}{4}N^2G^2-\frac{\mu}{2}GN^2 ,
\end{equation*}
such that $NN\to GG$ proceeds through the contact coupling $\lambda$ and each ghost decays as $G\to NN$.
We assume $\mu^2\ll\lambda M^2$, so that the ghost is narrow and other diagrams, such as the exchange of $N$ between the ghosts, are negligible.
By the optical theorem, the total probability of $NN$ scattering is given by the imaginary part of the forward $NN\to NN$ amplitude.
Its two-ghost contribution is the bubble of fig.\fig{bubble}, with both ghost propagators dressed by the decay to all orders in $\mu$.
By eq.\eq{gdec}, each dressed propagator contains a real-energy continuum of decay products and the two conjugate poles $z_\pm$, with residues proportional to $Z$ and $Z^*$.
We impose outgoing boundary conditions in all real-energy channels, as for normal particles.
In stationary scattering at real energy the bubble then has two kinds of cuts on the real axis:
\begin{itemize}
\item Cutting through the decay products of both ghosts (fig.\fig{bubble}a) gives the squared amplitude for $NN\to GG\to(NN)(NN)$.
This channel is made of normal particles, and is present also for normal unstable particles.
\item Each ghost line can instead contribute one of its poles.
The total energy $z_i+z_j$ is complex for $(i,j)=(+,+)$ and $(-,-)$, and these two complex-conjugate terms give no imaginary part.
For $(i,j)=(+,-)$ and $(-,+)$ the total energy is real, as for the states $S$ and $A$ of eq.\eq{SA}.
These terms give a cut starting at the threshold $\sqrt{s}=2M_\star$, where $M_\star=\Re z_+$ (fig.\fig{bubble}b).
\end{itemize}
Terms with one pole and one continuum state have complex energies and likewise give no imaginary part.
If instead the interaction is switched on at a finite time, the growing modes of section~\ref{sec:indef} are excited and these terms contribute too~\cite{2308.09006}.

In the pole--pole terms, the outgoing denominator $1/(\sqrt{s}+i0-E_{\rm pair})$ gives a cut with the weight of eq.\eq{pairCut}.
The interaction $\lambda$ is a contact interaction, so that ${\cal A}_{+-}={\cal A}_{-+}$ and only $S$ is produced.
The optical theorem then relates the sum of all cuts to the total probability, giving eq.\eq{sourceInclusive} with $P_A=0$.

For a narrow ghost $Z\approx C\approx1$, so that well above threshold the cut through the pair is twice the cut through the normal decay products.
Near threshold it is smaller: its phase space vanishes at $\sqrt{s}=2M_\star$, whereas the normal cut is already open.

\end{document}